\documentclass[10pt]{article}

\usepackage[letterpaper,margin=1.0in,headheight=14pt]{geometry}
\usepackage[T1]{fontenc}
\usepackage[utf8]{inputenc}
\usepackage{mathptmx}
\usepackage[scaled=0.92]{helvet}
\usepackage{microtype}
\usepackage{amsmath,amssymb,amsfonts}
\usepackage{booktabs}
\usepackage{multirow}
\usepackage{array}
\usepackage{tabularx}
\usepackage{graphicx}
\usepackage{xcolor}
\usepackage{algorithm}
\usepackage{algpseudocode}
\usepackage{caption}
\usepackage{subcaption}
\usepackage{enumitem}
\usepackage{fancyhdr}
\usepackage{titlesec}
\usepackage[numbers,sort&compress]{natbib}
\usepackage{xurl}
\usepackage[colorlinks=true,citecolor=PaperBlue,linkcolor=PaperBlue,urlcolor=PaperBlue]{hyperref}

\definecolor{PaperInk}{HTML}{1A1A1A}
\definecolor{PaperMuted}{HTML}{555555}
\definecolor{PaperGrid}{HTML}{DCDCDC}
\definecolor{PaperBlue}{HTML}{3B5B78}
\definecolor{PaperBlueFill}{HTML}{DCE5EE}
\definecolor{PaperRed}{HTML}{9E4747}
\definecolor{PaperRedFill}{HTML}{F0DFDF}
\definecolor{PaperGreen}{HTML}{5B7A68}
\definecolor{PaperGreenFill}{HTML}{E1EAE4}
\definecolor{PaperAmber}{HTML}{B07D4F}
\definecolor{PaperAmberFill}{HTML}{F2E7DC}
\definecolor{PaperViolet}{HTML}{6E6586}
\definecolor{PaperVioletFill}{HTML}{E7E5EE}
\definecolor{PaperSlate}{HTML}{595959}
\definecolor{PaperSlateFill}{HTML}{E6E6E6}

\titleformat{\section}{\large\bfseries\scshape\color{PaperInk}}{\thesection}{0.8em}{}
\titleformat{\subsection}{\normalsize\bfseries\color{PaperInk}}{\thesubsection}{0.7em}{}
\titleformat{\subsubsection}{\normalsize\itshape\bfseries\color{PaperInk}}{\thesubsubsection}{0.6em}{}
\titlespacing*{\section}{0pt}{14pt}{5pt}
\titlespacing*{\subsection}{0pt}{10pt}{3pt}
\titlespacing*{\subsubsection}{0pt}{7pt}{2pt}

\newcommand{\sys}{\mbox{\textsc{TriShard}}}
\newcommand{\layersplit}{\textsc{Layer-split}}

\hypersetup{
  pdftitle={TriShard: Breaking the KV Capacity Wall in Context Parallelism for Long-Context LLM Serving},
  pdfauthor={Hao Yin, Yichen Wang, Fangyong Jin, Hanrui Zhang, Junping Zhao},
  pdfkeywords={LLM Serving, Context Parallelism, KV Cache Sharding, Sparse Attention, Disaggregated Inference}
}

\begin{document}

\thispagestyle{plain}
\vspace*{-0.38in}
\hrule height 1.6pt
\vspace{0.10in}
{\centering
  {\LARGE\bfseries\color{PaperInk}
    TriShard: Breaking the KV Capacity Wall in\\[0.18em]
    Context Parallelism for Long-Context LLM Serving\par}
  \vspace{0.10in}
  {\normalsize\bfseries\color{PaperInk}
    Hao Yin \quad Yichen Wang \quad Fangyong Jin \quad Hanrui Zhang \quad Junping Zhao$^{\dagger}$\par}
  \vspace{0.04in}
  {\normalsize\color{PaperInk} Rank Computing\par}
}
\begingroup
\renewcommand{\thefootnote}{\fnsymbol{footnote}}%
\footnotetext[2]{Corresponding author: \href{mailto:zhaojp@siflow.cn}{\texttt{zhaojp@siflow.cn}}}%
\endgroup
\vspace{0.08in}
\hrule height 0.6pt
\vspace{0.10in}

{\centering\normalsize\bfseries\scshape Abstract\par}
\vspace{0.03in}
\begin{list}{}{\leftmargin=0.22in\rightmargin=0.22in\topsep=0pt\partopsep=0pt\parsep=3.5pt}
\item\relax\small
Context Parallelism (CP) accelerates long-context prefill for Mixture-of-Experts (MoE) models with Multi-Head Latent Attention (MLA) and DeepSeek/Dynamic Sparse Attention (DSA).
By partitioning queries across $N_{\mathrm{cp}}$ ranks, it avoids duplicated $O(S^2)$ Indexer scoring.
However, native CP replicates the persistent Key--Value (KV) cache across all ranks, shrinking effective GPU HBM capacity by $N_{\mathrm{cp}}\times$, multiplying Host HiCache DRAM by $N_{\mathrm{cp}}\times$, and complicating Prefill-to-Decode (P$\to$D) transfer.
Within SGLang, layer-wise sharding (\layersplit{}) broadcasts each layer's entire allocated pool regardless of prompt length and lacks Pipeline Parallelism (PP) and joint HiCache+MTP support.
Concurrent upstream \texttt{KVShard} (v0.5.23) instead adopts page-level sequence sharding.
We present \sys{}, an independently developed page-orthogonal persistent KV sharding system that unifies three heterogeneous KV states (MLA latent KV, DSA indexer keys $K_{\mathrm{idx}}$, and MTP draft KV) across all three serving tiers under deterministic page and block striping.
\sys{} pairs shared rank-grouped zero-permute read assembly, dual-stream layer-ahead prefetching, and $1/N_{\mathrm{cp}}$ Host HiCache folding with configurable dynamic scratch buffering and segmented multi-writer P$\to$D staging.
Together, these mechanisms keep intra-CP traffic proportional to active prefix length and compose with PP and HiCache+MTP.

On GLM-5.3 deployments, \sys{} expands logical HBM capacity by $6.68\times$ under TP8+CP8 ($3.30\times$ on capacity-verified TP4$\times$PP2+CP4) and quadruples nominal L1+L2 capacity under CP4.
Combining prefix-proportional read assembly with contiguous P$\to$D staging cuts 256K--512K L1 TTFT by $2.28$--$2.43\times$ and L2 TTFT by up to $42.3\%$ over \layersplit{}.
On closed-loop multi-turn sessions, \sys{} raises tested SLA-compliant concurrency by $3.5\times$ ($2.14\times$ peak SLA-compliant output throughput) over an all-CP P$\to$D Native+HiCache baseline.
Finally, controlled mechanism studies alongside SGLang \texttt{KVShard} (v0.5.23) examine complementary design trade-offs for tight-memory and long-context regimes.
Configurable dynamic scratch buffering bounds scratch within the available KV pool budget and grows on demand. On a tight-HBM node, it initializes a 1M+MTP+staging prefill pool ($1{,}748{,}992$ logical slots, $95.72$\,GB aggregate KV) without static multi-context over-reservation. In same-build toggles at concurrency one, segmented multi-writer P$\to$D staging reduces median TTFT by $22.5\%$--$26.5\%$ on 512K L2 and 900K L1/L2 hits, by $4.2\%$ on 512K L1 hits, and by $0.8\%$ on 900K cold requests.

\end{list}
\vspace{0.02in}

\section{Introduction}
\label{sec:intro}

Repository-scale coding agents, deep research workflows, and persistent multi-turn assistants push production Large Language Model (LLM) serving into the 128K--1M token regime.
At these context lengths, frontier models such as DeepSeek-V3.2~\citep{deepseekai2025deepseekv32} and the GLM-5.x family~\citep{glm5team2026glm5} pair Mixture-of-Experts (MoE) backbones with Multi-Head Latent Attention (MLA)~\citep{deepseekai2024deepseekv2,deepseekai2024deepseekv3} and DeepSeek/Dynamic Sparse Attention (DSA)~\citep{deepseekai2025deepseekv32}.
In production, these models run on disaggregated Prefill--Decode (PD) architectures~\citep{zhong2024distserve,patel2024splitwise,qin2024mooncake,jiang2025hexgen2,jiang2025hexgen3} paired with hierarchical host-memory prefix caching (HiCache). This separation isolates compute-bound prefill from latency-sensitive decode while reusing multi-turn conversation histories.
Within the prefill tier, pure Tensor Parallelism (TP) duplicates the $O(S^2)$ DSA Indexer across ranks and under-utilizes hardware tiles as TP grows. Data-Parallel (DP) attention avoids duplication, but isolates per-rank KV pools and leaves peer ranks idle under sparse agentic arrivals; in our measurements, this degrades single-request TTFT by up to $6.74\times$ (\S\ref{sec:bg_cp}).
Context Parallelism (CP) resolves this compute bottleneck by partitioning query tokens across $N_{\mathrm{cp}}$ ranks. It reaches up to $2.26\times$ end-to-end prefill speedup at 128K context and makes TP+CP the standard prefill setup, but introduces a memory capacity problem.

Enabling CP with replicated KV storage produces a \emph{persistent KV cache capacity wall}.
Each CP rank must observe the complete key--value history (both MLA latent vectors and DSA indexer key descriptors $K_{\mathrm{idx}}$) to score and attend to its local query slice. Native CP therefore replicates the entire persistent KV pool identically across all $N_{\mathrm{cp}}$ GPUs.
As our parametric system memory modeling in Section~\ref{sec:modeling} quantifies for GLM-5.3 FP8 ($47.7$\,KB/token compact KV payload), this $N_{\mathrm{cp}}$-way duplication cascades across all three serving memory tiers:
(1)~effective GPU HBM (L1) capacity drops by $N_{\mathrm{cp}}\times$: Cluster~A (our controlled 8-GPU prefill node) fits only $338.7$K logical tokens under CP=8, and any configuration whose per-GPU net KV budget falls below the 1M-token footprint ($u < 1$) cannot hold a single 1M context;
(2)~independent per-rank Host HiCache (L2) pools multiply host DRAM consumption by $N_{\mathrm{cp}}\times$ for identical prefix tokens; and
(3)~unpartitioned Prefill-to-Decode (P$\to$D) transfer either bottlenecks on rank~0 ($50.3$\,KB/token) or requires explicit rank coordination to avoid redundant writes.
In MoE+DSA models, sharding only MLA KV while leaving $K_{\mathrm{idx}}$ replicated also forfeits ${\sim}29\%$ of the theoretical $8\times$ HBM expansion at CP=8.

Existing KV sharding designs do not satisfy all constraints of MoE+DSA prefill.
Decode-centric sequence sharding (Helix Parallelism~\citep{bhatia2025helix} and vLLM's block/token-interleaved PCP/DCP~\citep{vllm_cp_interleave}) targets autoregressive attention reductions, and remote-tier CP sharding~\citep{ibrahim2026remotekv} targets external storage lookup. Neither addresses global-view DSA Indexer prefill with zero-permute HBM prefetching and unified in-engine L1/L2 folding.
By contrast, SGLang \layersplit{} (official layer-split mode~\citep{sglang_pr29421}) shards KV across transformer layers to recover HBM capacity, but introduces two limitations in the GPU implementation we evaluated:
(i)~\emph{pool-proportional broadcast overhead}: each layer broadcasts its \emph{entire allocated KV pool} ($O(C_{\mathrm{L1}})$) on every forward pass regardless of active prompt length or cache misses, which inflates long-context and cold-miss TTFT; and
(ii)~\emph{layer-index coupling}: binding shard ownership to layer placement prevents composition with Pipeline Parallelism (PP) and causes cross-subsystem host-layer index conflicts when Host HiCache and Multi-Token Prediction (MTP) speculative decoding~\citep{deepseekai2024deepseekv3,leviathan2023speculative} run together (an engineering constraint detailed in \S\ref{sec:bg_designspace}).
Concurrently, the SGLang community developed \texttt{KVShard}, a page-level sequence-dimension KV sharding effort. Its public history began in May 2026 (PR~\#25846~\citep{sglang_kvshard_25846}), followed by a redesigned prototype in July 2026 (PR~\#30501~\citep{sglang_kvshard_30501}) with owner-local writes, side-stream layer-ahead \texttt{AllGather}, and ownership-filtered P$\to$D transfer. Staged merges later added DSA, MTP, CPU HiCache, and Zero-SM \texttt{AllGather} support in SGLang v0.5.23~\citep{sglang_kvshard_42973} and the November 2, 2026 LMSYS blog~\citep{lmsys_hicache_2026} (\S\ref{sec:related}).
Our primary SGLang capacity, NIAH, and multi-turn benchmarks (\S\ref{sec:eval_cap}--\S\ref{sec:eval_ablation}) evaluate \layersplit{} and Native baselines. Section~\ref{sec:eval_kvshard} then presents controlled architectural case studies with SGLang \texttt{KVShard} (v0.5.23) focused on scratch provisioning and staged P$\to$D transfer.

To address the limitations of replicated KV storage and layer-wise sharding on memory-constrained enterprise clusters, we independently designed and implemented \sys{}. This page-orthogonal persistent KV sharding architecture unifies three heterogeneous KV states across the three serving memory and transfer tiers while decoupling physical KV placement from transformer layers.
We explicitly recognize the technical overlap with upstream SGLang \texttt{KVShard} in page-level arithmetic KV sharding, owner-local writes, owner-grouped zero-permute page-table remapping, and side-stream layer-ahead \texttt{AllGather} prefetching. This technical report does not claim exclusive originality or priority over the general concept of CP KV sharding or these shared mechanisms.
Instead, it focuses on our end-to-end production system design, configurable dynamic scratch buffering for tight-HBM 1M deployments, segmented multi-writer P$\to$D staging, and empirical attribution across evaluated baselines.
\sys{} leaves logical page addressing unchanged for the scheduler, radix prefix tree, and global layer indices ($0 \dots L$), applying a single deterministic, consensus-free striped ownership rule across MLA latent KV, DSA $K_{\mathrm{idx}}$, and MTP draft states. The rule operates at $64$-token physical page granularity in our paged production deployments (\S\ref{sec:eval_kvshard}) and at $16$-token block stripes under single-token logical paging (\S\S\ref{sec:eval_cap}--\ref{sec:eval_ablation}).
During prefill writes, every rank filters and stores only its owned blocks while joining balanced P$\to$D transfers via contiguous send-buffer staging ($6.43$\,KB/token/rank).
During prefill reads, each rank gathers only the active request's $S_{\mathrm{hit}}$ cached prefix tokens into an on-demand dynamic scratch pair. A rank-regularized \texttt{AllGather} layout eliminates post-gather permute copies, and dual-stream layer-ahead prefetching hides collective traffic behind layer compute whenever per-layer compute exceeds intra-node interconnect gather latency.
Because this page-level mapping is orthogonal to layers, Host HiCache folds by $1/N_{\mathrm{cp}}$ without cross-rank coordination, and both PP and joint HiCache+MTP run without layer remapping.

We make three contributions:
\begin{itemize}[leftmargin=1.4em,itemsep=3pt,topsep=2pt]
  \item \textbf{Three-Tier Redundancy, Scratch-Inversion \& Communication Modeling (\S\ref{sec:modeling}, \S\ref{sec:scratch_design}, \S\ref{sec:costmodel}):} We quantify HBM, Host HiCache, and P$\to$D duplication plus the DSA $K_{\mathrm{idx}}$ non-sharding penalty on GLM-5.3 FP8 via a hardware-agnostic HBM model. We also model the layer-count asymmetry across Main MLA, DSA Indexer, and MTP draft KV states and formalize the scratch-inversion condition ($M_{\mathrm{budget}} \ge S \cdot c_{\mathrm{stage}}/N_{\mathrm{cp}} + M_{\mathrm{scratch}}$) across $80$\,GB and $141$\,GB HBM envelopes. Closed-form capacity and intra-CP communication laws then contrast Native Replication, \layersplit{}, and \sys{}.
  \item \textbf{Page-Orthogonal Architecture, Configurable Dynamic Scratch Buffering \& Sharded Multi-Writer P$\to$D Staging (\S\ref{sec:design}):} \sys{} shards MLA latent KV, DSA $K_{\mathrm{idx}}$, and MTP draft KV under one deterministic page/block-striped mapping. This gives automatic $1/N_{\mathrm{cp}}$ Host HiCache folding and native PP composability, paired with owner-local writes, rank-grouped zero-permute page-table reads, and dual-stream layer-ahead \texttt{AllGather} prefetching. These foundational page-sharding, zero-permute prefetch, and unified DSA/MTP/HiCache mechanisms overlap with concurrent upstream \texttt{KVShard}. Beyond those shared foundations, \sys{} adds two mechanisms for memory-constrained clusters and disaggregated PD serving. First, a \textbf{configurable dynamic scratch buffer} (\S\ref{sec:scratch_design}) pairs dual ping-pong target slots with a single sequential MTP draft slot ($k_{\mathrm{buf}}{=}3$) and exposes a tunable multi-request prefix workspace ceiling on high-memory nodes. On tight-HBM nodes, it automatically bounds scratch reservation within the persistent KV pool budget to prioritize single-request 1M initialization without static multi-context over-reservation, growing lazily on demand from a ${\sim}75$\,MiB/GPU startup footprint. Second, \textbf{sharded multi-writer P$\to$D staging} (\S\ref{sec:write_pd}) packs each CP rank's scattered target/draft MLA and sparse $K_{\mathrm{idx}}$ pages into 32K-aligned contiguous segments once on a dedicated stream. Each rank fans those packed segments out concurrently over RDMA to Decode peers, which scatter the multi-writer fan-in buffer back into paged Decode pools on GPU.
  \item \textbf{Production-Scale Evaluation \& Controlled Architectural Case Studies (\S\ref{sec:eval}):} On Cluster~A and Cluster~B running GLM-5.3, \sys{} expands HBM by $6.68\times$ (TP8+CP8, $338.7$K $\to$ $2.26$M logical tokens) and $3.30\times$ (TP4$\times$PP2+CP4, $543.6$K $\to$ $1.79$M tokens, capacity-verified), plus $4\times$ nominal L1+L2 expansion (${\sim}5$M $\to$ ${\sim}20$M tokens). Combining prefix-proportional read assembly with contiguous P$\to$D staging cuts 256K--512K L1 TTFT by $2.28$--$2.43\times$ and L2 TTFT by up to $42.3\%$ vs.\ \layersplit{}. On closed-loop multi-turn sessions, \sys{} raises tested SLA-compliant concurrency by $3.5\times$ ($2.14\times$ peak SLA-compliant output throughput) over an all-CP P$\to$D Native+HiCache baseline. Two controlled case studies with SGLang \texttt{KVShard} (v0.5.23) (\S\ref{sec:eval_kvshard}) further evaluate tight-HBM 1M+MTP prefill pool initialization on Cluster~A and three-way plus same-build toggle ablations of segmented multi-writer P$\to$D staging on Cluster~B.
\end{itemize}

\section{Background and System Memory Modeling}
\label{sec:modeling}

This section explains why Context Parallelism (CP) is needed for MoE+DSA long-context prefill (\S\ref{sec:bg_cp}), models how native CP replication causes cascading three-tier memory redundancy across HBM, Host HiCache, and P$\to$D transfer (\S\ref{sec:bg_modeling}), and compares the persistent KV layout design space (\S\ref{sec:bg_designspace}).

\subsection{Why Context Parallelism Over Pure TP and DP Attention}
\label{sec:bg_cp}

Modern sparse long-context models such as GLM-5.3~\citep{glm5team2026glm5} decouple token selection from attention execution.
It comprises 78 transformer layers (3 dense and 75 MoE layers), 576-byte MLA latent KV per layer, and 21 DSA Indexer layers carrying 132-byte indexer key descriptors $K_{\mathrm{idx}}$.
For an input sequence of length $S$, Sparse MLA attends only to the top-$k$ selected historical tokens ($k{=}2{,}048$), reducing core attention complexity to $O(S \cdot k)$.
However, identifying those top-$k$ keys requires the DSA Indexer to compute full-sequence causal relevance scores over all historical keys, which retains $O(S^2)$ complexity.

Under pure Tensor Parallelism (TP), sharding attention heads across $N_{\mathrm{tp}}$ ranks does not parallelize the DSA Indexer: each TP rank duplicates the full-sequence $O(S^2)$ Indexer scoring and top-$k$ selection.
On modern matrix-acceleration hardware, sparse MLA kernels also require 128-head alignment padding; as $N_{\mathrm{tp}}$ increases, per-rank head counts shrink below the optimal tile width, reducing matrix-unit utilization.
Context Parallelism (CP) resolves both bottlenecks by partitioning query tokens round-robin across $N_{\mathrm{cp}}$ ranks (token index $i \bmod N_{\mathrm{cp}}$).
Each CP rank independently performs Indexer scoring, top-$k$ selection, and Sparse MLA on its $1/N_{\mathrm{cp}}$ query slice while reading the complete $K_{\mathrm{idx}}$ and main KV context.

\begin{figure}[t]
\centering
\includegraphics[width=0.94\textwidth]{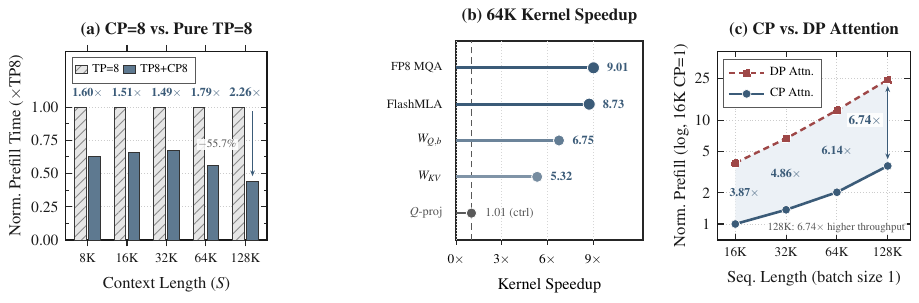}
\caption{\textbf{Empirical Motivation for Context Parallelism Over Pure TP and DP Attention.} \textbf{(a)} Clean prefill latency normalized to pure TP=8 ($1.00\times$) on an 8-GPU enterprise node (GLM-5.1 FP8, BF16 KV): enabling CP=8 reduces 128K prefill latency to $0.443\times$ ($2.26\times$ end-to-end speedup, $-55.7\%$; $1.49$--$2.26\times$ across 8K--128K). \textbf{(b)} 64K kernel-replay speedup breakdown: CP accelerates the FP8 MQA Indexer scoring kernel ($9.01\times$), sparse FlashMLA ($8.73\times$), $W_{Q,b}$ ($6.75\times$), and $W_{KV}$ ($5.32\times$), while the non-CP $Q$-projection control stays invariant ($1.01\times$). \textbf{(c)} Single-request CP vs.\ DP attention scaling normalized to 16K CP ($1.00\times$) on an 8-GPU enterprise node (GLM-5.2 with half-layer weight sharing for compute-only benchmarking; batch size $1$, chunk $= 32\text{K}$): DP leaves peer ranks idle during attention, trailing CP by $3.87\times$ at 16K ($3.87\times$ vs.\ $1.00\times$) up to $6.74\times$ at 128K ($24.41\times$ vs.\ $3.62\times$; $6.74\times$ lower throughput).}
\label{fig:cp_motivation}
\end{figure}

Figure~\ref{fig:cp_motivation}(a) measures this scaling on an 8-GPU enterprise node running GLM-5.1 FP8 (BF16 KV). GLM-5.1, GLM-5.2, and GLM-5.3 share the same MoE+MLA+DSA sparse-attention architectural family, so these compute-scaling profiles characterize the same prefill execution bottleneck evaluated on GLM-5.3 in subsequent sections. Enabling CP=8 cuts clean prefill latency across all sequence lengths relative to pure TP=8: from $0.625\times$ ($1.60\times$ speedup) at 8K through $0.559\times$ ($1.79\times$) at 64K down to $0.443\times$ ($2.26\times$, $-55.7\%$) at 128K.
Kernel replay at 64K (Figure~\ref{fig:cp_motivation}(b)) breaks down this speedup: the FP8 MQA Indexer scoring kernel accelerates by $9.01\times$, sparse FlashMLA (top-$k{=}2{,}048$) by $8.73\times$, and the MLA low-rank query/KV projection GEMMs $W_{Q,b}$ and $W_{KV}$ by $6.75\times$ and $5.32\times$, respectively. By contrast, the unsharded $Q$-projection control outside the CP query partition stays at $1.01\times$.
In full engine profiling at 64K, total attention-stage runtime drops by $7.13\times$ while MoE GEMM time remains invariant (${\sim}1\times$).
CP is therefore necessary for competitive long-context Time-To-First-Token (TTFT).

\paragraph{Why Not Data-Parallel (DP) Attention on the Prefill Tier?}
Data-Parallel (DP) attention avoids cross-rank KV replication by letting each DP rank run independent requests with its own private KV pool.
In practice, DP attention falls short for long-context serving on capacity-constrained enterprise accelerators for two reasons:
\begin{enumerate}[leftmargin=1.6em,itemsep=2pt,topsep=2pt]
  \item \textbf{Isolated Per-Rank KV Pools Cannot Pool HBM for 1M Context:} Although DP attention eliminates inter-rank KV duplication, each rank's KV pool is private to requests routed to that rank and cannot be aggregated across GPUs. Whenever a single rank's net KV budget falls below the 1M-token footprint of its pipeline stage ($u < 1$ in \S\ref{sec:bg_modeling}; e.g., $338.7$K logical tokens under TP8 or $543.6$K under TP4$\times$PP2 on Cluster~A), an isolated DP rank still cannot hold a single 1M-token context.
  \item \textbf{Compute Under-Utilization and TTFT Degradation Under Sparse Arrivals:} In agentic and interactive multi-turn workloads, user think times and external tool-call latencies space out arrivals, so only one or two long-context requests are often active in prefill at once. Under DP attention, a single request runs its entire attention and $O(S^2)$ Indexer stage on one DP rank while peer ranks sit idle, inflating TTFT relative to TP+CP. Figure~\ref{fig:cp_motivation}(c) compares TP8+CP8 against DP=8 attention on an 8-GPU enterprise node running GLM-5.2 (batch size $1$, chunk size $32\text{K}$, normalized to 16K CP $= 1.00\times$). CP outperforms DP by $\mathbf{3.87\times}$ at 16K ($1.00\times$ vs.\ $3.87\times$), $\mathbf{4.86\times}$ at 32K ($1.37\times$ vs.\ $6.65\times$), $\mathbf{6.14\times}$ at 64K ($2.02\times$ vs.\ $12.44\times$), and up to $\mathbf{6.74\times}$ at 128K ($3.62\times$ vs.\ $24.41\times$, or $6.74\times$ higher prefill throughput). To isolate compute scaling up to 128K on a single 8-GPU node without weight-capacity overflow, half of the transformer layers share weight pointers with the other half; this affects output accuracy but preserves compute and communication profiles. DP can approach TP+CP aggregate throughput only under high concurrency, when every DP rank runs active long-context requests under balanced load and cache-aware routing. On memory- and compute-constrained enterprise nodes, however, limited per-rank KV capacity and single-rank attention compute prevent sustaining that concurrency under strict TTFT and TPOT SLAs. Pushing load higher triggers per-rank KV exhaustion or queuing violations, so DP=8 stays under-utilized in practice. \textbf{TP+CP} therefore remains the preferred prefill mode, which motivates persistent KV sharding across CP ranks.
\end{enumerate}

\paragraph{Single-Request Capacity Under Tight HBM Budgets.}
For a single long-context request, feasibility depends on the persistent KV storage accessible to that request within a pipeline stage.
In the DP attention layout considered above, requests use rank-local KV pools, so spare memory on other DP ranks cannot accommodate a request that exceeds its assigned rank's pool.
Native CP distributes attention computation across ranks, but retains a full persistent copy on every rank.
Sharding persistent KV across CP ranks allows a single request to draw on their aggregate persistent capacity, provided that the temporary scratch memory reserved to reassemble each layer still leaves enough room for the shards (\S\ref{sec:scratch_design}, \S\ref{sec:eval_kvshard}).
This joint constraint governs prefill tiers serving one or a few ultra-long contexts under tight per-GPU HBM budgets.

\subsection{Parametric System Memory Modeling and Cascading Three-Tier Redundancy}
\label{sec:bg_modeling}

Despite its compute benefits, native CP serving incurs an $N_{\mathrm{cp}}\times$ memory penalty because every rank stores an identical copy of the persistent KV cache.
To analyze this capacity wall independently of any specific GPU SKU, let $M_{\mathrm{hbm}}$ denote the per-GPU HBM capacity, $W_{\mathrm{model}}$ the total model weight footprint, and $M_{\mathrm{rt}}$ the per-GPU static and dynamic runtime budget (activations, CUDA graphs, and communication workspaces).
Under tensor parallelism $N_{\mathrm{tp}}$ and pipeline parallelism $N_{\mathrm{pp}}$, the net per-GPU HBM budget available for persistent KV storage is:
\begin{equation}
  M_{\mathrm{gpu}} = M_{\mathrm{hbm}} - \frac{W_{\mathrm{model}}}{N_{\mathrm{tp}} N_{\mathrm{pp}}} - M_{\mathrm{rt}},
  \qquad
  u = \frac{M_{\mathrm{gpu}}}{1\text{M} \cdot c_{\mathrm{kv}} / N_{\mathrm{pp}}},
  \label{eq:param_hbm}
\end{equation}
where $c_{\mathrm{kv}}$ is the full-model per-token KV payload and $u$ is the dimensionless \emph{normalized per-GPU net KV budget} measured in units of one 1M-token context per pipeline stage.
For \textbf{GLM-5.3 FP8} with FP8 (E4M3) KV quantization, these model-inherent parameters are:
\begin{itemize}[leftmargin=1.4em,itemsep=2pt,topsep=2pt]
  \item \textbf{Model weights:} $W_{\mathrm{model}} = 703.7$\,GB total across 78 layers ($88.0$\,GB/GPU at $N_{\mathrm{tp}}{=}8, N_{\mathrm{pp}}{=}1$).
  \item \textbf{Per-token KV payload:} $c_{\mathrm{kv}} = 78{\times}576\text{\,B}$ (MLA latent) $+ 21{\times}132\text{\,B}$ (DSA $K_{\mathrm{idx}}$) $= 47{,}700\text{\,B} \approx \mathbf{47.7\text{\,KB/token}}$ pure compact payload (decimal $\text{KB}=10^3\text{\,B}$, $\text{GB}=10^9\text{\,B}$). Including quantization scales, alignment padding, and transfer metadata, effective P$\to$D and host-pool row footprints measure ${\sim}50.3$--$51.4$\,KB/token. In the physical FlashMLA FP8 layout analyzed in \S\ref{sec:scratch_design} and \S\ref{sec:eval_kvshard}, each active layer uses $656$\,B for MLA latent plus $132$\,B for $K_{\mathrm{idx}}$, totaling $53{,}940$\,B/token for the 78-layer target model and $c_{\mathrm{phys}} = 54{,}728$\,B/token with one MTP draft layer. A single 1M-token context therefore requires $\mathbf{47.7\text{\,GB}}$ of compact logical KV payload ($53.45$\,GiB in physical FlashMLA+MTP layout at $2^{20}$ tokens).
\end{itemize}

\begin{figure}[t]
\centering
\includegraphics[width=\textwidth]{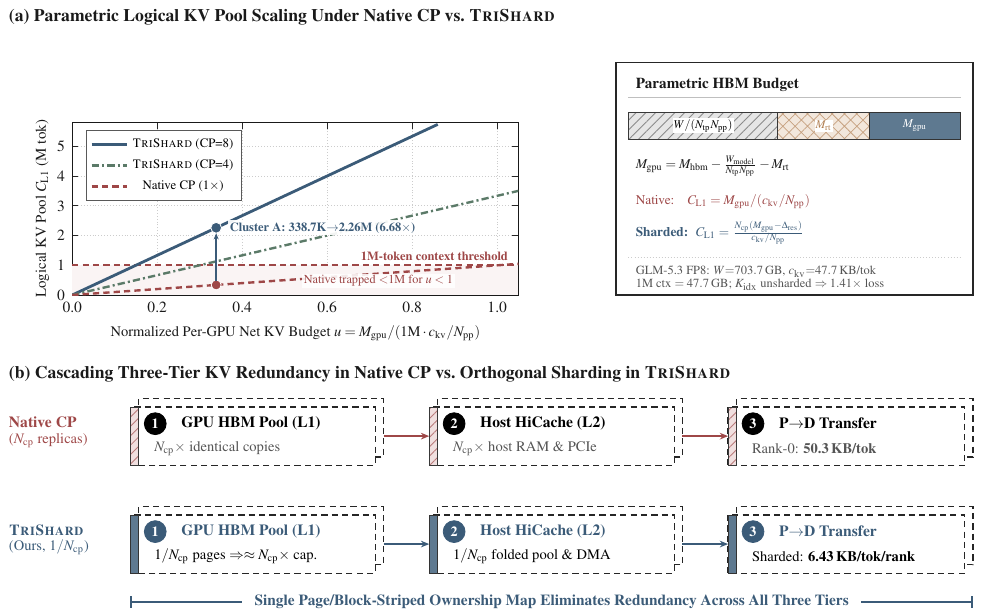}
\caption{\textbf{Parametric System Memory Modeling \& Cascading Three-Tier Redundancy for GLM-5.3 FP8 ($W_{\mathrm{model}}{=}703.7$\,GB, $c_{\mathrm{kv}}{=}47.7$\,KB/token).} \textbf{(a)} Hardware-agnostic logical KV pool scaling vs.\ normalized per-GPU net KV budget $u = M_{\mathrm{gpu}}/(1\text{M}\cdot c_{\mathrm{kv}}/N_{\mathrm{pp}})$: Native CP scales at $1\times$ and stays below 1M tokens whenever $u < 1$, whereas \sys{} multiplies capacity by $N_{\mathrm{cp}}(1{-}\rho)$ (expanding Cluster~A at $u{=}0.3387$ from $338.7$K to $2.26$M tokens, $6.68\times$). Right inset summarizes the parametric per-GPU HBM budget decomposition. \textbf{(b)} Native CP replication cascades $N_{\mathrm{cp}}\times$ redundancy from GPU HBM (L1) into Host HiCache (L2) and P$\to$D transfer; \sys{} eliminates redundancy across all three tiers simultaneously.}
\label{fig:redundancy_modeling}
\end{figure}

Figure~\ref{fig:redundancy_modeling}(a) plots the resulting logical HBM pool capacity $C_{\mathrm{L1}}$ as a function of $u$ from Equation~\eqref{eq:param_hbm}:
\begin{enumerate}[leftmargin=1.6em,itemsep=2pt,topsep=2pt]
  \item \textbf{Native CP hits the 1M-context wall whenever $u < 1$ (including PP-scaled clusters):} Under Native CP replication, every rank holds an identical copy of its stage's layers. Logical capacity is capped at $C_{\mathrm{L1}}^{\mathrm{Native}} = u \cdot 1\text{M}$ tokens regardless of $N_{\mathrm{cp}}$. On HBM-constrained accelerators where $M_{\mathrm{hbm}} \lesssim W_{\mathrm{model}}/N_{\mathrm{tp}} + M_{\mathrm{rt}}$, operators add Pipeline Parallelism ($N_{\mathrm{pp}} > 1$) to fit model weights and runtime workspaces. Yet whenever the remaining per-GPU net KV budget stays below one ($u < 1$), Native CP still cannot hold a single 1M-token context. Because \sys{} shards orthogonally to pipeline stages, it recovers near-$N_{\mathrm{cp}}\times$ capacity per stage along the $N_{\mathrm{cp}}(1{-}\rho)$ trend in Figure~\ref{fig:redundancy_modeling}(a). This scaling is capacity-verified at $3.30\times$ ($543.6$K $\to$ $1.79$M tokens) under TP4$\times$PP2+CP4 on Cluster~A (\S\ref{sec:eval_cap}), with a ${\sim}1\%$ higher reserve fraction under PP than the CP4 curve's $3.34u$ slope (projected from TP8's $\rho \approx 16.5\%$).
  \item \textbf{Concrete production operating point (Cluster~A, TP8+CP8):} On Cluster~A (an 8-GPU enterprise prefill node using a fixed static memory fraction), holding $W_{\mathrm{model}}/8 = 88.0$\,GB/GPU of FP8 weights and runtime workspaces $M_{\mathrm{rt}}$ leaves a net per-GPU KV budget of $u = 0.3387$. Under Native CP8 replication, all 8 ranks store identical copies, which limits cluster-wide logical capacity to $\mathbf{338{,}688}$ tokens ($338.7$K, or $34\%$ of a single 1M context). Sharding persistent KV across all 8 CP ranks incurs a bounded static reserve fraction $\rho = \Delta_{\mathrm{res}}/M_{\mathrm{gpu}} \approx 16.5\%$ for NCCL contexts, P$\to$D send-buffer staging, and metadata (\S\ref{sec:costmodel}). Even with this reserve, \sys{} expands the same hardware's logical pool to $\mathbf{2{,}262{,}528}$ tokens ($2.26$M, $\mathbf{6.68\times}$). This pushes $C_{\mathrm{L1}}$ past the 1M threshold and leaves headroom for concurrent multi-turn serving.
\end{enumerate}

As Figure~\ref{fig:redundancy_modeling}(b) shows, native replication wastes memory beyond HBM across a \textbf{cascading three-tier redundancy}:
\begin{itemize}[leftmargin=1.4em,itemsep=2pt,topsep=2pt]
  \item \textbf{Tier~1 (GPU HBM / L1):} Every token is physically written $N_{\mathrm{cp}}$ times across GPUs. Storing $N_{\mathrm{tok}}$ logical tokens requires $N_{\mathrm{cp}} \cdot N_{\mathrm{tok}} \cdot c_{\mathrm{kv}}$ bytes of aggregate HBM; $(N_{\mathrm{cp}}-1)/N_{\mathrm{cp}}$ ($87.5\%$ at CP=8) of KV HBM goes to duplicate copies.
  \item \textbf{Tier~2 (Host DRAM HiCache / L2):} Standard hierarchical KV offloading binds each GPU rank to an independent host-memory pool. Because every rank's HBM contains the same $N_{\mathrm{tok}}$ tokens, every rank evicts and caches those same $N_{\mathrm{tok}}$ tokens into host RAM. Host HiCache DRAM usage therefore grows by $N_{\mathrm{cp}}\times$ (e.g., $8\times$ host DRAM wasted at CP=8); this shrinks L2 session capacity and triggers premature cache eviction under multi-turn workloads.
  \item \textbf{Tier~3 (Disaggregated P$\to$D Transfer):} When transferring computed KV states from a CP Prefill instance to a TP Decode instance, native single-rank transfer funnels all $50.3$\,KB/token through rank~0 and creates an $N_{\mathrm{cp}}\times$ egress bottleneck. Uncoordinated all-rank transfers instead risk redundant network writes unless explicitly partitioned.
\end{itemize}

In MoE+DSA models, sharding \emph{only} the main MLA KV while leaving $K_{\mathrm{idx}}$ replicated also undercuts capacity gains.
On GLM-5.3, the compact payload is $47{,}700$\,B/token across 78 transformer layers (21 full Indexer layers and 57 shared-topk layers with shared-layer $K_{\mathrm{idx}}$ slots elided). Leaving $K_{\mathrm{idx}}$ replicated across CP ranks inflates the effective per-token footprint by $(47{,}700 + (N_{\mathrm{cp}}{-}1){\times}21{\times}132)/47{,}700$: $\mathbf{1.17\times}$ at CP=4 and $\mathbf{1.41\times}$ at CP=8. This forfeits ${\sim}29\%$ of the theoretical $8\times$ capacity expansion and caps it at $5.69\times$.
Breaking the capacity wall therefore requires unified sharding of both main MLA KV and DSA $K_{\mathrm{idx}}$ across all three tiers.

\subsection{Persistent KV Layout Design Space}
\label{sec:bg_designspace}

\begin{figure}[t]
\centering
\includegraphics[width=\textwidth]{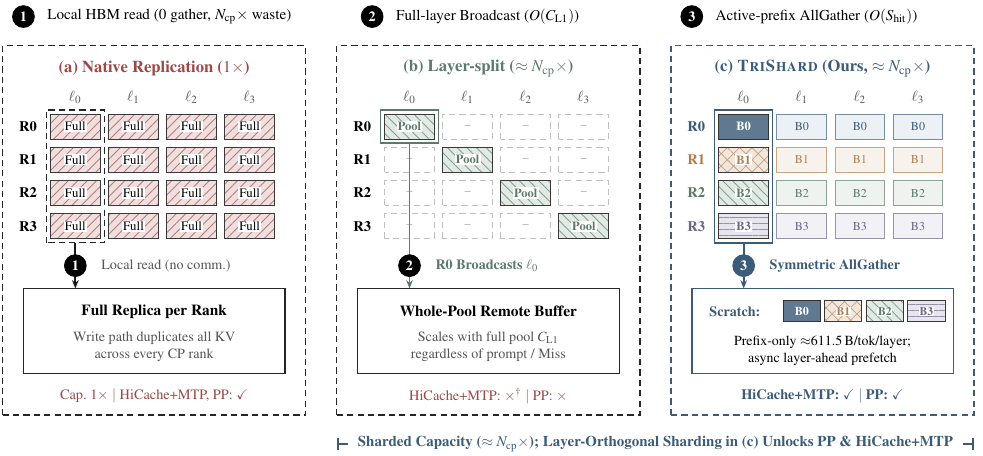}
\caption{\textbf{Comparison of Persistent KV Storage Architectures under Context Parallelism.} \textbf{Left:} Native Replication stores $N_{\mathrm{cp}}\times$ identical copies across HBM and Host HiCache, capping Cluster~A's logical capacity at $338.7$K tokens. \textbf{Center:} \layersplit{} shards by layer ($L / N_{\mathrm{cp}}$ layers/rank) but broadcasts each layer's entire allocated KV pool ($O(C_{\mathrm{L1}})$ regardless of sequence length) and encounters PP and simultaneous HiCache+MTP integration constraints ($^\dagger$engineering layer-index coupling; see text). \textbf{Right:} \sys{} shards orthogonally by contiguous token pages or blocks, gathers only the active $S_{\mathrm{hit}}$ cached prefix tokens ($O(S_{\mathrm{hit}})$) via dual-stream prefetch, folds Host HiCache by $1/N_{\mathrm{cp}}$, and composes with PP and HiCache+MTP. Concurrent upstream SGLang \texttt{KVShard} (v0.5.23) belongs to the same page/sequence-sharded paradigm as panel~(c) and is examined separately in \S\ref{sec:eval_kvshard} and \S\ref{sec:related}.}
\label{fig:layout_comparison}
\end{figure}

\begin{figure}[t]
\centering
\includegraphics[width=\textwidth]{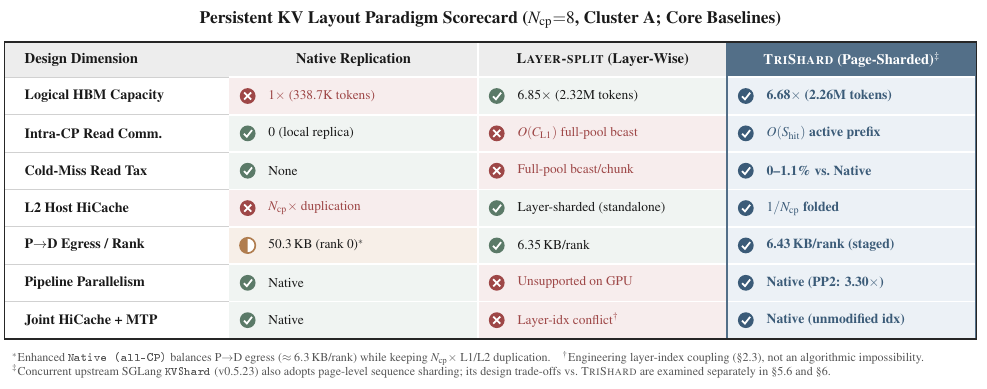}
\caption{\textbf{Persistent KV Layout Paradigm Scorecard ($N_{\mathrm{cp}}{=}8$, Cluster~A; Core Baselines).} Objective icon-coded comparison across three persistent KV layout paradigms (Native Replication, layer-wise \layersplit{}, and page-orthogonal \sys{}), summarizing logical HBM capacity, intra-CP read communication, cold-miss overhead, L2 Host HiCache scaling, P$\to$D egress balance, and production stack composability. Concurrent upstream SGLang \texttt{KVShard} (v0.5.23) also adopts page-level sequence sharding; its design trade-offs with \sys{} are examined in \S\ref{sec:eval_kvshard} and \S\ref{sec:related}.}
\label{fig:design_space}
\end{figure}

Figures~\ref{fig:layout_comparison} and~\ref{fig:design_space} contrast the three design points for persistent KV management under CP:
\begin{enumerate}[leftmargin=1.6em,itemsep=2pt,topsep=2pt]
  \item \textbf{Native Replication} eliminates intra-CP read communication at the cost of $N_{\mathrm{cp}}\times$ redundancy in both HBM and Host HiCache, collapsing logical capacity ($338.7$K tokens on Cluster~A under TP8+CP8).
  \item \textbf{\layersplit{} (Official SGLang Implementation~\citep{sglang_pr29421})} assigns each CP rank a contiguous range of ${\approx}L/N_{\mathrm{cp}}$ full transformer layers. Before executing attention at layer $\ell$, the owning rank broadcasts that layer's \emph{entire allocated} KV pool to all peers. Although this recovers HBM capacity ($2.32$M tokens on Cluster~A), per-step GPU broadcast volume still scales with total pool capacity $C_{\mathrm{L1}}$ rather than active request length $S$. That overhead persists even on short prompts or $100\%$ cold misses (\S\ref{sec:costmodel}).
  \item \textbf{\sys{} (Ours)} decouples sharding from layers by partitioning logical token slots into contiguous pages or blocks ($64$-token physical pages in paged production deployments and $16$-token stripes under single-token logical paging) striped deterministically across CP ranks. This recovers near-identical HBM capacity ($6.68\times$) and cuts intra-CP communication to $O(S_{\mathrm{hit}})$ (e.g., ${\sim}5.5$\,GB/rank received at 128K). It also folds Host HiCache by $1/N_{\mathrm{cp}}$ and stays compatible with PP, P$\to$D disaggregation, and HiCache+MTP.
\end{enumerate}

\paragraph{Note on \layersplit{} Compatibility Constraints.}
In the official upstream GPU implementation~\citep{sglang_pr29421}, \layersplit{} rejects Pipeline Parallelism ($N_{\mathrm{pp}} > 1$).
While \layersplit{} supports standalone Host HiCache (evaluated in \S\ref{sec:eval_niah}) and standalone MTP speculative decoding separately, running both \emph{simultaneously} hits a concrete engineering integration barrier.
Each CP rank stores only $\lceil L / N_{\mathrm{cp}} \rceil$ owned target layers plus one remote broadcast scratch layer. Its Prefill-side Host HiCache pool therefore allocates a compressed local layer dimension (e.g., $\lceil 78 / 4 \rceil + 1 = 21$ host-buffer layers for a 78-layer model at CP=4) and accesses target layers via local host-layer index remapping.
When MTP speculative decoding is enabled simultaneously with Host HiCache, however, the packed draft tail retains global device layer index $\ell = L$ ($78$) and bypasses local remapping in the Prefill-side host backup/reload pool manager. It therefore indexes layer $78$ directly into the 21-layer host buffer and raises an out-of-bounds indexing error (distinct from PD transfer or MTP compute).
We emphasize that this failure stems from \emph{cross-subsystem layer-index coupling and engineering complexity} rather than a fundamental algorithmic impossibility, and we do not claim compatibility itself as a theoretical novelty.
Rather, it reflects a practical advantage of page-orthogonal sharding. \sys{} retains all $L$ target layers plus the packed MTP draft tail on every rank with unmodified global layer indices ($0 \dots L$) and applies one uniform logical-to-physical page map across MLA KV, $K_{\mathrm{idx}}$, and MTP states. Host HiCache offload/reload, MTP verification, and PP stage partitioning therefore operate together without cross-subsystem layer remapping.

\section{System Design: \sys{}}
\label{sec:design}

\sys{} maintains one invariant: \emph{keep logical KV page addressing unchanged for the scheduler, radix prefix tree, and KV lifecycle manager (remapping only per-step kernel page tables onto regularized scratch), while sharding physical KV storage, host offloading, and P$\to$D transfer across CP ranks.}
The rest of this section presents five components: block-striped ownership (\S\ref{sec:ownership}), regularized read assembly with dual-stream prefetch (\S\ref{sec:read_path}), configurable dynamic scratch buffering and memory-budget inversion analysis (\S\ref{sec:scratch_design}), write filtering and segmented multi-writer P$\to$D staging (\S\ref{sec:write_pd}), and co-design with HiCache, MTP, and PP (\S\ref{sec:codesign}).

\subsection{Consensus-Free Block-Striped Ownership}
\label{sec:ownership}

Let $g \in \{0, 1, \dots, M_{\mathrm{log}}-1\}$ denote the global logical slot index allocated by the paged KV manager (e.g., RadixAttention~\citep{zheng2024sglang} or PagedAttention~\citep{kwon2023vllm}), and let $N_{\mathrm{cp}}$ be the context-parallel group size with rank $r \in \{0, \dots, N_{\mathrm{cp}}-1\}$.
Rather than maintaining a distributed directory mapping pages to ranks, \sys{} defines a purely arithmetic, \textbf{consensus-free block-striped ownership mapping} with block size $B$:
\begin{equation}
  \mathrm{owner}(g) = \left\lfloor \frac{g}{B} \right\rfloor \bmod N_{\mathrm{cp}},
  \qquad
  \mathrm{local}(g) = \left\lfloor \frac{g}{B \cdot N_{\mathrm{cp}}} \right\rfloor \cdot B + (g \bmod B).
  \label{eq:ownership}
\end{equation}
To protect each rank's physical row~$0$ as a safe sentinel padding slot without shifting Equation~\eqref{eq:ownership}, the logical allocator excludes at minimum the $N_{\mathrm{cp}}$ sentinel indices $\{g = r \cdot B : r \in \{0, \dots, N_{\mathrm{cp}}-1\}\}$.
In our primary Cluster~A controlled SGLang implementation (page size $P{=}1$ logical RadixAttention addressing with $B{=}16$ block striping), the allocator reserves $2B = 32$ alignment/sentinel rows per rank. On Cluster~A (without MTP), this leaves $282{,}816$ usable rows out of $282{,}848$ allocated rows/rank so every usable block remains $B$-aligned.
In the paged production deployments evaluated with MTP and HiCache (\S\ref{sec:eval_kvshard}, using physical page size $P{=}64$), the same deterministic page-ownership principle operates at the 64-token page granularity across the $N_{\mathrm{cp}}$ ranks (with gather granule $G = N_{\mathrm{cp}} \cdot P$).
When the stripe width equals the physical page size ($B{=}P$), Equation~\eqref{eq:ownership} matches the arithmetic page-interleaved owner/local mapping in upstream SGLang \texttt{KVShard} (from the July 2026 PR~\#30501 prototype~\citep{sglang_kvshard_30501} through v0.5.23~\citep{sglang_kvshard_42973,lmsys_hicache_2026}, where it can also coexist with rotated owner-classed page allocation). We claim no priority over this page mapping.
Every allocated logical slot $g$ therefore maps deterministically to a unique owning rank $\mathrm{owner}(g)$ and a non-zero physical row $\mathrm{local}(g) \in \{1, \dots, M_{\mathrm{phys}}-1\}$ within that rank's local HBM pool of size $M_{\mathrm{phys}} = M_{\mathrm{log}} / N_{\mathrm{cp}}$.

\paragraph{Contiguous Page/Block Granularity Over Single-Token Interleaving.}
Under single-token logical paging ($P{=}1$), a naive $B{=}1$ token-level stripe ($\mathrm{owner}(g) = g \bmod N_{\mathrm{cp}}$) distributes tokens evenly, but fragments contiguous sequence ranges into non-coalesced single-token gathers and scatters during HBM reads, Host HiCache DMA transfers, and RDMA P$\to$D writes.
In paged production deployments ($P{=}64$, where $B{=}P{=}64$), each physical page already forms a contiguous 64-token memory block. Under single-token logical paging ($P{=}1$), grouping $B{=}16$ contiguous slots restores memory-coalesced GPU vectorized loads and PCIe/RDMA burst granularity while maintaining load balance across ranks for requests longer than $B \cdot N_{\mathrm{cp}} = 128$ tokens.
Decode-oriented engines such as vLLM's PCP/DCP (block-interleaved KV partitioning~\citep{vllm_cp_interleave}) also adopt modulo block/token interleaving. Our design instead unifies MLA latent KV, DSA $K_{\mathrm{idx}}$, and MTP states under one page bijection, paired with rank-regularized zero-permute prefill prefetching and three-tier L1/L2/P$\to$D co-design.
In the same-codebase block-size sweep (\S\ref{sec:eval_ablation}), increasing $B$ from $1 \to 8 \to 16$ cuts 128K L1 TTFT to $0.88\times$ ($B{=}8$, $-12.1\%$) and $0.78\times$ ($B{=}16$, $-22.0\%$) relative to $B{=}1$. Increasing further to $B{=}32$ ($0.82\times$) degrades latency slightly due to coarser striping granularity.

\paragraph{Unified Sharding of MLA KV, DSA $K_{\mathrm{idx}}$, and MTP Layers.}
Equation~\eqref{eq:ownership} governs \emph{all} persistent per-token state simultaneously: the 78 layers of MLA latent KV vectors, the 21 layers of 132-byte DSA $K_{\mathrm{idx}}$ tensors, and any auxiliary draft-layer KV buffers required by Multi-Token Prediction (MTP) speculative decoding.
Unifying all three tensors under the same $(\mathrm{owner}(g), \mathrm{local}(g))$ bijection eliminates the $1.41\times$ per-token cell-inflation penalty on GLM-5.3 at CP=8 (Section~\ref{sec:bg_modeling}) and keeps one coherent physical slot lifecycle per rank.

\subsection{Read Path: Regularized Assembly and Dual-Stream Layer-Ahead Prefetch}
\label{sec:read_path}

\begin{figure}[t]
\centering
\includegraphics[width=\textwidth]{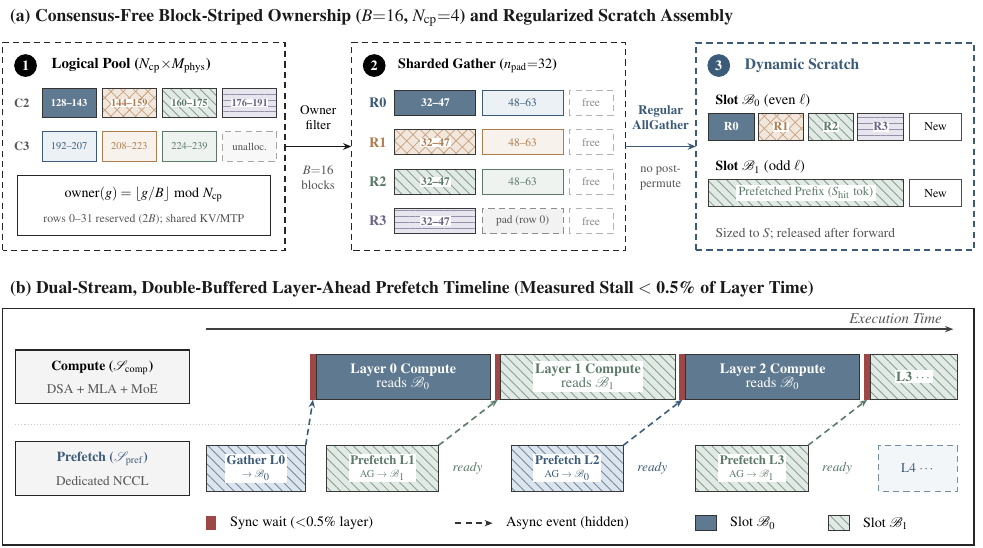}
\caption{\textbf{\sys{} Core Execution Mechanism.} \textbf{(a)} Consensus-free $B{=}16$ block-striped ownership mapping (showing two illustrative $B{=}16$ logical stripe cycles, Cycles 2--3, starting at $g{=}128$, past the $2B{=}32$ reserved alignment/sentinel rows 0--31 per rank) and regularized two-slot scratch assembly ($\mathcal{B}_0, \mathcal{B}_1$): each rank gathers only the active request's $S_{\mathrm{hit}}$ cached prefix tokens (padded to $n_{\mathrm{pad}}{=}32$ via protected row~$0$) into a contiguous rank-regularized buffer so \texttt{AllGather} executes directly without post-gather permute copies (panel~(a) depicts per-step transient release in the $P{=}1, B{=}16$ build; \S\ref{sec:scratch_design} details monotonic retention under $P{=}64$). \textbf{(b)} Dual-stream layer-ahead prefetch timeline: the auxiliary prefetch stream ($\mathcal{S}_{\mathrm{pref}}$) overlaps layer $\ell{+}1$'s \texttt{AllGather} with layer $\ell$'s sparse MLA + MoE compute on the compute stream ($\mathcal{S}_{\mathrm{comp}}$), holding inter-layer synchronization stall to $<0.5\%$ of layer compute time.}
\label{fig:sharding_pipeline}
\end{figure}

When a request hits cached prefixes of length $S_{\mathrm{hit}}$ (in HBM L1 or freshly promoted from Host HiCache L2), each CP rank holds only $1/N_{\mathrm{cp}}$ of the required historical KV pages locally. Attention and the DSA Indexer, however, require a contiguous view of all $S_{\mathrm{hit}}$ prefix tokens plus the current chunk's $S_{\mathrm{new}}$ tokens at layer $\ell$.
\sys{} avoids post-gather data copies and hides intra-CP collective latency through rank-regularized scratch assembly and dual-stream layer-ahead prefetching (Figure~\ref{fig:sharding_pipeline}, Algorithm~\ref{alg:prefetch}). The underlying scratch memory budget is managed by the configurable dynamic scratch allocator in \S\ref{sec:scratch_design}.

\begin{algorithm}[t]
\caption{\sys{} Layer-Ahead Dual-Stream Prefetch \& Regularized Assembly}
\label{alg:prefetch}
\small
\begin{algorithmic}[1]
\Require Active prefix logical indices $\mathcal{G}$ (length $S_{\mathrm{hit}}$); layers $\ell \in \{0, \dots, L-1\}$; rank $r \in \{0, \dots, N_{\mathrm{cp}}-1\}$
\Ensure Materialized KV view for each layer $\ell$ within bounded dynamic scratch memory
\State Partition $\mathcal{G}$ via Eq.~\eqref{eq:ownership} into per-rank local lists $\mathcal{L}_r$; pad each to $n_{\mathrm{pad}} = \lceil \max_{j} |\mathcal{L}_j| / B \rceil \cdot B$ with local row~$0$
\State Acquire ping-pong scratch pairs $\mathcal{B}_b = (\mathcal{B}^{\mathrm{kv}}_b, \mathcal{B}^{\mathrm{idx}}_b)$ for $b \in \{0,1\}$ sized to $N_{\mathrm{cp}} \cdot n_{\mathrm{pad}} + S_{\mathrm{new}}$ rows via the dynamic scratch allocator (\S\ref{sec:scratch_design})
\State Build regularized logical-to-scratch remap table $\mathcal{R}$ (mapping prefix tokens to $[0, N_{\mathrm{cp}} n_{\mathrm{pad}})$ and newly computed chunk tokens $S_{\mathrm{new}}$ to the tail region) once per forward pass
\State \textbf{if} $S_{\mathrm{hit}} > 0$ \textbf{on} $\mathcal{S}_{\mathrm{pref}}$: local row gather $(\text{HBM}_{0}[\mathcal{L}_r] \to \mathcal{B}_{\mathrm{send}})$; \textsc{AllGather}$(\mathcal{B}_{\mathrm{send}} \to \mathcal{B}^{\mathrm{kv}}_0[0{:}N_{\mathrm{cp}}n_{\mathrm{pad}}])$; repeat for $K_{\mathrm{idx}}$ into $\mathcal{B}^{\mathrm{idx}}_0$ if layer~$0$ is an Indexer layer; record event $e_0$
\For{$\ell = 0$ \textbf{to} $L-1$}
  \State $b \gets \ell \bmod 2$; \quad $b_{\mathrm{next}} \gets (\ell + 1) \bmod 2$
  \If{$\ell + 1 < L \textbf{ and } S_{\mathrm{hit}} > 0$}
    \State \textbf{on} $\mathcal{S}_{\mathrm{pref}}$: wait on compute release of $\mathcal{B}_{b_{\mathrm{next}}}$ \Comment{for $\ell > 0$}
    \State \textbf{on} $\mathcal{S}_{\mathrm{pref}}$: local row gather ($\text{HBM}_{\ell+1}[\mathcal{L}_r] \to \mathcal{B}_{\mathrm{send}}$)
    \State \textbf{on} $\mathcal{S}_{\mathrm{pref}}$: \textsc{AllGather}$(\mathcal{B}_{\mathrm{send}} \to \mathcal{B}^{\mathrm{kv}}_{b_{\mathrm{next}}}[0{:}N_{\mathrm{cp}}n_{\mathrm{pad}}])$; repeat for $K_{\mathrm{idx}}$ into $\mathcal{B}^{\mathrm{idx}}_{b_{\mathrm{next}}}$ if layer $\ell{+}1$ is an Indexer layer; record event $e_{\ell+1}$
  \EndIf
  \State \textbf{on} $\mathcal{S}_{\mathrm{comp}}$: project current chunk ($S_{\mathrm{new}}$) KV/$K_{\mathrm{idx}}$ and perform baseline CP current-chunk exchange; locally write owned rows via $m_r(g)$ (\S\ref{sec:write_pd})
  \State \textbf{if} $S_{\mathrm{hit}} > 0$ \textbf{on} $\mathcal{S}_{\mathrm{comp}}$: wait on event $e_\ell$ \Comment{Measured stall $< 0.5\%$ of layer time at $\le 128\text{K}$}
  \State \textbf{on} $\mathcal{S}_{\mathrm{comp}}$: append current-chunk KV/$K_{\mathrm{idx}}$ ($S_{\mathrm{new}}$) into tail of $\mathcal{B}_b$; run DSA Indexer \& Sparse MLA via $\mathcal{R}$
  \State \textbf{on} $\mathcal{S}_{\mathrm{comp}}$: record buffer-release event on $\mathcal{B}_b$; execute MoE FFN
\EndFor
\State Release or retain dynamic scratch buffers $\mathcal{B}_0, \mathcal{B}_1$ per active allocator policy (\S\ref{sec:scratch_design})
\end{algorithmic}
\end{algorithm}

\paragraph{1. Regularized Zero-Permute Scratch Assembly.}
Before entering the layer loop, each rank inspects the active batch's cached prefix index vector $\mathcal{G}$ (length $S_{\mathrm{hit}}$) and extracts its owned local indices $\mathcal{L}_r = \{\mathrm{local}(g) : g \in \mathcal{G},\, \mathrm{owner}(g){=}r\}$.
To enable a single uniform NCCL \texttt{AllGather} across ranks, each $\mathcal{L}_r$ is padded to $n_{\mathrm{pad}} = \lceil \max_j |\mathcal{L}_j| / B \rceil \cdot B$ using protected physical row~$0$.
On any contiguous logical interval (or sequence preserving cyclic per-rank stripe order), $B$-block striping bounds per-rank skew to $\max_j |\mathcal{L}_j| - \min_j |\mathcal{L}_j| \le B$. Rounding $n_{\mathrm{pad}}$ up to a multiple of $B$ therefore caps total padding slots at $B N_{\mathrm{cp}} - 1$ (under $0.1\%$ at $S_{\mathrm{hit}}{=}128\text{K}$ for $B{=}16, N_{\mathrm{cp}}{=}8$). In multi-turn radix workloads, sessions typically allocate contiguous page blocks and evict leaf branches in chunks, which limits skew. Even under heavy fragmentation, per-rank padded length satisfies $n_{\mathrm{pad}} \le B\lceil |\mathcal{G}| / B \rceil$, and padding with sentinel row~$0$ preserves functional correctness.
Permuting gathered KV tensors back into chronological token order after \texttt{AllGather} would require an extra full-KV HBM read+write per layer. \sys{} avoids this copy by leaving the gathered prefix in its \textbf{rank-regularized layout} inside scratch slot $\mathcal{B}_b$. It appends the current chunk's $S_{\mathrm{new}}$ newly computed tokens into the reserved tail region of $\mathcal{B}_b$ and updates only the lightweight integer page-table remap $\mathcal{R}$ once per forward pass.
Attention and Indexer kernels then index $\mathcal{B}_b$ directly via $\mathcal{R}$ with zero post-gather data movement.
Upstream SGLang \texttt{KVShard}~\citep{sglang_kvshard_30501,lmsys_hicache_2026} likewise reads owner-grouped scratch pages through a remapped page table without post-gather permutation and prefetches layer $\ell{+}1$ on a dedicated side stream. Rather than using a separate $\mathcal{B}_{\mathrm{send}}$, it gathers in place via each rank's output-slot slice (which our $P{=}64$ paged build in \S\ref{sec:eval_kvshard} also adopts). We claim no priority over these shared read-path mechanisms.

\paragraph{2. Dual-Stream Layer-Ahead Prefetch.}
\sys{} pairs an auxiliary prefetch stream ($\mathcal{S}_{\mathrm{pref}}$) with two ping-pong scratch slots ($\mathcal{B}_0$ and $\mathcal{B}_1$).
While the compute stream ($\mathcal{S}_{\mathrm{comp}}$) executes layer $\ell$'s DSA Indexer, Sparse MLA, and MoE FFN over $\mathcal{B}_{\ell \bmod 2}$, $\mathcal{S}_{\mathrm{pref}}$ concurrently runs local row gathering ($<1\%$ of layer compute) and NCCL \texttt{AllGather} (${\sim}10\%$--$18\%$ of layer compute) for layer $\ell{+}1$ into $\mathcal{B}_{(\ell+1) \bmod 2}$.
Because per-layer unprofiled compute on GLM-5.3 exceeds intra-node interconnect \texttt{AllGather} latency by more than $5.5\times$ at $\le 128\text{K}$, the prefetched collective completes well ahead of the next layer's attention kernel.
Streams synchronize via CUDA events with an empirical wait stall under $\mathbf{0.5\%}$ of per-layer compute, corroborated up to 128K by our \texttt{Null-AllGather} ablation (\S\ref{sec:eval_ablation}). At 256K--512K, linear gather volume grows toward the per-layer compute budget (\S\ref{sec:limitations}).

\subsection{Configurable Dynamic Scratch Buffering and Memory-Budget Inversion Analysis}
\label{sec:scratch_design}

While page-level CP KV sharding divides \emph{persistent} KV storage across $N_{\mathrm{cp}}$ ranks, dual-stream layer-ahead prefetching introduces temporary full-view reassembly buffers that do not exist under Native CP or DP attention.
On memory-constrained enterprise accelerators (such as $80$\,GB and $141$\,GB HBM capacity classes), static multi-context scratch provisioning can dominate the remaining HBM budget and trigger a \emph{capacity inversion}: usable KV capacity drops below the 1M single-request threshold, falls below unsharded serving, or collapses to zero.
We formalize this memory-allocation trade-off below and derive \sys{}'s configurable dynamic scratch architecture.

\begin{figure}[t]
\centering
\includegraphics[width=\textwidth]{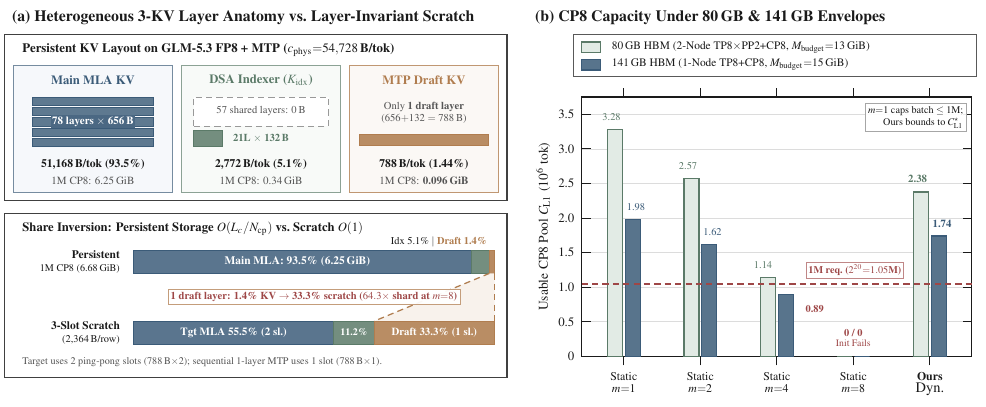}
\caption{\textbf{Heterogeneous Three-Component KV Layout vs.\ Layer-Count-Invariant Scratch and $80$\,GB / $141$\,GB Capacity Envelopes on GLM-5.3 FP8 + EAGLE MTP ($N_{\mathrm{cp}}{=}8$, $P{=}64$, $C{=}32{,}768$, $k_{\mathrm{buf}}{=}3$, $d_{\mathrm{row}}{=}788$\,B).} \textbf{(a)} Main MLA latent KV ($78$ layers $\times 656$\,B $= 51{,}168$\,B/tok), DSA Indexer $K_{\mathrm{idx}}$ ($21$ active layers $\times 132$\,B $= 2{,}772$\,B/tok; $57$ shared-top-$k$ layers store $0$\,B), and MTP draft KV ($1$ layer $\times 788$\,B) account for $93.5\%$, $5.1\%$, and $1.44\%$ of persistent KV ($6.68$\,GiB/GPU for a $2^{20}$-token CP8 shard). Because reassembly scratch is $O(1)$ in layer count, the 2-slot target ping-pong pair ($2{\times}788$\,B) must fit the widest target layer, while even a specialized 1-slot MTP draft buffer ($1{\times}788$\,B, $k_{\mathrm{buf}}{=}3$ total or $2{,}364$\,B/row) still consumes $33.3\%$ of total scratch ($64.3\times$ its own 1M persistent shard at $m{=}8$; a naive 2-slot draft buffer would take $50.0\%$). \textbf{(b)} Usable CP8 logical capacity $C_{\mathrm{L1}}$ across static $m$-context multipliers ($m \in \{1,2,4,8\}$ at $k_{\mathrm{buf}}{=}3$) vs.\ configurable dynamic scratch buffering under representative $80$\,GB (2-node TP8$\times$PP2+CP8, $M_{\mathrm{budget}}{=}13$\,GiB) and $141$\,GB (1-node TP8+CP8, $M_{\mathrm{budget}}{=}15$\,GiB) HBM envelopes.}
\label{fig:kv_scratch_asymmetry}
\end{figure}

\paragraph{1. Heterogeneous Three-Component KV Layout vs.\ Layer-Invariant Scratch.}
Modern MoE+MLA+DSA models with speculative decoding maintain three per-token KV states whose layer counts and physical byte widths differ by nearly two orders of magnitude (Figure~\ref{fig:kv_scratch_asymmetry}(a)).
First, \emph{Main MLA latent KV} resides at all $L_{\mathrm{main}}$ target layers with physical row width $d_{\mathrm{mla}}$. On GLM-5.3 FP8 in FlashMLA layout, this takes $78 \times 656\text{\,B} = 51{,}168\text{\,B/token}$ ($93.50\%$ of full-model persistent KV, or $6.25$\,GiB/GPU for a $2^{20}$-token CP8 shard).
Second, \emph{DSA Indexer keys ($K_{\mathrm{idx}}$)} reside at only $L_{\mathrm{idx}} < L_{\mathrm{main}}$ active Indexer layers with narrow width $d_{\mathrm{idx}}$ ($21 \times 132\text{\,B} = 2{,}772\text{\,B/token}$, or $5.07\%$; $0.34$\,GiB/GPU at 1M CP8). The remaining $L_{\mathrm{main}} - L_{\mathrm{idx}} = 57$ shared-top-$k$ target layers reuse selected token indices and store $0$\,B of $K_{\mathrm{idx}}$.
Third, \emph{EAGLE/MTP speculative draft KV} occupies only $L_{\mathrm{draft}} = 1$ draft layer carrying both draft MLA latent and draft $K_{\mathrm{idx}}$ ($1 \times (656 + 132)\text{\,B} = 788\text{\,B/token}$, or $1.44\%$; $0.096$\,GiB/GPU [$98.5$\,MiB/GPU] at 1M CP8).
Summing across components gives the full single-stage physical persistent footprint $c_{\mathrm{phys}} = L_{\mathrm{main}} d_{\mathrm{mla}} + L_{\mathrm{idx}} d_{\mathrm{idx}} + L_{\mathrm{draft}}(d_{\mathrm{mla}} + d_{\mathrm{idx}}) = 54{,}728\text{\,B/token}$ (or per-stage footprint $c_{\mathrm{stage}} < c_{\mathrm{phys}}$ over the layers assigned to a given stage when $N_{\mathrm{pp}} > 1$).

Reassembly scratch follows a different scaling law: \emph{per-pass scratch is $O(1)$ in layer count rather than proportional to $L_c$}.
As specified in Algorithm~\ref{alg:prefetch}, dual-stream layer-ahead prefetching requires two ping-pong scratch slots ($\mathcal{B}_0, \mathcal{B}_1$) strictly for the multi-layer target pass ($L_{\mathrm{main}}{=}78$), so layer $\ell{+}1$ can be gathered on $\mathcal{S}_{\mathrm{pref}}$ concurrently with layer $\ell$'s compute on $\mathcal{S}_{\mathrm{comp}}$. Because those two target slots are reused sequentially from layer $0$ to $L_{\mathrm{main}}-1$, both must accommodate the \emph{widest single target layer}, $d_{\mathrm{row}} = d_{\mathrm{mla}} + d_{\mathrm{idx}} = 788$\,B/row ($2 \times 788 = 1{,}576$\,B/row).
On a disaggregated Prefill node, however, speculative verification runs exclusively on Decode. The 1-layer EAGLE/MTP draft pass ($L_{\mathrm{draft}} = 1$) executes sequentially after the 78-layer target pass to populate prompt draft KV from final hidden states, so there is no second draft layer ($\ell{+}1$) to pipeline-prefetch.
Allocating a dual ping-pong pair to the 1-layer draft pool is therefore unnecessary. \sys{} instead provisions \textbf{two ping-pong slots for the target pool and a single scratch slot for the 1-layer MTP draft pool} ($k_{\mathrm{buf}} = 2 + 1 = 3$ slots, or $2{,}364$\,B/row; $k_{\mathrm{buf}} = 2$, or $1{,}576$\,B/row, without MTP).
Even with single-slot draft specialization, layer-count invariance produces a sharp share inversion (Figure~\ref{fig:kv_scratch_asymmetry}(a)). The Indexer slice rises from $5.1\%$ of persistent KV to $11.2\%$ of 3-slot scratch, while the single 1-layer draft pool ($1.44\%$ of persistent KV) still consumes $\mathbf{33.3\%}$ of total scratch reservation. Under a generic per-pool double-buffer abstraction assigning two slots to every pool instance ($k_{\mathrm{buf}}{=}4$, or $3{,}152$\,B/row), the draft share would swell to $50.0\%$.
Pipeline Parallelism ($N_{\mathrm{pp}} > 1$) amplifies this imbalance further: partitioning target layers across stages shrinks per-stage persistent $c_{\mathrm{stage}}$, yet the MTP-bearing stage still pays the full $k_{\mathrm{buf}} d_{\mathrm{row}} = 2{,}364$\,B/row scratch width.

\paragraph{2. Asymmetric Memory Scaling and Scratch Inversion.}
Let $M_{\mathrm{avail}}$ denote the per-GPU HBM remaining after model weights, runtime activations, CUDA graphs, and communication workspaces (binary $1\,\text{GiB} = 2^{30}$\,B). Let $M_{\mathrm{send}} \ge 0$ denote any fixed P$\to$D staging send-buffer pool ($M_{\mathrm{send}} = 0$ when staging is disabled, or $0.835$\,GiB/GPU for four 32K CP8 send buffers when sharded staging is enabled). The net budget $M_{\mathrm{budget}} \equiv M_{\mathrm{avail}} - M_{\mathrm{send}}$ must hold both the stage's persistent KV pool and any pre-reserved reassembly scratch $M_{\mathrm{scratch}}$.
Let $S$ denote the context length of a single long-context request and $c_{\mathrm{stage}}$ the stage's physical persistent KV bytes per token ($c_{\mathrm{stage}} = c_{\mathrm{phys}}$ when $N_{\mathrm{pp}}{=}1$).
Private DP attention and Native CP require no cross-rank read-assembly scratch ($M_{\mathrm{scratch}} = 0$), whereas balanced CP KV sharding across $N_{\mathrm{cp}}$ ranks requires both $1/N_{\mathrm{cp}}$ of the persistent KV tokens and $M_{\mathrm{scratch}}$ on every rank.
Ignoring fragmentation and allocator metadata, admitting a single request of length $S$ requires:
\begin{equation}
  M_{\mathrm{budget}} \;\ge\; S \cdot c_{\mathrm{stage}}
  \quad (\text{Private DP / Native CP}),
  \qquad\text{versus}\qquad
  M_{\mathrm{budget}} \;\ge\; \frac{S \cdot c_{\mathrm{stage}}}{N_{\mathrm{cp}}} + M_{\mathrm{scratch}}
  \quad (\text{CP KV Sharding}).
  \label{eq:necessary_1m}
\end{equation}
Equation~\eqref{eq:necessary_1m} exposes a core asymmetry: \emph{persistent KV cost shrinks inversely with $N_{\mathrm{cp}}$ (and $N_{\mathrm{pp}}$), whereas full-view reassembly scratch $M_{\mathrm{scratch}}$ does not}.
Every CP rank must observe the full historical prefix $\Phi_{\mathrm{pref}}$ at the active layer to execute $O(S^2)$ DSA Indexer scoring and Sparse MLA on its query slice, so each scratch slot scales with the \emph{unsharded} prefix horizon $\Phi_{\mathrm{pref}}$.
Ignoring small chunk-tail terms, the ratio of scratch reservation to single-request sharded persistent KV is:
\begin{equation}
  \eta \;=\; \frac{M_{\mathrm{scratch}}}{S \cdot c_{\mathrm{stage}} / N_{\mathrm{cp}}}
  \;\approx\; N_{\mathrm{cp}} \cdot \frac{k_{\mathrm{buf}}\, d_{\mathrm{row}}}{c_{\mathrm{stage}}} \cdot \frac{\Phi_{\mathrm{pref}}}{S}.
  \label{eq:scratch_ratio}
\end{equation}
Consider a general static multi-context scratch policy that provisions a fixed horizon of $m \ge 1$ maximum-length contexts ($S_{\max}$) per slot to support multi-request batching without runtime reallocation.
With gather alignment granule $G = N_{\mathrm{cp}} P$, chunk budget $C$, page size $P$, alignment operator $\mathrm{align}(x, g) \equiv \lceil x/g \rceil g$, and fixed chunk-plus-guard floor $\Phi_0 = \mathrm{align}(C, P) + P$, static reservation across $k_{\mathrm{buf}}$ slots (using in-place output-slot gather slices) is:
\begin{equation}
  \mathrm{rows}_{\mathrm{slot}}(m) = m \cdot \mathrm{align}(S_{\max}, G) + \Phi_0,
  \qquad
  M_{\mathrm{scratch}}^{\mathrm{static}}(m) = k_{\mathrm{buf}} \cdot \mathrm{rows}_{\mathrm{slot}}(m) \cdot d_{\mathrm{row}}.
  \label{eq:static_m_scratch}
\end{equation}
Under tight HBM budgets, any fixed choice of $m$ faces a rigid trade-off.
At moderate-to-large $m$ (e.g., $m \in \{4, 8\}$ at $S_{\max} = 2^{20}$), $\eta > 1$: scratch reservation exceeds a single request's persistent shard, while 1M admission still depends on the total budget $M_{\mathrm{budget}}$ in Equation~\eqref{eq:necessary_1m}. That over-reservation can trigger one of three capacity losses: \emph{1M feasibility inversion} ($N_{\mathrm{cp}}(M_{\mathrm{budget}} - M_{\mathrm{scratch}})/c_{\mathrm{stage}} < S_{\max}$), \emph{relative capacity inversion} below unsharded serving ($M_{\mathrm{scratch}} > \frac{N_{\mathrm{cp}}-1}{N_{\mathrm{cp}}} M_{\mathrm{budget}}$), or \emph{complete initialization failure} ($M_{\mathrm{scratch}} \ge M_{\mathrm{budget}}$, leaving $0$ KV slots).
Conversely, hard-coding $m = 1$ avoids overflow, but caps concurrent multi-request prefix assembly at $S_{\max}$ even when the persistent pool holds $1.98\text{M}$--$3.28\text{M}$ cached tokens.

\paragraph{3. Configurable Workspace Ceiling, Pool-Bounded Reservation, and On-Demand Allocation.}
Sizing the configurable scratch buffer also accounts for the actual persistent KV pool size. When the resident pool itself holds only ${\sim}1.7\text{M}$ logical tokens, reserving an $8\text{M}$-token scratch workspace is largely unnecessary; \sys{} therefore probes available pool capacity at startup and matches the scratch ceiling to it.
In our paged build, the read path deduplicates shared prefix pages during gathering. Batch admission checks each request's granule-padded gather span $\sum_i G\lceil S_{\mathrm{hit},i}/G \rceil$ ($G = N_{\mathrm{cp}} P$) alongside newly allocated page budget and defers any excess concurrent request to the next prefill step.
Concretely, \sys{} exposes a configurable multi-context prefix workspace ceiling $m_{\max}$ (defaulting to $m_{\max} = 8$ on high-memory nodes) and automatically bounds it within the probed resident KV pool under tight HBM budgets. Single-request 1M-context capacity, a hard production deployment requirement, is prioritized first; under severe memory pressure, only single-step concurrent admission of shared-prefix bursts is traded off:
\begin{enumerate}[leftmargin=1.6em,itemsep=2pt,topsep=2pt]
  \item \textbf{Joint Pool-Bounded Scratch Reservation:} Using the asymmetric $2{+}1$ slot layout ($k_{\mathrm{buf}} = 3$, which isolates target and draft tensor lifecycles without redundant draft double-buffering), \sys{} sizes the persistent KV pool and scratch reservation \emph{jointly} under $M_{\mathrm{budget}}$. It bounds the charged prefix horizon $\Phi_{\mathrm{pref}}(C_{\mathrm{L1}})$ within the pool's logical capacity up to the configurable ceiling $m_{\max}$:
  \begin{equation}
    M_{\mathrm{budget}} = \frac{C_{\mathrm{L1}} c_{\mathrm{stage}}}{N_{\mathrm{cp}}} + k_{\mathrm{buf}} d_{\mathrm{row}}\bigl(\Phi_{\mathrm{pref}}(C_{\mathrm{L1}}) + \Phi_0\bigr),
    \quad
    \Phi_{\mathrm{pref}}(C_{\mathrm{L1}}) = \min\bigl(m_{\max}\mathrm{align}(S_{\max}, G),\, \mathrm{align}(C_{\mathrm{L1}}, G)\bigr).
    \label{eq:coupled_clamped}
  \end{equation}
  In the tight-HBM regime ($C_{\mathrm{L1}} < m_{\max} S_{\max}$), treating Equations~\eqref{eq:coupled_clamped}--\eqref{eq:coupled_clamped_sol} as an ideal continuous capacity model and ignoring sub-granule rounding yields the closed-form logical pool capacity and bounded asymptotic scratch share (dropping the small $+O(\Phi_0 / M_{\mathrm{budget}})$ chunk-floor residual, ${\approx}+0.3$\,pp at $13$--$15$\,GiB; our single-pass startup estimator evaluates the prefix cap before deducting $\Phi_0$, \S\ref{sec:eval}):
  \begin{equation}
    C_{\mathrm{L1}}^{\star} \;\approx\; \frac{N_{\mathrm{cp}}\bigl(M_{\mathrm{budget}} - k_{\mathrm{buf}}\, d_{\mathrm{row}}\, \Phi_0\bigr)}{c_{\mathrm{stage}} + N_{\mathrm{cp}}\, k_{\mathrm{buf}}\, d_{\mathrm{row}}},
    \qquad
    \frac{M_{\mathrm{scratch}}^{\mathrm{dyn}}}{M_{\mathrm{budget}}} \;\approx\; \frac{N_{\mathrm{cp}}\, k_{\mathrm{buf}}\, d_{\mathrm{row}}}{c_{\mathrm{stage}} + N_{\mathrm{cp}}\, k_{\mathrm{buf}}\, d_{\mathrm{row}}} < 1.
    \label{eq:coupled_clamped_sol}
  \end{equation}
  In this continuous model, $M_{\mathrm{scratch}}^{\mathrm{dyn}} < M_{\mathrm{budget}}$ holds whenever $M_{\mathrm{budget}}$ exceeds the chunk floor ($k_{\mathrm{buf}} d_{\mathrm{row}} \Phi_0 = 74.02$\,MiB at $k_{\mathrm{buf}}{=}3, C{=}32\text{K}, P{=}64$). Actual initialization requires the $75.17$\,MiB startup scratch allocation plus positive persistent pages, and admitting a single 1M context still requires Equation~\eqref{eq:necessary_1m}. Equation~\eqref{eq:coupled_clamped_sol} also shows that reusing the target pool's idle scratch for the sequential draft pass ($k_{\mathrm{buf}}{=}2$) could trim the scratch slope further if cross-pool aliasing were permitted. On high-memory nodes where $C_{\mathrm{L1}}^{\star} \ge m_{\max} S_{\max}$, Equation~\eqref{eq:coupled_clamped} reverts to the configured $m_{\max} S_{\max}$ ceiling. (In simpler no-MTP setups with $k_{\mathrm{buf}}{=}2$ and contexts $\le 512\text{K}$, transient scratch $\Delta_{\mathrm{scr}}(S)$ draws from the non-KV activation workspace rather than deducting from $M_{\mathrm{budget}}$; \S\ref{sec:eval_cap}.)
  \item \textbf{Lazy On-Demand Tensor Materialization:} Reserving $M_{\mathrm{scratch}}^{\mathrm{dyn}}$ in the sizing equation bounds worst-case concurrent batches, whereas startup physically allocates only $\Phi_0 + G$ rows ($33{,}344$ rows at $G{=}512$, or $75.17$\,MiB/GPU across three slots). Scratch tensors grow monotonically on demand as longer cached prefixes arrive up to the $M_{\mathrm{scratch}}^{\mathrm{dyn}}$ cap; unmaterialized reserve remains available as CUDA allocator slack under normal load.
\end{enumerate}

\begin{table}[t]
\centering
\caption{Theoretical $1\text{M}$-context ($S = S_{\max} = 2^{20} = 1{,}048{,}576$) per-GPU HBM breakdown and usable CP8 logical capacity $C_{\mathrm{L1}}$ on GLM-5.3 FP8 + EAGLE MTP ($N_{\mathrm{cp}}{=}8$, $P{=}64$, $C{=}32{,}768$, $\Phi_0{=}32{,}832$, $k_{\mathrm{buf}}{=}3$ [$2$ target $+ 1$ draft slots], physical FlashMLA $d_{\mathrm{row}}{=}788$\,B; binary $1\,\text{GiB} = 2^{30}$\,B, $1\text{M tok} = 10^6$ tokens) across representative $141$\,GB (1-node 8-GPU TP8+CP8, $c_{\mathrm{phys}}{=}54{,}728$\,B/tok, $M_{\mathrm{budget}}{=}15.0$\,GiB) and $80$\,GB (2-node 16-GPU TP8$\times$PP2+CP8 bottleneck tail stage, $c_{\mathrm{stage}}{=}27{,}824$\,B/tok, $M_{\mathrm{budget}}{=}13.0$\,GiB) HBM envelopes.}
\label{tab:analytical_1m_budget}
\scriptsize
\setlength{\tabcolsep}{3.8pt}
\renewcommand{\arraystretch}{1.13}
\resizebox{\textwidth}{!}{%
\begin{tabular}{@{}lcccc@{}}
\toprule
\textbf{Persistent Component / Scratch Policy} & \textbf{Scratch} & \textbf{141\,GB HBM (1-Node TP8+CP8)} & \textbf{80\,GB HBM (2-Node TP8$\times$PP2+CP8)} & \textbf{1M Regime \& Batch Behavior} \\
 & \textbf{($k_{\mathrm{buf}}{=}3$)} & \textbf{1M Shard or $C_{\mathrm{L1}}$ ($M_{\mathrm{budget}}{=}15$\,GiB)} & \textbf{1M Shard or $C_{\mathrm{L1}}$ ($M_{\mathrm{budget}}{=}13$\,GiB)} & \\
\midrule
Main MLA latent KV ($78$ / $39$ layers $\times 656$\,B) & $55.5\%$ ($2$ slots) & $6.25$\,GiB ($51{,}168$\,B/tok, $93.5\%$) & $3.12$\,GiB ($25{,}584$\,B/tok, $91.9\%$) & Dominates persistent HBM \\
DSA Indexer $K_{\mathrm{idx}}$ ($21$ / $11$ active $\times 132$\,B; $57$/$28$ elided) & $11.2\%$ ($2$ slots) & $0.34$\,GiB ($2{,}772$\,B/tok, $5.1\%$) & $0.18$\,GiB ($1{,}452$\,B/tok, $5.2\%$) & Sparse layers, full-width target slot \\
EAGLE/MTP draft KV ($1$ layer $\times 788$\,B) & $\mathbf{33.3\%}$ ($1$ slot) & $0.096$\,GiB ($788$\,B/tok, $1.44\%$) & $0.096$\,GiB ($788$\,B/tok, $2.83\%$) & \textbf{1 layer takes 1/3 of scratch (50\% if 2-slot)} \\
\midrule
Unsharded 1M persistent KV (DP / Native CP) & $0$\,GiB & Need $53.45$\,GiB ($C_{\mathrm{L1}}{=}0.29\text{M}$) & Need $27.17$\,GiB ($C_{\mathrm{L1}}{=}0.50\text{M}$) & Infeasible ($< 0.48\times$ of $2^{20}$) \\
CP8 ideally sharded 1M persistent KV ($S c_{\mathrm{stage}}/8$) & --- & $6.68$\,GiB/GPU & $3.40$\,GiB/GPU & Fits if $M_{\mathrm{scratch}} \le 8.32$ / $9.60$\,GiB \\
\midrule
Static $m{=}1$ policy (1-slot draft: $0.79$\,GiB) & $2.38$\,GiB & $C_{\mathrm{L1}}{=}1.98\text{M}$ (Min 1M: $9.06$\,GiB) & $C_{\mathrm{L1}}{=}3.28\text{M}$ (Min 1M: $5.78$\,GiB) & Fits 1M, caps batch prefix $\le 1\text{M}$ \\
Static $m{=}2$ policy (1-slot draft: $1.56$\,GiB) & $4.69$\,GiB & $C_{\mathrm{L1}}{=}1.62\text{M}$ (Min 1M: $11.37$\,GiB) & $C_{\mathrm{L1}}{=}2.57\text{M}$ (Min 1M: $8.09$\,GiB) & Fits 1M if hand-tuned to $m{=}2$ \\
Static $m{=}4$ policy (1-slot draft: $3.10$\,GiB) & $9.31$\,GiB & $\mathbf{C_{\mathrm{L1}}{=}0.89\textbf{M}}$ (Min 1M: $15.99$\,GiB) & $C_{\mathrm{L1}}{=}1.14\text{M}$ (Min 1M: $12.70$\,GiB) & \textbf{1M inversion on 141\,GB ($<2^{20}$)} \\
Static $m{=}8$ policy (1-slot draft: $6.18$\,GiB) & $18.54$\,GiB & $\mathbf{0\textbf{ slots}}$ ($+3.54$\,GiB overflow) & $\mathbf{0\textbf{ slots}}$ ($+5.54$\,GiB overflow) & \textbf{Complete pool-init failure (24.72\,GiB if 4-slot)} \\
\midrule
\textbf{Configurable dynamic (Ours, $m_{\max}{=}8$)} & $\mathbf{3.91}$ / $\mathbf{5.30}$\textbf{\,GiB} & $\mathbf{C_{\mathrm{L1}}^{\star}{=}1.74\textbf{M}}$ (1M+Scr: $\mathbf{10.59}$\textbf{\,GiB}) & $\mathbf{C_{\mathrm{L1}}^{\star}{=}2.38\textbf{M}}$ (1M+Scr: $\mathbf{8.70}$\textbf{\,GiB}) & \textbf{Auto-feasible (min 1M: $9.06$/$5.78$\,GiB; $75$\,MiB init)} \\
\bottomrule
\end{tabular}%
}
\end{table}

\paragraph{4. Theoretical Capacity-Envelope Analysis Under 80\,GB and 141\,GB HBM Budgets.}
Table~\ref{tab:analytical_1m_budget} and Figure~\ref{fig:kv_scratch_asymmetry}(b) evaluate Equations~\eqref{eq:necessary_1m}--\eqref{eq:coupled_clamped_sol} under the 3-slot ($2{+}1$) layout across two analytical HBM modeling examples for GLM-5.3 FP8 ($W_{\mathrm{model}} = 703.7$\,GB target weights plus MTP) with $S = S_{\max} = 2^{20}$, $N_{\mathrm{cp}} = 8$, $P = 64$, and $C = 32{,}768$ ($\Phi_0 = 32{,}832$ rows). These $80$\,GB and $141$\,GB envelopes serve purely as theoretical modeling examples and do not identify the anonymized hardware SKUs of Cluster~A or Cluster~B in \S\ref{sec:eval}:
\begin{itemize}[leftmargin=1.4em,itemsep=2pt,topsep=2pt]
  \item \textbf{$80$\,GB HBM Envelope ($74.51$\,GiB/GPU; 2-Node 16-GPU TP8$\times$PP2+CP8):} Because an 8-GPU node totals $640$\,GB HBM ($< 703.7$\,GB weights), serving FP8 weights requires two-stage Pipeline Parallelism across two 8-GPU nodes. The bottleneck tail stage holds $39$ MLA layers, $11$ active Indexer layers, and $1$ MTP draft layer (the head stage holds $39$ MLA $+ 10$ Indexer layers $= 26{,}904$\,B/token with $k_{\mathrm{buf}}{=}2$). Per-token persistent KV therefore drops nearly in half to $c_{\mathrm{stage}} = 27{,}824$\,B/token ($27.17$\,GiB unsharded 1M; $3.40$\,GiB/GPU under CP8). After stage weights and runtime/PP-microbatch workspaces, a representative tight net budget is $M_{\mathrm{budget}} = 13.0$\,GiB/GPU. However, PP2 does \emph{not} shrink $k_{\mathrm{buf}} d_{\mathrm{row}} = 2{,}364$\,B/row ($\eta = 5.46\times$ at $m{=}8$). Static $m{=}4$ ($9.31$\,GiB scratch) leaves barely $1.14\text{M}$ logical tokens ($1.09\times$ of $2^{20}$), and under naive 4-slot double-buffering it would drop to $0.18\text{M}$ (below unsharded serving's $0.50\text{M}$). Static $m{=}8$ ($18.54$\,GiB even with 1-slot draft) fails initialization by $+5.54$\,GiB. Equation~\eqref{eq:coupled_clamped_sol} instead reserves $5.30$\,GiB/GPU ($40.8\%$ exact share, $40.5\%$ asymptotic slope; $75.17$\,MiB at startup) and yields $\mathbf{2.38\text{\,M}}$ logical tokens ($2.27\times$ of $2^{20}$).
  \item \textbf{$141$\,GB HBM Envelope ($131.32$\,GiB/GPU; Single-Node 8-GPU TP8+CP8):} A single 8-GPU node holds full GLM-5.3 FP8 + MTP weights without PP ($c_{\mathrm{phys}} = 54{,}728$\,B/token; $53.45$\,GiB unsharded 1M; $6.68$\,GiB/GPU under CP8). Under a representative tight net budget of $M_{\mathrm{budget}} = 15.0$\,GiB/GPU, unsharded serving fits only $0.29\text{M}$ tokens. Even with a single draft scratch slot, static sizing charges $3.10$\,GiB for draft alone at $m{=}4$ and $6.18$\,GiB at $m{=}8$ ($32.3\times$ and $64.3\times$ its $0.096$\,GiB 1M shard). Static $m{=}4$ ($9.31$\,GiB scratch) thus falls into 1M feasibility inversion ($C_{\mathrm{L1}} = 0.89\text{M} < 2^{20}$), while static $m{=}8$ ($18.54$\,GiB at $k_{\mathrm{buf}}{=}3$, or $24.72$\,GiB at $k_{\mathrm{buf}}{=}4$) overflows initialization by $+3.54$\,GiB ($25.22$\,GiB minimum 1M total). Pool-bounded dynamic sizing reserves $3.91$\,GiB/GPU at $M_{\mathrm{budget}}{=}15.0$\,GiB ($26.0\%$ exact share, $25.7\%$ asymptotic slope) and initializes $\mathbf{1.74\text{\,M}}$ logical tokens ($1.66\times$ of $2^{20}$) without hand-tuning $m$. This totals $10.59$\,GiB for a 1M shard plus dynamic scratch reserve, while the bare single-1M admission threshold drops to $9.06$\,GiB as $\Phi_{\mathrm{pref}}$ narrows to $2^{20}$.
\end{itemize}

\subsection{Write Path and Disaggregated Sharded \texorpdfstring{P$\to$D}{P-to-D} Transfer}
\label{sec:write_pd}

\paragraph{Local-Filtered Persistent Writes.}
When prefilling a new token chunk with logical indices $\mathcal{G}_{\mathrm{new}}$, each CP rank computes KV projections for its query shard and runs the baseline current-chunk CP exchange required by the forward pass. This adds no extra write communication. Each rank then evaluates the ownership indicator $m_r(g) \equiv \mathbb{I}[\mathrm{owner}(g) = r]$.
Each rank writes \emph{only} those rows where $m_r(g) = 1$ into its local physical HBM pool at address $\mathrm{local}(g)$.
No cross-rank lock or allocator RPC is required because the global logical page table is identically mirrored by all CP ranks via deterministic scheduling.

\paragraph{Rank-Aligned P$\to$D Transfer with Send-Buffer Staging.}
In disaggregated PD deployments, transferring a completed request's KV cache from an $N_{\mathrm{cp}}$-rank Prefill node to a Decode node aligns with Equation~\eqref{eq:ownership}: each Prefill rank $r$ already owns $1/N_{\mathrm{cp}}$ of the request's logical pages in contiguous $B{=}16$ blocks (or $P{=}64$ pages).
Instead of bottlenecking egress on rank~0 ($50.3$\,KB/token), all $N_{\mathrm{cp}}$ Prefill ranks transmit their owned blocks in parallel to the Decode instance. Per-rank egress traffic drops to $\mathbf{6.43\text{\,KB/token/rank}}$, matching \layersplit{}'s $6.35$\,KB/token/rank.

However, directly exposing non-contiguous physical pages to the RDMA transfer engine still generates many strided scatter-gather descriptors (and CPU-side descriptor preparation) because page-striped logical sequences map to strided destination slots on the Decode peer even when local pools are unfragmented.
Upstream SGLang \texttt{KVShard} (v0.5.23~\citep{sglang_kvshard_42973}) already sends concurrently from all CP shard ranks, filters pages by owner, merges intervals contiguous on both endpoints, and enables early transmission of eligible GPU-resident (L1) prefixes by default (excluding Host-hit pages awaiting reload).
Meanwhile, SGLang's generic disaggregated GPU staging buffer targets non-MLA heterogeneous-TP head slicing (assuming uniform layer widths and contiguous sender slices, disabled by default; Mooncake routes MLA through its direct KV-cache send branch). Combining it with CP KV cache sharding raises a validation error in both v0.5.23 and December 2026 \texttt{main} (\texttt{ce02f5d}); in \texttt{ce02f5d}, NIXL packing paths likewise exclude MLA or draft KV, and Mooncake batching bounds per-batch index count without GPU packing or scatter.

\sys{} designs a dedicated CP-sharded \textbf{segmented multi-writer P$\to$D staging pipeline} tailored to interleaved page ownership, heterogeneous MLA+DSA+MTP layer widths, and replicated MLA Decode topologies:
\begin{enumerate}[leftmargin=1.6em,itemsep=2pt,topsep=2pt]
  \item \textbf{Grid-Aligned Heterogeneous Composite Packing:} Transfers partition along a fixed $32\text{K}$-token chunk grid ($512$ pages per full 64-token-page segment, sized strictly to the chunk grid so partial trailing chunks never under-allocate). Within each segment, every Prefill CP writer owns a fixed-size contiguous binary blob packing all variable-width latent layers ($78$ target MLA $+ 1$ MTP draft layer) followed by the active sparse Indexer layers ($21$ target $K_{\mathrm{idx}} + 1$ draft layer). Under cyclic per-request page ownership preserved across allocation, prefix reuse, and extension (cyclic page ownership is also maintained by upstream \texttt{KVShard}), each writer's span pads uniformly to $\lceil 512 / N_{\mathrm{cp}} \rceil$ pages so uneven tail ownership ($\le 1$ page skew) never shifts subsequent writer offsets.
  \item \textbf{Pack-Once Concurrent Multi-Peer RDMA Fan-Out:} Because $N_d$ Decode peers each require the full MLA/DSA KV state, serially packing or blocking per peer would delay the last peer by $N_d\times$ and stall Decode fan-in. Each Prefill CP rank instead gathers its owned pages \emph{once} per segment on a dedicated pack CUDA stream into its send buffer (${\sim}1.48$\,GiB/GPU on Cluster~B), synchronized via CUDA events before RDMA reads. It then submits concurrent in-flight RDMA writes from that packed blob into its pre-assigned writer region across all ready Decode peers' ring buffers ($4$\,GiB/GPU on Cluster~B).
  \item \textbf{Multi-Writer Fan-In and Strided Page-Table Scatter:} Each Prefill writer transmits a per-segment completion message carrying its owned strided destination page list (including an explicit zero-page completion message when a writer owns no pages in a short trailing segment, preventing Decode deadlock). Once all $N_{\mathrm{cp}}$ writers arrive, Decode launches one local GPU scatter kernel to unpack the composite latent, Indexer, and MTP slices into their final paged KV slots, reclaiming ring space asynchronously via watermark flow control and CUDA completion events.
\end{enumerate}
This pipeline trades dedicated staging HBM and local GPU pack/scatter work for consolidated RDMA descriptors and shorter P$\to$D transfer tails on long contexts. Section~\ref{sec:eval_ablation} shows that send-buffer staging trims 128K L1 TTFT by an additional $25.4\%$ relative to $B{=}16$ on Cluster~A ($0.58\times$ of $B{=}1$). Section~\ref{sec:eval_kvshard} then evaluates same-build toggles at concurrency one on Cluster~B, where staging reduces median TTFT by $22.5\%$--$26.5\%$ on 512K L2 and 900K L1/L2 hits, by $4.2\%$ on 512K L1 hits, and by $0.8\%$ on 900K cold requests alongside its L1-overlap and memory-overhead boundaries.

\subsection{Orthogonal System Co-Design}
\label{sec:codesign}

Because Equation~\eqref{eq:ownership} operates below the logical page abstraction, \sys{} provides three capabilities without major engine rewrites:
\begin{itemize}[leftmargin=1.4em,itemsep=3pt,topsep=2pt]
  \item \textbf{Automatic $1/N_{\mathrm{cp}}$ Host HiCache Folding:} When the prefix tree evicts logical pages from HBM (L1) to Host DRAM (L2) or promotes pages from L2 back to L1, each CP rank $r$ applies the identical ownership filter $m_r(g)$ before issuing PCIe DMA transfers. Each rank stores only $1/N_{\mathrm{cp}}$ of the evicted prefix in its local host-memory pool. This folds aggregate Host DRAM usage by $N_{\mathrm{cp}}\times$ (equivalently expanding logical L2 capacity by $N_{\mathrm{cp}}\times$) with zero cross-rank metadata communication. On Cluster~A (CP=8), a $16\times$ host-to-GPU cache ratio sizes the logical L2 pool to $16\times$ per-rank physical L1 rows ($4{,}525{,}568$ logical tokens, scaled from $282{,}848$ total allocated rows/rank including $32$ alignment/sentinel slots; $282{,}816$ usable). Applying $1/N_{\mathrm{cp}}$ folding distributes those rows across $N_{\mathrm{cp}}{=}8$ ranks as $16/8 = 2\times$ physical L1 rows ($565{,}696$ rows/rank) for a combined L1+L2 pool of $\mathbf{6.79\text{\,M}}$ tokens. On Cluster~B (CP=4, folded host L2 RAM plus FP4-weight HBM L1), nominal combined L1+L2 capacity expands $4\times$ from ${\sim}5$\,M to ${\sim}20$\,M tokens.
  \item \textbf{Joint HiCache + MTP Speculative Decoding:} Every rank keeps unmodified global layer indices ($0 \dots L$), and MTP draft layers share the exact logical-to-physical page mapping of Equation~\eqref{eq:ownership}. Host HiCache offload/reload (including the packed MTP draft tail) and speculative verification therefore work together without compressed host-layer remapping (cf.\ \S\ref{sec:bg_designspace}).
  \item \textbf{Pipeline Parallelism (PP) \& PD Admission Widening:} Because sharding partitions pages rather than layers, each PP stage independently applies Equation~\eqref{eq:ownership} to its assigned layer subset. This supports CP KV sharding for PP-required deployments on HBM-constrained clusters (capacity-verified at $3.30\times$, $543.6\text{K} \to 1.79\text{M}$ tokens, on TP4$\times$PP2+CP4 in Section~\ref{sec:eval_cap}; end-to-end PP latency profiling is left to future work). Expanding Prefill's logical pool also prevents premature prefill-side eviction. PD schedulers can therefore admit more concurrent multi-turn sessions while keeping cache hit rates near the theoretical ceiling.
\end{itemize}

\section{Analytical Capacity and Communication Cost Model}
\label{sec:costmodel}

To clarify why \sys{} outperforms \layersplit{} on long contexts, L2 hits, and cold misses while matching its capacity gains, we formulate a first-order analytical model (following cost modeling in disaggregated serving~\citep{jiang2025hexgen2}) of memory capacity and cross-GPU communication across all three persistent KV layouts.

Let $M_{\mathrm{gpu}}$ denote the net per-GPU HBM budget available for persistent KV storage (after weights, CUDA graphs, and runtime workspaces), $M_{\mathrm{host}}$ the per-rank host DRAM pool allocated to HiCache, and $N_{\mathrm{cp}}$ the context-parallel degree.
Let $c_{\mathrm{kv}} = \sum_{\ell=0}^{L-1} d_\ell$ denote the total per-token KV payload across all $L$ layers, where $d_\ell$ is the layer-$\ell$ footprint ($576$\,B for non-Indexer layers and $576{+}132{=}708$\,B for Indexer layers). For GLM-5.3 FP8, this yields $d_{\max} = \max_\ell d_\ell = 708$\,B and $c_{\mathrm{kv}} \approx 47.7$\,KB/token.
Finally, let $S$ be the active request context length, $S_{\mathrm{hit}} \le S$ the cached prefix length requiring read assembly in a forward step, and $C_{\mathrm{chunk}}$ the chunked-prefill size.

\begin{table}[t]
\centering
\caption{Analytical capacity and communication cost model comparing Native Replication, \layersplit{}, and \sys{} for a single prefill forward step at single-stage $N_{\mathrm{pp}}{=}1$ (where \layersplit{} is supported on GPU; under PP with $N_{\mathrm{pp}} > 1$, Native and \sys{} replace $c_{\mathrm{kv}}$ with the per-stage payload $c_{\mathrm{kv}}/N_{\mathrm{pp}}$ in $C_{\mathrm{L1}}$ and $C_{\mathrm{L2}}$, matching Eq.~\eqref{eq:param_hbm}). Here $S_{\mathrm{hit}}$ is the cached prefix length, $S$ is the total request length, $N_{\mathrm{cp}}$ is the CP degree, $c_{\mathrm{kv}}$ is the per-token KV payload, $\Delta_{\mathrm{bcast}}$ is \layersplit{}'s static remote broadcast reserve, and $\Delta_{\mathrm{res}}$ is \sys{}'s static startup reserve (extended to include $M_{\mathrm{scratch}}^{\mathrm{dyn}}$ under tight-HBM 1M+MTP in \S\ref{sec:scratch_design}). $V_{\mathrm{cp}}$ measures persistent cached-KV read-assembly traffic under balanced block striping ($N_{\mathrm{cp}} n_{\mathrm{pad}} \approx S_{\mathrm{hit}}$; under fragmented multi-turn trees it scales with $N_{\mathrm{cp}} n_{\mathrm{pad}}$), excluding the baseline $O(S_{\mathrm{new}})$ current-chunk forward KV exchange shared by all CP designs (including Native CP).}
\label{tab:cost_model}
\small
\renewcommand{\arraystretch}{1.18}
\begin{tabular}{@{}lccc@{}}
\toprule
\textbf{Cost Dimension} & \textbf{Native Replication} & \textbf{\layersplit{}} & \textbf{\sys{} (Ours)} \\
\midrule
Logical HBM Capacity ($C_{\mathrm{L1}}$) & $\dfrac{M_{\mathrm{gpu}}}{c_{\mathrm{kv}}}$ & $\dfrac{N_{\mathrm{cp}} \cdot (M_{\mathrm{gpu}} - \Delta_{\mathrm{bcast}})}{c_{\mathrm{kv}}}$ & $\dfrac{N_{\mathrm{cp}} \cdot (M_{\mathrm{gpu}} - \Delta_{\mathrm{res}})}{c_{\mathrm{kv}}}$ \\[6pt]
Logical Host HiCache ($C_{\mathrm{L2}}$) & $\dfrac{M_{\mathrm{host}}}{c_{\mathrm{kv}}}$ & $\approx\dfrac{N_{\mathrm{cp}} \cdot M_{\mathrm{host}}}{c_{\mathrm{kv}}}$ (standalone) & $\dfrac{N_{\mathrm{cp}} \cdot M_{\mathrm{host}}}{c_{\mathrm{kv}}}$ \\[6pt]
Per-Rank Intra-CP Read ($V_{\mathrm{cp}}$) & $0$ & $C_{\mathrm{L1}} \cdot c_{\mathrm{kv}} \cdot \frac{N_{\mathrm{cp}}-1}{N_{\mathrm{cp}}}$ & $S_{\mathrm{hit}} \cdot c_{\mathrm{kv}} \cdot \frac{N_{\mathrm{cp}}-1}{N_{\mathrm{cp}}}$ \\[6pt]
Single-Chunk Cold Miss ($S_{\mathrm{hit}}{=}0$) & $0$ & $C_{\mathrm{L1}} \cdot c_{\mathrm{kv}} \cdot \frac{N_{\mathrm{cp}}-1}{N_{\mathrm{cp}}}$ & $0$ \\[6pt]
P$\to$D Egress per Rank ($V_{\mathrm{pd}}$) & $S \cdot c_{\mathrm{kv}}$ (rank~0) or $\frac{S \cdot c_{\mathrm{kv}}}{N_{\mathrm{cp}}}$ & $\dfrac{S \cdot c_{\mathrm{kv}}}{N_{\mathrm{cp}}}$ & $\dfrac{S \cdot c_{\mathrm{kv}}}{N_{\mathrm{cp}}}$ \\
\bottomrule
\end{tabular}
\end{table}

Table~\ref{tab:cost_model} summarizes the closed-form scaling laws and highlights three properties:

\paragraph{1. Near-Linear Capacity Expansion with Bounded Temporary Reserve.}
Both \layersplit{} and \sys{} multiply logical HBM capacity by $N_{\mathrm{cp}}$, minus their respective static initialization reserve fractions. On Cluster~A (Figure~\ref{fig:redundancy_modeling}(a)), \layersplit{}'s remote broadcast buffer and communication workspaces reserve $\Delta_{\mathrm{bcast}}/M_{\mathrm{gpu}} \approx 14.4\%$ of the net KV budget ($2.32$M logical tokens, $6.85\times$). \sys{} reserves $\rho = \Delta_{\mathrm{res}}/M_{\mathrm{gpu}} \approx 16.5\%$ for NCCL contexts, P$\to$D send-buffer staging, page-table/remap metadata, and a safety margin ($2.26$M logical tokens, $6.68\times$).
Separate from this static init reserve, our controlled $P{=}1, B{=}16$ build allocates transient ping-pong scratch plus a per-rank gather send buffer $\mathcal{B}_{\mathrm{send}}$ of size $\Delta_{\mathrm{scr}}(S) = (2 + 1/N_{\mathrm{cp}}) \cdot S \cdot d_{\max}$ dynamically inside the non-KV activation workspace. Under compact payload width $d_{\max} = 708$\,B (physical FlashMLA row width $d_{\mathrm{row}} = 788$\,B in parentheses), $\mathcal{B}_0$ and $\mathcal{B}_1$ occupy ${\approx}0.19$\,GB (${\approx}0.21$\,GB) at $S{=}128\text{K}$ and ${\approx}1.48$\,GB (${\approx}1.65$\,GB, or $1.54$\,GiB; total $\Delta_{\mathrm{scr}} \approx 1.58$\,GB / $1.76$\,GB) at $S{=}1\text{M}$. These buffers are released after each forward step outside the static KV pool fraction.
At $N_{\mathrm{cp}}{=}8$ on Cluster~A, the measured expansion reaches $6.68\times$ vs.\ \layersplit{}'s $6.85\times$ while scaling Host HiCache logical capacity $C_{\mathrm{L2}}$ by $N_{\mathrm{cp}}\times$ without a compressed host-layer index space.

\paragraph{2. Prefix-Proportional vs.\ Pool-Proportional Intra-CP Communication.}
The primary structural difference between \sys{} and \layersplit{} lies in $V_{\mathrm{cp}}$.
Because \layersplit{} broadcasts each layer's entire allocated KV pool before attention, its per-step broadcast volume scales with total pool capacity $C_{\mathrm{L1}}$ rather than active prefix length $S_{\mathrm{hit}}$. It transfers the entire resident pool across all layers on every forward pass, even when $S_{\mathrm{hit}} = 0$.
\sys{} instead gathers only the active prefix's $S_{\mathrm{hit}}$ tokens. Across all 78 layers (averaging $c_{\mathrm{kv}}/L \approx 611.5$\,B/token/layer in pure payload), per-rank received traffic $V_{\mathrm{cp}} = S_{\mathrm{hit}} \cdot c_{\mathrm{kv}} \cdot \frac{N_{\mathrm{cp}}-1}{N_{\mathrm{cp}}}$ totals ${\sim}2.74$\,GB at $S_{\mathrm{hit}}{=}64\text{K}$ and ${\sim}5.47$\,GB at $S_{\mathrm{hit}}{=}128\text{K}$ (for $N_{\mathrm{cp}}{=}8$), and $0$ on a single-chunk cold miss ($S \le C_{\mathrm{chunk}}$).
For multi-chunk cold prefills ($K = \lceil S / C_{\mathrm{chunk}} \rceil > 1$), chunk $j \ge 2$ gathers only the $(j{-}1)C_{\mathrm{chunk}}$ prior tokens, so cumulative cold-prefill read traffic is $\sum_{j=1}^{K-1} j C_{\mathrm{chunk}} \cdot c_{\mathrm{kv}} \cdot \frac{N_{\mathrm{cp}}-1}{N_{\mathrm{cp}}} = O(S^2 / C_{\mathrm{chunk}})$. \layersplit{}, however, repeats its full-pool broadcast on every chunk ($K \cdot C_{\mathrm{L1}} \cdot c_{\mathrm{kv}} \cdot \frac{N_{\mathrm{cp}}-1}{N_{\mathrm{cp}}}$). Alongside compute--communication contention, \sys{}'s cold-miss TTFT is $8.3\%$--$21.7\%$ lower than \layersplit{}'s across the tested 8K--512K lengths, and \sys{} stays below \layersplit{} throughout the practical $S < 2 C_{\mathrm{L1}}$ regime.
The per-step read-assembly ratio therefore satisfies:
\begin{equation}
  \frac{V_{\mathrm{cp}}^{\text{Ours}}}{V_{\mathrm{cp}}^{\text{Layer-split}}} = \frac{S_{\mathrm{hit}}}{C_{\mathrm{L1}}^{\mathrm{LS}}} \ll 1
  \qquad \text{for all practical } S_{\mathrm{hit}} \le 512\text{K} < C_{\mathrm{L1}}^{\mathrm{LS}} \approx 2.32\text{M}\; (2.26\text{M in \sys{}}).
  \label{eq:comm_ratio}
\end{equation}

\paragraph{3. Latency Crossover and Long-Context Scaling.}
Why is \layersplit{} faster than \sys{} on short L1 hits ($16\text{K}$--$64\text{K}$) before falling behind by $2.28$--$2.43\times$ at $256\text{K}$--$512\text{K}$?
\begin{itemize}[leftmargin=1.4em,itemsep=2pt,topsep=2pt]
  \item At short contexts ($S \le 64\text{K}$), \sys{}'s overlapped \texttt{AllGather} and $O(S)$ P$\to$D transfers are small, and \layersplit{}'s constant single-step pool broadcast stays moderate. Fixed host-side dispatch and PD boundary overhead therefore dominate TTFT ($16.6\%$ of total profiled 64K request time vs.\ $8.2\%$ in \layersplit{}; Section~\ref{sec:eval_niah}).
  \item At longer contexts ($S \ge 128\text{K}$), P$\to$D KV transfer and per-request assembly grow linearly with $S$ for all systems. Although \layersplit{}'s single-step cache-hit broadcast stays fixed at $O(C_{\mathrm{L1}})$, it contends with growing $O(S)$ un-staged P$\to$D segmentation, completion acknowledgment, and per-layer scaling overhead. Together, these effects raise L1 TTFT by $4.29\times$ from 128K to 512K ($1.20\times \to 5.15\times$ of our 128K L1 baseline). \sys{} still incurs $O(S)$ P$\to$D growth, yet pairing $O(S_{\mathrm{hit}})$ overlapped prefetch with contiguous P$\to$D send-buffer staging bounds the slope. Prefetch wait stall stays verified below $0.5\%$ up to 128K, while linear gather volume grows toward ${\sim}60\%$--$70\%$ of per-layer compute at 512K. Together, these mechanisms hold the 128K-to-512K scaling factor to $2.26\times$ ($1.00\times \to 2.26\times$) and produce the $64\text{K} \leftrightarrow 128\text{K}$ crossover.
\end{itemize}

When MTP speculative decoding and $1\text{M}$ maximum context are both enabled under tight HBM budgets, persistent pool sizing also follows the joint pool-and-scratch sizing law in Section~\ref{sec:scratch_design} (Equations~\eqref{eq:necessary_1m}--\eqref{eq:coupled_clamped_sol} and Table~\ref{tab:analytical_1m_budget}). In that regime, $\Delta_{\mathrm{res}}$ includes the pool-bounded dynamic scratch reserve $M_{\mathrm{scratch}}^{\mathrm{dyn}}$ so reassembly buffers cannot invert or exhaust persistent shard capacity.

\section{Evaluation}
\label{sec:eval}

We evaluate \sys{} on production-scale GLM-5.3 deployments across two enterprise GPU clusters (Cluster~A and Cluster~B) to answer four research questions:
\begin{itemize}[leftmargin=1.4em,itemsep=2pt,topsep=2pt]
  \item \textbf{RQ1 (Capacity Scaling \& Parallelism Composability):} How much logical L1 (HBM) and L2 (Host HiCache) KV capacity does \sys{} recover under both TP+CP and TP$\times$PP+CP topologies? (\S\ref{sec:eval_cap})
  \item \textbf{RQ2 (Single-Request Latency Across Cache Tiers):} How does \sys{} compare against Native Replication and \layersplit{} on L1 HBM hits, L2 Host HiCache hits, and cold misses from 8K to 512K context, and what drives the short- vs.\ long-context crossover? (\S\ref{sec:eval_niah})
  \item \textbf{RQ3 (End-to-End Multi-Turn Session Throughput \& SLA):} Under realistic closed-loop long-context multi-turn traffic, how much additional SLA-compliant concurrency and throughput does \sys{} support? (\S\ref{sec:eval_prod})
  \item \textbf{RQ4 (Mechanism Attribution \& Ablations):} How much does each design decision ($B{=}16$ block striping, send-buffer staging, dynamic scratch, dual-stream prefetch) contribute, and is intra-CP \texttt{AllGather} ever the latency bottleneck? (\S\ref{sec:eval_ablation})
\end{itemize}

\subsection{Experimental Setup}
\label{sec:eval_setup}

\paragraph{Testbeds, Reporting Convention, and Configurations.}
To focus primary evaluation (\S\ref{sec:eval_cap}--\S\ref{sec:eval_ablation}) on architectural scaling rather than SKU-specific hardware speed, we report logical KV pool capacities in tokens and normalize throughput and latency to fixed reference operating points. Absolute production SLA thresholds ($\text{P90 TTFT} \le 10.0$\,s and Time-Per-Output-Token $\text{P90 TPOT} \le 20$\,ms) are retained directly. In the controlled P$\to$D transfer case study (\S\ref{sec:eval_kvshard}), we also report raw stage and end-to-end latencies in milliseconds (\texttt{ms}) to attribute paired transfer-tail savings across matched requests:
\begin{enumerate}[leftmargin=1.6em,itemsep=2pt,topsep=2pt]
  \item \textbf{Cluster~A (Controlled 8P+8D Disaggregated Cluster for Capacity, NIAH, and Ablations):} A 1P1D deployment with Prefill on an 8-GPU enterprise node (TP8+CP8; Native HBM KV pool $338{,}688$ tokens) and Decode on an 8-GPU enterprise node (TP8; Decode KV pool $563{,}904$ tokens). It serves \textbf{GLM-5.3 FP8} with FP8 (E4M3) KV cache, the FlashMLA KV backend, chunked prefill size $32{,}768$, a fixed static memory fraction, maximum context $1\text{M}$, concurrency $1$, and output length $24$ tokens on Needle-In-A-Haystack (NIAH) retrieval prompts (with exact needle retrieval verified across all sharded runs). Because prefill engines do not use CUDA graphs in production due to variable prompt and prefix lengths, we also disable speculative decoding and decode CUDA graphs on this controlled testbed for clean latency isolation (whereas Cluster~B runs the full optimized production stack). L1-hit TTFT reports the median of 3 repeated runs; L2-hit TTFT (after explicit HBM eviction, verifying cached prefix length $\approx S$) and cold-miss TTFT (after flushing all cache tiers) report single-run measurements ($n{=}1$). For PP validation, we evaluate HBM capacity expansion on a single-engine 8-GPU TP4$\times$PP2+CP4 configuration on Cluster~A (Native pool $543{,}552$ tokens; end-to-end PP latency profiling is left to future work).
  \item \textbf{Cluster~B (Production 4P+4D Multi-Turn Cluster for Session Capacity \& SLA):} An 8-GPU disaggregated enterprise 1P1D deployment configured as \textbf{4P+4D} (4 Prefill GPUs running TP4+CP4 and 4 Decode GPUs running TP4 with an $8.5\text{M}$-token Decode KV pool). It serves \textbf{FP4-quantized GLM-5.3} with \textbf{FP8 KV cache}, \textbf{Host HiCache} (folded L2 across the 4 Prefill ranks, for a ${\sim}5\text{M}$-token Native and ${\sim}20\text{M}$-token \sys{} nominal combined L1+L2 pool), and \textbf{MTP/EAGLE speculative decoding} ($4$ draft tokens) enabled simultaneously. We compare \textbf{Native (all-CP P$\to$D)} 1P1D+HiCache against \sys{} under identical closed-loop multi-turn traffic, so observed SLA gains primarily reflect eliminating L1+L2 replication while controlling for rank-0 P$\to$D egress bottlenecks. Upstream \layersplit{} is excluded from this production testbed because enabling Host HiCache and MTP speculative decoding simultaneously triggers a Prefill-side out-of-bounds host-layer indexing error on the packed draft tail (\S\ref{sec:bg_designspace}).
\end{enumerate}

\paragraph{Baselines.}
On Cluster~A, we evaluate four systems for a direct comparison:
(1)~\textbf{Native (default)}: standard CP=8 replication with rank-0 P$\to$D transfer ($50.3$\,KB/token effective transfer footprint including scales and metadata);
(2)~\textbf{Native (all-CP)}: an enhanced native baseline with all-rank sharded P$\to$D transfer (${\approx}6.3$\,KB/token/rank) so that P$\to$D egress bandwidth does not artificially handicap Native Replication;
(3)~\textbf{\layersplit{}}: the official upstream SGLang layer-wise KV sharding implementation~\citep{sglang_pr29421} with per-layer full-pool broadcast ($O(C_{\mathrm{L1}})$ per forward step; \S\ref{sec:costmodel}) and sharded P$\to$D transfer (${\approx}6.35$\,KB/token/rank); and
(4)~\textbf{\sys{} (Ours)}: block-striped ($B{=}16$) persistent KV sharding with dual-stream prefetch, dynamic scratch, folded HiCache, and staged P$\to$D transfer (${\approx}6.43$\,KB/token/rank).

\paragraph{Closed-Loop Multi-Turn Session Workload (Cluster~B).}
To capture realistic agentic and long-horizon chat deployments rather than synthetic open-loop floods, we drive Cluster~B with $N_{\mathrm{sess}}$ concurrent closed-loop multi-turn sessions (swept from $N_{\mathrm{sess}}{=}16$ to $128$).
Each session starts from a 128K-token ($131{,}072$) initial context and executes 20 dialogue turns with ${\approx}2{,}000$ tokens of net growth per turn (${\approx}1\text{K}$ new user prompt tokens plus $1{,}024$ model output tokens carried into history). By Turn~20, input length reaches $169{,}072$ tokens ($171{,}072$ cumulative history tokens after Turn~20).
Sessions arrive staggered over a $60$\,s ramp-in window with no additional cold background stream.
Between consecutive turns, user think times follow a three-tier distribution: $50\% \sim \mathrm{Uniform}(0,2\text{\,s})$, $30\% \sim \mathrm{Uniform}(3,7\text{\,s})$, and $20\% \sim \text{truncated log-normal}$ clamped to $[7,10]\text{\,s}$ (bucket mean ${\approx}8.5$\,s; overall mean ${\approx}3.7$\,s).
Throughput, RPS, and latency percentiles are computed over requests active within the steady-state window $[T_0, T_1]$ (from the earliest Turn-3 start to the earliest-started session's Turn-20 completion, which avoids cool-down drain bias and includes late-arriving Turn-1 prefills; formal definition in Appendix~\ref{app:workload}). Reported KV cache hit rate measures warm follow-up reuse (Turn~$\ge 2$), compared against a $\mathbf{98.69\%}$ reference warm-turn zero-eviction estimate (Turns~3--20).
We enforce a strict production Service-Level Agreement (SLA): $\mathbf{\text{P90 TTFT} \le 10.0\text{\,s}}$ and $\mathbf{\text{P90 TPOT} \le 20\text{\,ms}}$.

\subsection{RQ1: Logical KV Capacity Scaling and PP Composability}
\label{sec:eval_cap}

\begin{figure}[t]
\centering
\includegraphics[width=\textwidth]{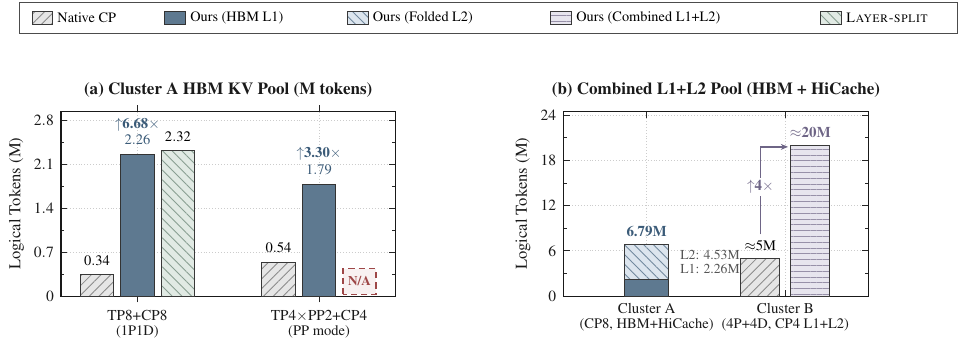}
\caption{\textbf{Logical KV Pool Capacity Scaling.} \textbf{(a)} Per-node HBM (L1) logical token capacity on Cluster~A (8-GPU prefill node): \sys{} expands TP8+CP8 capacity by $6.68\times$ ($338.7$K $\to$ $2.26$M tokens) and supports Pipeline Parallelism (TP4$\times$PP2+CP4: $3.30\times$, $543.6$K $\to$ $1.79$M tokens), where upstream \layersplit{} is unsupported on GPU. \textbf{(b)} Combined L1 (HBM) + L2 (folded Host HiCache) logical capacity reaches $6.79$M tokens on Cluster~A (TP8+CP8) and expands $4\times$ (${\sim}5$M $\to$ ${\sim}20$M tokens) on Cluster~B (4P+4D, CP4).}
\label{fig:capacity_scaling}
\end{figure}

Figure~\ref{fig:capacity_scaling} reports logical KV pool capacity across both clusters:
\begin{itemize}[leftmargin=1.4em,itemsep=2pt,topsep=2pt]
  \item \textbf{TP8+CP8 on Cluster~A (HBM L1):} Native CP8 replication yields only $\mathbf{338{,}688}$ logical tokens ($34\%$ of a single 1M context). \sys{} expands logical capacity by $\mathbf{6.68\times}$ to $\mathbf{2{,}262{,}528}$ tokens ($282{,}816$ physical rows/rank), comparable to \layersplit{} ($2{,}319{,}744$, $6.85\times$).
  \item \textbf{TP4$\times$PP2+CP4 on Cluster~A (PP Capacity Composability):} Enabling Pipeline Parallelism alongside CP4 expands Native capacity from $543{,}552$ to $\mathbf{1{,}792{,}256}$ logical tokens ($448{,}064$ physical rows/rank, $\mathbf{3.30\times}$). Because \layersplit{} binds CP ranks to layers, upstream GPU execution rejects PP; \sys{} removes this structural barrier for PP-required clusters (capacity-verified here; end-to-end PP latency characterization is left to future work).
  \item \textbf{Combined L1 + Folded L2 Host HiCache:} On Cluster~A (CP=8), a $16\times$ host-to-GPU cache ratio sizes the logical L2 pool to $16\times$ per-rank physical L1 rows ($4{,}525{,}568$ logical tokens, scaled from $282{,}848$ total allocated rows/rank including alignment slots; $282{,}816$ usable). Folding across 8 ranks gives $16/8 = 2\times$ physical L1 rows ($565{,}696$ rows/rank) and a $\mathbf{6.79\text{\,M}}$-token combined pool. On Cluster~B (4P+4D, CP4, folded Host L2 plus FP4-weight HBM L1), the nominal combined L1+L2 pool quadruples from ${\sim}5\text{\,M}$ to $\mathbf{{\sim}20\text{\,M}}$ logical tokens ($\mathbf{4\times}$). This supports ${\sim}15$--$16.4\text{\,M}$ active multi-turn tokens before radix-tree fragmentation and in-flight reservation headroom trigger initial eviction (\S\ref{sec:eval_prod}).
\end{itemize}

\subsection{RQ2: Single-Request NIAH Latency Across L1, L2, and Cold Miss}
\label{sec:eval_niah}

\begin{figure}[t]
\centering
\includegraphics[width=0.89\textwidth]{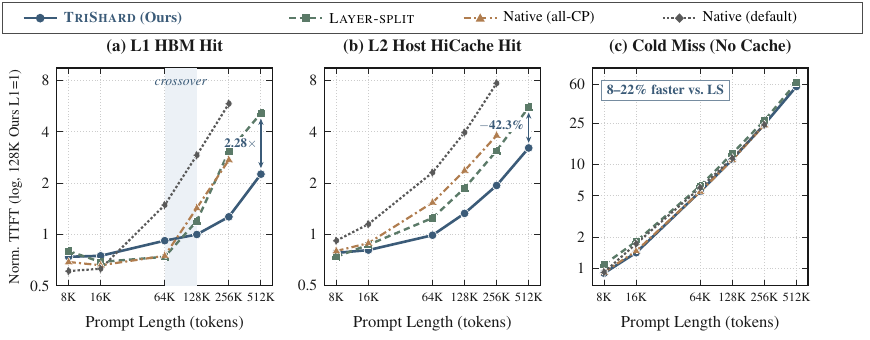}
\caption{\textbf{Normalized Single-Request NIAH TTFT on Cluster~A (8K--512K, Log--Log Scale, Normalized to 128K \sys{} L1 Hit $= 1.00\times$; LS: \layersplit{}).} \textbf{(a)} L1 HBM Hit: \sys{} crosses below LS between 64K and 128K (shaded band), beats LS by $2.43\times$ (256K) and $2.28\times$ (512K), and beats \texttt{Native (all-CP)} by $2.17\times$ at 256K before Native baselines OOM at 512K ($>338.7$K HBM limit). \textbf{(b)} L2 Host HiCache Hit: \sys{} cuts TTFT by $29.0\%$--$42.3\%$ at 128K--512K vs.\ LS and $49.0\%$ at 256K vs.\ \texttt{Native (all-CP)}. \textbf{(c)} Cold Miss: \sys{} remains within $1.1\%$ of Native across single-run 64K--256K measurements, and its cold-miss TTFT is $8.3\%$--$21.7\%$ lower than LS's across the tested lengths.}
\label{fig:niah_latency}
\end{figure}

\begin{figure}[t]
\centering
\includegraphics[width=\textwidth]{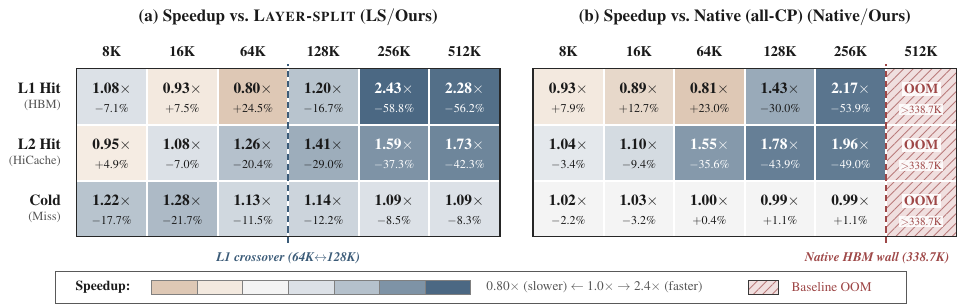}
\caption{\textbf{Full-Matrix Speedup and Capacity Wall Heatmap on Cluster~A (3 Cache Tiers $\times$ 6 Context Lengths).} Each cell reports the relative TTFT speedup ($\text{Baseline}/\text{Ours}$, bold) and percentage TTFT change (sub-label) across all 36 pairwise comparisons against \textbf{(a)} \layersplit{} and \textbf{(b)} \texttt{Native (all-CP)}. The diverging matrix shows both the 64K$\leftrightarrow$128K L1 crossover (left) and Native's $338.7$K HBM OOM limit at 512K (right), alongside up to $2.17\times$ L1 and $1.96\times$ L2 speedups at 256K vs.\ \texttt{Native (all-CP)}.}
\label{fig:niah_heatmap}
\end{figure}

Figures~\ref{fig:niah_latency} and~\ref{fig:niah_heatmap} show the 8K--512K NIAH latency scaling curves (normalized to \sys{} 128K L1 Hit $= 1.00\times$) and full-matrix relative speedup heatmap across L1 HBM hits, L2 Host HiCache hits, and cold misses on Cluster~A. All 72 normalized measurements appear in Appendix Table~\ref{tab:niah_matrix}.
The Decode node's independent $563{,}904$-token pool caps single-request evaluation at 512K regardless of Prefill layout, whereas the Prefill pool itself initializes to $2.26\text{M}$ tokens and Cluster~B stably holds $15\text{M}$--$16.4\text{M}$ concurrent active tokens (\S\ref{sec:limitations}).
We observe three main trends:
\begin{itemize}[leftmargin=1.4em,itemsep=2pt,topsep=2pt]
  \item \textbf{L1 HBM Hit:} Native baselines fit up to 256K ($262\text{K} < 338.7\text{K}$) and exhaust HBM at 512K. At 128K--256K, \sys{} already outperforms \texttt{Native (all-CP)} (which incurs zero intra-CP read communication) by $30.0\%$ at 128K ($1.00\times$ vs.\ $1.43\times$) and $\mathbf{2.17\times}$ ($-53.9\%$) at 256K ($1.27\times$ vs.\ $2.74\times$; and $4.63\times$ vs.\ Native default's $5.86\times$). At 128K (where \S\ref{sec:eval_ablation} isolates staging in the same codebase), contiguous send-buffer staging removes non-contiguous RDMA scatter-gather overhead when shipping the full $S_{\mathrm{hit}}$ KV cache after a short hit step; this orthogonal P$\to$D packing optimization is absent from upstream \texttt{Native (all-CP)} and \layersplit{}. Even without staging, \sys{} ($B{=}16$, $1.31\times$) beats \texttt{Native (all-CP)} ($1.43\times$) at 128K and trails \layersplit{} ($1.20\times$) only slightly. Combining $O(S_{\mathrm{hit}})$ read assembly with contiguous send-buffer staging allows \sys{} to outperform \layersplit{} by $16.7\%$ at 128K ($1.00\times$ vs.\ $1.20\times$), $\mathbf{2.43\times}$ at 256K ($1.27\times$ vs.\ $3.07\times$), and $\mathbf{2.28\times}$ at 512K ($2.26\times$ vs.\ $5.15\times$). The 128K$\to$512K latency growth factor drops from $4.29\times$ to $2.26\times$. Cluster~A measures only this combined implementation at 256K--512K, so we report combined gains there without apportioning them between P$\to$D staging and read assembly; the Cluster~B toggle study (\S\ref{sec:eval_kvshard}) isolates staging separately under its Table~\ref{tab:clusterb_ablation} configuration.
  \item \textbf{L2 Host HiCache Hit:} Because folded HiCache distributes PCIe reload bandwidth evenly across all 8 ranks and avoids full-pool broadcasts, \sys{} beats \layersplit{} across every length from 16K to 512K (at 8K L2, single-run TTFT is $0.78\times$ vs.\ $0.74\times$). It cuts TTFT by $\mathbf{29.0\%}$ at 128K ($1.33\times$ vs.\ $1.87\times$), $\mathbf{37.3\%}$ at 256K ($1.94\times$ vs.\ $3.10\times$), and $\mathbf{42.3\%}$ at 512K ($3.22\times$ vs.\ $5.58\times$). Relative to \texttt{Native (all-CP)}, it cuts TTFT by $43.9\%$ at 128K ($2.37\times$) and $\mathbf{1.96\times}$ ($-49.0\%$) at 256K ($3.81\times$; $3.97\times$ vs.\ Native default's $7.72\times$). In an isolated 128K engine-side reload trace, the host-to-device reload delta over L1 is $+9.1\%$; ${\sim}79\%$ of that delta stems from host-side eviction-plan metadata construction while DMA completion wait stall is $0.0\%$. In the full NIAH matrix, the wider $+32.7\%$ end-to-end L2$-$L1 delta ($1.33\times$ vs.\ $1.00\times$) also reflects cold client/disaggregation scheduling and cache-promotion handoff outside the engine forward loop.
  \item \textbf{Cold Miss:} On multi-chunk cold prefills ($4$--$8$ chunks at 128K--256K), P$\to$D transfers overlap asynchronously behind prefill compute ($11.27\times$--$24.48\times$ of the 128K L1 baseline). Across single-run 8K--256K measurements, \sys{} stays within $1.1\%$ of \texttt{Native (all-CP)} at 64K--256K ($11.27\times$ vs.\ $11.15\times$ at 128K; $24.48\times$ vs.\ $24.21\times$ at 256K). \sys{}'s cold-miss TTFT is $\mathbf{8.3\%\text{--}21.7\%}$ lower than \layersplit{}'s across \emph{every} tested length from 8K ($0.90\times$ vs.\ $1.09\times$) through 512K ($56.84\times$ vs.\ $62.00\times$) because it avoids repeating full-pool broadcasts on every chunk.
\end{itemize}

\paragraph{Profiler Attribution of the Short-Context L1 Crossover ($16\text{K}$--$64\text{K}$).}
At 16K and 64K L1 hits, \sys{} is slower than \layersplit{} ($0.75\times$ vs.\ $0.69\times$ [$+7.5\%$] at 16K; $0.92\times$ vs.\ $0.74\times$ [$+24.5\%$] at 64K).
Torch Profiler attribution (collected under profiler instrumentation, which introduces fixed host-tracing inflation relative to unprofiled TTFT; visualized as relative horizontal time-breakdown strips in Figure~\ref{fig:ablation_evolution}(c)) shows that this gap is \emph{not} caused by intra-CP \texttt{AllGather}:
\begin{enumerate}[leftmargin=1.6em,itemsep=2pt,topsep=2pt]
  \item \textbf{16K Indexer-Layer Scheduling Gap:} While the 57 non-Indexer layers have median durations within $0.8\%$, the 21 Indexer layers average $1.25\times$ of \layersplit{} under profiling. Active GPU busy time is $15.3\%$ \emph{lower} in \sys{} ($0.85\times$ of \layersplit{}, $44.1\%$ vs.\ $65.1\%$ of layer time), whereas GPU idle time doubles ($2.00\times$, $55.9\%$ vs.\ $34.9\%$). Trace inspection attributes this idle gap to upstream CP post-MQA forward synchronization (distinct from our prefetched read path) performing two serial synchronous \texttt{AllGather}s plus ${\sim}90$ extra host-side dispatch ops per layer ($421$ vs.\ $333$) from dynamic-scratch remap and event scheduling.
  \item \textbf{64K Disaggregated Endpoint Tax:} Across the full profiled 64K request window ($1.17\times$ of \layersplit{} overall), forward pass explains ${\sim}34\%$ of the gap ($83.4\%$ vs.\ $91.8\%$ of total time, $+6.3\%$ longer). The remaining ${\sim}66\%$ comes from PD boundary handling ($16.6\%$ vs.\ $8.2\%$ of total time, $2.38\times$ higher across pre-forward setup and post-forward disaggregated transfer handoff and completion acknowledgment).
\end{enumerate}

\subsection{RQ3: End-to-End Production Multi-Turn Session Capacity (Cluster~B)}
\label{sec:eval_prod}

\begin{figure}[t]
\centering
\includegraphics[width=0.97\textwidth]{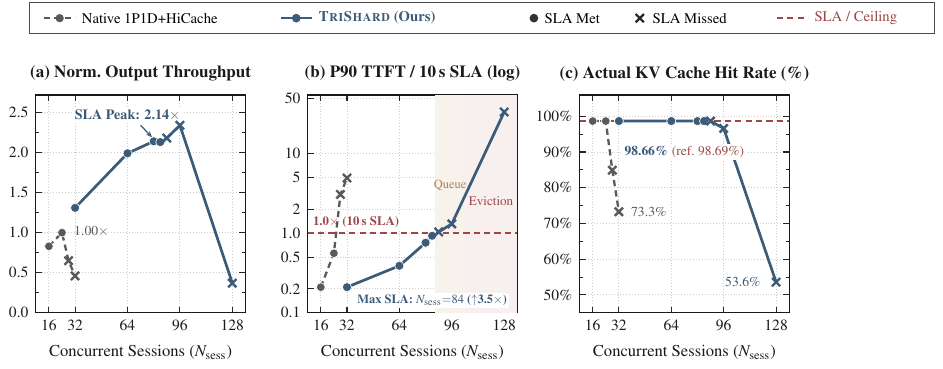}
\caption{\textbf{Closed-Loop Multi-Turn Session Scaling on Cluster~B (4P+4D, CP4, GLM-5.3 FP4, FP8 KV, MTP + HiCache, 128K Start + 20 Turns).} \textbf{(a)} Steady-state output throughput normalized to Native's SLA peak ($N_{\mathrm{sess}}{=}24 \equiv 1.00\times$): \sys{} peaks at $\mathbf{2.14\times}$ under SLA ($N_{\mathrm{sess}}{=}80$). \textbf{(b)} P90 TTFT normalized to the $10.0$\,s SLA threshold (log scale; dashed line $= 1.0\times$ SLA): Native breaches SLA at $N_{\mathrm{sess}}{=}28$ ($3.08\times$ SLA) due to immediate cache eviction, whereas \sys{} sustains SLA up to $N_{\mathrm{sess}}{=}84$ ($\mathbf{3.5\times}$ concurrency, $0.93\times$ SLA) and separates the queuing regime ($N_{\mathrm{sess}}{=}88$--$96$, hit rate $98.66\%$--$96.60\%$) from capacity eviction collapse ($N_{\mathrm{sess}}{=}128$, hit rate $53.57\%$). \textbf{(c)} Warm-turn KV hit rate vs.\ the $98.69\%$ reference estimate.}
\label{fig:production_session}
\end{figure}

\begin{figure}[t]
\centering
\includegraphics[width=\textwidth]{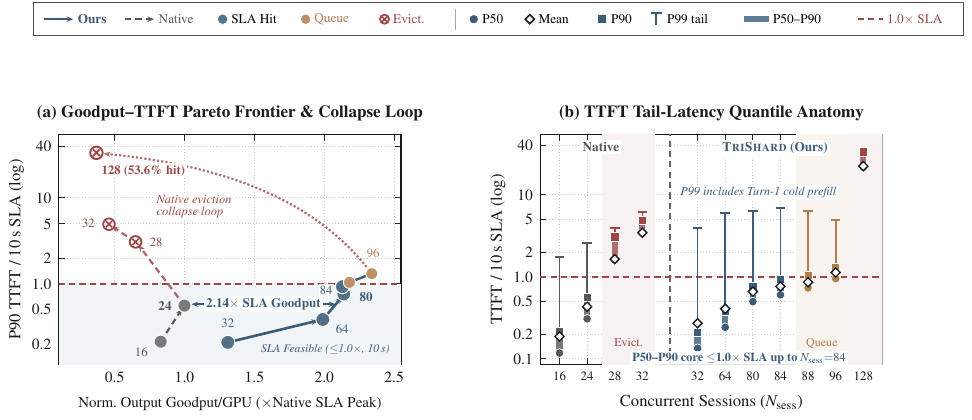}
\caption{\textbf{Normalized Goodput--Latency Pareto Frontier and Tail-Latency Quantile Distributions on Cluster~B.} \textbf{(a)} Directed trajectory in the normalized per-GPU goodput ($\times$ Native SLA Peak) vs.\ P90 TTFT ($\times$ $10.0$\,s SLA) plane: Native hits eviction after $N_{\mathrm{sess}}{=}24$ and loops backward (losing both throughput and latency), whereas \sys{} extends the SLA-feasible Pareto frontier by $2.14\times$, enters a compute-queuing branch ($N_{\mathrm{sess}}{=}88$--$96$, warm hit rate $98.66\%$--$96.60\%$), and reaches severe eviction collapse at the tested $N_{\mathrm{sess}}{=}128$ point ($53.57\%$ hit rate). \textbf{(b)} Full P50 / Mean / P90 / P99 TTFT quantile whisker distributions (normalized to the $10.0$\,s SLA) across all 11 concurrency points: \sys{} keeps the entire P50--P90 core band below $1.0\times$ SLA up to $N_{\mathrm{sess}}{=}84$, while P99 includes late-arriving sessions executing their Turn-1 cold prefill inside $[T_0, T_1]$ (due to the $60$\,s staggered ramp-in) alongside queuing.}
\label{fig:pareto_tail}
\end{figure}

Figures~\ref{fig:production_session} and~\ref{fig:pareto_tail} evaluate end-to-end production serving capacity, the normalized goodput--latency Pareto frontier, and full tail-latency quantile distributions on Cluster~B (4P+4D) across all 11 concurrency operating points (complete normalized metrics are archived in Appendix Table~\ref{tab:appendix_full}):
\begin{itemize}[leftmargin=1.4em,itemsep=2pt,topsep=2pt]
  \item \textbf{$3.5\times$ Higher Tested SLA-Compliant Session Concurrency:} Native 1P1D+HiCache (with all-CP P$\to$D enabled) maintains its $98.66\%$ warm-turn hit rate up to $N_{\mathrm{sess}}{=}24$ sessions (peak working set $24{\times}171\text{K} \approx 4.1\text{M}$; P90 TTFT $0.56\times$ SLA, P90 TPOT $0.41\times$ SLA). At $N_{\mathrm{sess}}{=}28$ ($28{\times}171\text{K} \approx 4.8\text{M}$), radix-tree page fragmentation and in-flight reservation headroom push demand past effective usable capacity below the ${\sim}5$\,M nominal ceiling, and the warm-turn cache hit rate drops to $84.91\%$. Prefix recomputation and resulting prefill queuing raise P90 TTFT $5.5\times$ to $3.08\times$ SLA and cut throughput to $0.65\times$ of its SLA peak. By expanding the nominal combined pool $4\times$ to ${\sim}20$\,M tokens, \sys{} accommodates $N_{\mathrm{sess}}{=}84$--$88$ ($14.4$--$15.1\text{M}$ active working set) with a sustained $\mathbf{98.66\%}$ hit rate (within $0.03$\,pp of the $98.69\%$ reference warm-turn estimate). The highest tested session counts meeting both SLA targets ($\text{P90 TTFT} \le 10.0\text{\,s}$, $\text{P90 TPOT} \le 20\text{\,ms}$) are $N_{\mathrm{sess}}{=}24$ for Native and $\mathbf{N_{\mathrm{sess}}{=}84}$ for \sys{} ($\mathbf{3.5\times}$, P90 TTFT $0.93\times$ SLA, P90 TPOT $0.59\times$ SLA). Mild eviction begins around $N_{\mathrm{sess}}{=}96$ ($16.4\text{M}$ active tokens, $96.60\%$ hit rate) due to prefix-tree fragmentation and in-flight reservation headroom, while severe eviction collapse occurs at $N_{\mathrm{sess}}{=}128$ ($21.9\text{M} > {\sim}20\text{M}$).
  \item \textbf{$2.14\times$ Peak SLA-Compliant Output Throughput ($2.15\times$ Total TPS/GPU):} Comparing across SLA-compliant tested operating points, peak SLA-compliant output throughput rises from $1.00\times$ (Native at $N_{\mathrm{sess}}{=}24$) to $\mathbf{2.14\times}$ (\sys{} at $N_{\mathrm{sess}}{=}80$, P90 TTFT $0.76\times$ SLA; raw output throughput reaches $2.34\times$ at $N_{\mathrm{sess}}{=}96$, past the TTFT SLA). Per-GPU total SLA-compliant throughput rises by $\mathbf{2.15\times}$, with a normal batch-concurrency trade-off of ${\sim}28\%$--$31\%$ lower per-user decode interactivity (P90 TPOT stays at $0.59\times$ of the $20$\,ms SLA; Appendix Table~\ref{tab:appendix_full}). Even at $N_{\mathrm{sess}}{=}32$, where Native suffers eviction-induced SLA collapse ($0.46\times$ throughput, $4.95\times$ SLA P90 TTFT, $73.29\%$ hit), \sys{} reaches $1.31\times$ throughput at $0.21\times$ SLA P90 TTFT ($-95.8\%$ vs.\ Native at $N_{\mathrm{sess}}{=}32$) and $98.66\%$ hit rate.
  \item \textbf{Separation of Compute Queuing vs.\ Eviction Collapse:} At high load ($N_{\mathrm{sess}} > 84$), \sys{}'s degradation is consistent with compute queuing rather than severe eviction thrashing. At $N_{\mathrm{sess}}{=}88$, P90 TTFT crosses the $10.0$\,s SLA ($1.04\times$ SLA) while the warm-turn KV hit rate stays at $\mathbf{98.66\%}$ and output throughput still climbs to $2.18\times$ (reaching $2.34\times$ at $N_{\mathrm{sess}}{=}96$ with $96.60\%$ warm hit rate). This is consistent with shifting from a \emph{memory-capacity wall} to a \emph{compute-queuing regime}. Severe eviction collapse is observed at the tested $N_{\mathrm{sess}}{=}128$ point (warm hit rate $53.57\%$, P90 TTFT $33.47\times$ SLA, throughput $0.37\times$), over $4.5\times$ past Native's eviction threshold.
\end{itemize}

\paragraph{Measurement Window and Baseline Scope Note.}
Because $T_0$ begins at the earliest Turn-3 start ($< 60$\,s ramp-in), later-arriving sessions execute their Turn-1 cold prefill inside $[T_0, T_1]$. Those cold prefills enter the $[T_0, T_1]$ latency distribution and contribute alongside queuing to the elevated P99 TTFT tail ($3.92\times$--$6.92\times$ SLA for \sys{} at $N_{\mathrm{sess}} \le 96$ in Appendix Table~\ref{tab:appendix_full}), while warm-turn hit rates (Turn~$\ge 2$) remain at $98.66\%$ up to $N_{\mathrm{sess}}{=}88$ ($96.60\%$ at $N_{\mathrm{sess}}{=}96$).
Evaluating a patched \layersplit{} under high-concurrency Cluster~B multi-turn sessions remains future work; by Equation~\eqref{eq:comm_ratio}, larger HBM pools on Cluster~B further amplify \layersplit{}'s $O(C_{\mathrm{L1}})$ full-pool broadcast overhead on $2\text{K}$-token incremental turns.

\subsection{RQ4: Optimization Breakdown and Ablation Studies}
\label{sec:eval_ablation}

\begin{figure}[t]
\centering
\includegraphics[width=\textwidth]{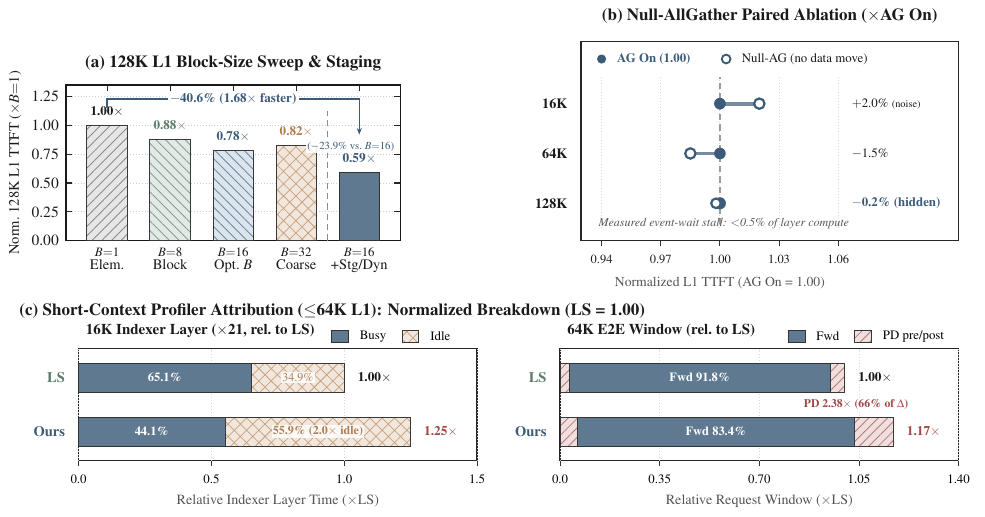}
\caption{\textbf{Normalized Block-Size Sweep, Null-AllGather Ablation, and Profiler Time Breakdown on Cluster~A (LS: \layersplit{}).} \textbf{(a)} Same-codebase 128K L1 TTFT ablation normalized to $B{=}1$ ($1.00\times$): sweeping block granularity ($B{=}1 \to 8 \to 16 \to 32$) identifies $B{=}16$ ($0.78\times$, $-22.0\%$) as the optimum; adding P$\to$D send-buffer staging with dynamic scratch lowers TTFT by an additional $23.9\%$ down to $0.59\times$ ($-40.6\%$ vs.\ $B{=}1$). \textbf{(b)} Paired \texttt{Null-AllGather} dumbbell ablation normalized to \texttt{AG On} ($1.00\times$): disabling NCCL \texttt{AllGather} data movement keeps TTFT within $\pm 2.0\%$ across 16K ($+2.0\%$), 64K ($-1.5\%$), and 128K ($-0.2\%$), consistent with compute overlap. \textbf{(c)} Horizontal profiler breakdown strips normalized to LS ($1.00\times$) at 16K (21 Indexer layers: lower GPU busy share $44.1\%$ vs.\ $65.1\%$, higher host-scheduling idle $55.9\%$ vs.\ $34.9\%$) and 64K (PD boundary share $16.6\%$ vs.\ $8.2\%$, $2.38\times$ higher).}
\label{fig:ablation_evolution}
\end{figure}

Figure~\ref{fig:ablation_evolution}(a)--(b) decomposes the impact of block granularity, send-buffer staging, and compute--communication overlap on Cluster~A:
\begin{enumerate}[leftmargin=1.6em,itemsep=2pt,topsep=2pt]
  \item \textbf{Block-Size Sweep \& Send-Buffer Staging ($-40.6\%$ Same-Codebase TTFT):} Sweeping block granularity within the unified block-striped implementation isolates a U-shaped optimum at 128K L1 hit (normalized to $B{=}1 \equiv 1.00\times$). Coalescing accesses from $B{=}1$ ($1.00\times$) to $B{=}8$ ($0.88\times$, $-12.1\%$) and $B{=}16$ ($0.78\times$, $-22.0\%$) lowers TTFT, whereas increasing further to $B{=}32$ ($0.82\times$, $-17.7\%$) degrades latency slightly from coarser striping granularity. Adding P$\to$D send-buffer staging with inter-stream synchronization on top of $B{=}16$ trims isolated single-request protocol TTFT by an additional $25.4\%$ down to $0.58\times$ of $B{=}1$. Enabling our on-demand dynamic scratch allocator supports 512K--1M contexts while sustaining $0.59\times$ ($-23.9\%$ vs.\ $B{=}16$, $-40.6\%$ vs.\ $B{=}1$) in the full NIAH matrix.
  \item \textbf{Null-AllGather Ablation (Verifying Compute Overlap up to 128K):} To test whether intra-CP \texttt{AllGather} exposes latency in the 16K--128K regime, we run a paired ablation (separate from Table~\ref{tab:niah_matrix}'s main NIAH runs) comparing \texttt{AG On} ($1.00\times$) against \texttt{Null-AG}, which disables NCCL \texttt{AllGather} data movement while keeping all control paths intact. Across 16K ($1.02\times$, $+2.0\%$), 64K ($0.985\times$, $-1.5\%$), and 128K ($0.998\times$, $-0.2\%$), end-to-end TTFT varies within $\pm 2.0\%$ (and $0.2\%$ at 128K, within run-to-run noise). This matches our kernel measurements: gather takes ${\sim}10\%$--$18\%$ of layer compute at 128K, local row gathering takes $<1\%$, and stream wait stall stays below $0.5\%$ of layer compute. Linearly extrapolating from 128K implies ${\sim}20\%$--$36\%$ gather share at 256K (retaining overlap headroom) and ${\sim}40\%$--$72\%$ at 512K (approaching the per-layer compute budget, consistent with the $1.78\times$ L1 step from 256K to 512K in Table~\ref{tab:niah_matrix}). Measuring \texttt{Null-AllGather} and a synchronous \texttt{Sync-AllGather} control at 256K--512K remains future work (\S\ref{sec:limitations}).
\end{enumerate}

\subsection{Architectural Case Studies: Scratch Provisioning and Staged \texorpdfstring{P$\to$D}{P-to-D} Transfer}
\label{sec:eval_kvshard}

Sections~\ref{sec:eval_cap}--\ref{sec:eval_ablation} evaluate our primary baselines (\texttt{Native} and \layersplit{}) using our controlled $P{=}1$, $B{=}16$ build (without MTP on Cluster~A). We also ran two controlled architectural case studies using our paged production build ($P{=}64$ with MTP and HiCache) alongside upstream SGLang \texttt{KVShard} (v0.5.23~\citep{sglang_kvshard_42973}).
These studies examine two distinct mechanisms. The Cluster~A study evaluates prefill 1M pool sizing with single-slot MTP draft scratch under tight HBM budgets; the Cluster~B toggle ablation measures the latency effect of multi-writer segmented P$\to$D staging and does not isolate the effect of draft slot count.
Because our paged production build and unmodified SGLang v0.5.23 are distinct revisions with separate non-staging code paths, the Cluster~B study pairs three-way comparisons with same-build Staging On/Off toggles to isolate staging causality.
All binary memory sizes in this subsection use $1\,\text{GiB} = 2^{30}$\,B and $1\,\text{MiB} = 2^{20}$\,B; context lengths use $1\text{K} = 1{,}024$ and $1\text{M} = 2^{20} = 1{,}048{,}576$ tokens (while rounded pool-capacity summaries in $\text{M}$ tokens denote $10^6$ tokens, consistent with Table~\ref{tab:analytical_1m_budget}).

\subsubsection{Prefill 1M Pool-Initialization Case Study (Cluster~A)}

To test the memory-budget inversion and configurable dynamic scratch model derived in Section~\ref{sec:scratch_design} (Equations~\eqref{eq:necessary_1m}--\eqref{eq:coupled_clamped_sol}), we evaluated prefill pool sizing for GLM-5.3 FP8 on an 8-GPU Cluster~A prefill node paired with an 8-GPU decode node. The prefill node runs TP8/CP8, $S_{\max} = 1{,}048{,}576$, chunk size $32{,}768$, physical page size $P = 64$, FlashMLA FP8 KV ($c_{\mathrm{phys}} = 54{,}728$\,B/token, $d_{\mathrm{row}} = 788$\,B: $656$\,B MLA latent $+ 132$\,B $K_{\mathrm{idx}}$), Host HiCache, EAGLE MTP ($3$ steps, top-$1$, $4$ draft tokens; denoted $3/1/4$), and a fixed static memory fraction.
In \sys{}, Prefill runs with CUDA graph disabled, dual-slot target scratch plus single-slot MTP draft scratch ($k_{\mathrm{buf}} = 2{+}1 = 3$), and sharded P$\to$D staging enabled ($4$ send buffers of $213.78$\,MiB each, $M_{\mathrm{send}} = 0.835$\,GiB/GPU). After loading target and MTP weights and reserving static runtime workspaces ($M_{\mathrm{avail}} = 15.925$\,GiB/GPU), carving out $M_{\mathrm{send}}$ leaves $M_{\mathrm{budget}} = 15.090$\,GiB/GPU shared between persistent KV and 3-slot dynamic scratch.

Unmodified SGLang v0.5.23 requires the TRTLLM sparse MLA backend in its DSA KV-sharding validation guard and rejects FlashMLA; on Cluster~A, that TRTLLM sparse-MLA backend is unavailable (and generic SGLang staging is rejected under KV sharding, so $M_{\mathrm{send}} = 0$).
To isolate scratch sizing without altering upstream budgeting logic, we tested a diagnostic copy of v0.5.23 with only the two-line backend validation check relaxed (${\approx}15.39$\,GiB/GPU available net budget under default Prefill runtime settings); this diagnostic change does not imply FlashMLA execution support.
Upstream SGLang \texttt{KVShard} (v0.5.23) instantiates Equation~\eqref{eq:static_m_scratch} with a fixed source-level multiplier $m = 8$ across two target and two draft slots ($k_{\mathrm{buf}} = 4$).

\begin{figure}[t]
\centering
\includegraphics[width=\textwidth]{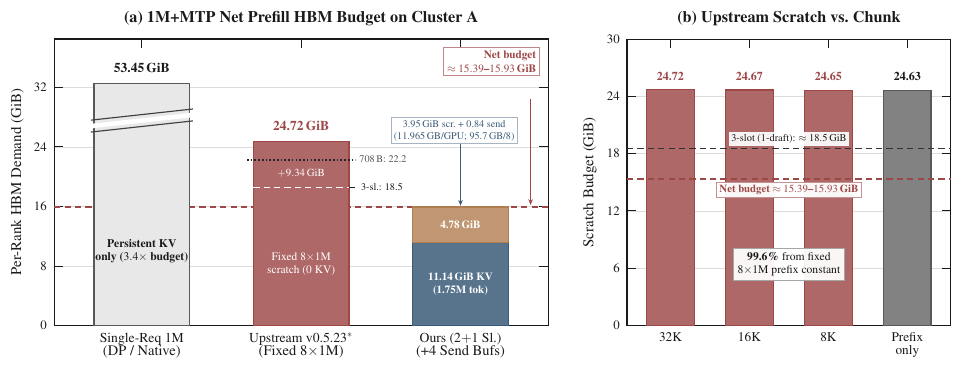}
\caption{\textbf{Cluster~A 1M+MTP Net Prefill HBM Budget Analysis ($d{=}788$\,B, $P{=}64$, $C{=}32{,}768$, Fixed Static Memory Fraction).} \textbf{(a)} Per-rank HBM demand vs.\ available net prefill budget (${\approx}15.39$--$15.93$\,GiB/GPU): a single 1M request under DP/Native requires $53.45$\,GiB of persistent KV alone; $^*$upstream v0.5.23 diagnostic copy (only the two-line backend guard relaxed; unmodified v0.5.23 rejects FlashMLA) reserves $24.721$\,GiB across $2{+}2$ slots under its fixed $8{\times}1\text{M}$ policy (${\approx}+9.34$\,GiB overflow before persistent KV allocation; horizontal ticks mark analytical 3-slot single-draft reduction at $18.54$\,GiB and 4-slot $708$\,B TRTLLM sizing at $22.21$\,GiB, both still above budget); \sys{} reserves $4.782$\,GiB total ($2.631$\,GiB target 2-slot $+ 1.316$\,GiB draft 1-slot scratch $+ 0.835$\,GiB across $4$ send buffers; $75.17$\,MiB startup scratch, ${\sim}2.38$\,GiB projected 1M scratch peak) and leaves $11.143$\,GiB/GPU ($11.965$\,GB/GPU; $95.719$\,GB across 8 GPUs) to instantiate $1{,}748{,}992$ logical KV slots across CP8. \textbf{(b)} Upstream fixed scratch stays above $24.62$\,GiB ($18.47$\,GiB if 3-slot) even as chunk size drops from 32K to 8K because $99.6\%$ comes from the $8{\times}1\text{M}$ prefix constant.}
\label{fig:scratch_budget}
\end{figure}

\begin{table}[t]
\centering
\caption{Cluster~A prefill 1M+HiCache+MTP pool-initialization summary (8-GPU TP8/CP8, GLM-5.3 FP8, FlashMLA $d{=}788$\,B/row, fixed static memory fraction; binary $1\,\text{GiB}=2^{30}$\,B, decimal $1\,\text{GB}=10^9$\,B). Unmodified SGLang v0.5.23 rejects FlashMLA at backend validation; the diagnostic copy relaxes only the two-line backend guard while keeping upstream $2{+}2$-slot sizing verbatim. Numbers reflect prefill pool initialization only, separate from \S\ref{sec:eval_cap}'s no-MTP $2.26$M-slot Cluster~A run.}
\label{tab:clustera_pool_sizing}
\footnotesize
\setlength{\tabcolsep}{4.2pt}
\renewcommand{\arraystretch}{1.12}
\resizebox{\textwidth}{!}{%
\begin{tabular}{@{}lcc@{}}
\toprule
\textbf{Prefill Sizing Metric (per GPU unless noted)} & \textbf{Upstream v0.5.23 (Diagnostic Copy)} & \textbf{\sys{} (Ours, $2{+}1$ Slots + Staging)} \\
\midrule
Net Prefill HBM Budget $M_{\mathrm{avail}}$ / $M_{\mathrm{budget}}$ (GiB) & ${\approx}15.39$ ($M_{\mathrm{send}}{=}0$, est.) & $15.925$ / $15.090$ (after $0.835$ send) \\
Charged Prefix / Total Rows per Scratch Slot ($d{=}788$\,B) & $8{,}388{,}608$ / $8{,}421{,}440$ & $1{,}759{,}744$ / $1{,}792{,}576$ \\
Target Dual-Slot / Draft Scratch Reserved (GiB) & $12.361$ ($2$ slots) / $12.361$ ($2$ slots) & $\mathbf{2.631}$ ($2$ slots) / $\mathbf{1.316}$ ($1$ slot) \\
Sharded P$\to$D Send Buffers ($4$ queues, GiB) & $0$ (staging disabled) & $\mathbf{0.835}$ \\
Total Transient Budget Reserved (Scratch + Send, GiB) & $24.721$ ($18.541$ if 1-slot draft) & $\mathbf{4.782}$ ($3.947$ scratch $+ 0.835$ send) \\
Available Persistent KV Pool per GPU & ${\approx}-9.34$\,GiB (8/8 ranks fail) & $\mathbf{11.965\,\textbf{GB}}$ ($11.143$\,GiB; 8/8 succeed) \\
8-GPU Aggregate Persistent KV Pool & Not initialized & $\mathbf{95.719\,\textbf{GB}}$ ($89.145$\,GiB) \\
Physical Pages / Physical Token Slots per GPU & --- & $3{,}416$ / $218{,}624$ \\
CP8 Logical Persistent KV Pool (tokens) & --- & $\mathbf{1{,}748{,}992}$ \\
\bottomrule
\end{tabular}%
}
\end{table}

Figure~\ref{fig:scratch_budget} and Table~\ref{tab:clustera_pool_sizing} summarize the outcome:
\begin{itemize}[leftmargin=1.4em,itemsep=2pt,topsep=2pt]
  \item \textbf{Fixed 8-Context Reserve Exhausts Tight Budgets (Even Under a 1-Slot Draft Reduction):} Upstream's prefix multiplier of $8$ is a deterministic default well suited to high-memory accelerators batching multiple long prefixes without dynamic reallocation. Because v0.5.23 fixes this constant at $8$ across $2{+}2$ slots regardless of request concurrency, its verbatim $24.721$\,GiB/GPU scratch reservation exceeds the ${\approx}15.39$\,GiB/GPU net budget by ${\approx}9.34$\,GiB/GPU before CUDA allocation begins. All 8 ranks fail pool sizing with an out-of-memory error, and shrinking chunk size from 32K to 8K trims $<0.08$\,GiB because $99.6\%$ comes from the $8{\times}1\text{M}$ prefix term (Appendix Table~\ref{tab:chunk_sensitivity}). Constructively, the full $24.721$\,GiB figure is not intrinsic to fixed 8-context batching: specializing the 1-layer sequential MTP draft pool from two slots to one ($k_{\mathrm{buf}}{=}3$) would cut that fixed $8{\times}1\text{M}$ FlashMLA reserve by $25\%$ to $18.541$\,GiB/GPU ($16.659$\,GiB/GPU under analytical $708$\,B TRTLLM width). Under Cluster~A's ${\approx}15.39$--$15.93$\,GiB net envelope, however, an $18.54$\,GiB static reserve would still overflow by ${\approx}2.6$--$3.15$\,GiB/GPU without dynamic pool-bounded sizing. Analytically setting a static multiplier to $m{=}1$ would fit a single 1M context at $2.38$\,GiB/$3.17$\,GiB for $3$-/$4$-slot layouts, though without automatic adaptation to $M_{\mathrm{budget}}$.
  \item \textbf{Single-Slot Draft and Dynamic Scratch Initialize $1.75\text{M}$ Slots:} Whereas Equation~\eqref{eq:coupled_clamped} models ideal joint sizing, our single-pass startup estimator computes the prefix cap from $M_{\mathrm{budget}} = 15.090$\,GiB/GPU before deducting $\Phi_0 = 32{,}832$ (after reserving $0.835$\,GiB/GPU for four 32K P$\to$D send buffers, $4 \times 4{,}096 \times 54{,}728$\,B). The resulting prefix reservation covers $3{,}437$ gather granules ($1{,}759{,}744$ prefix rows, or $1{,}792{,}576$ total rows/slot), while the final persistent pool holds $3{,}416$ granules ($1{,}748{,}992$ slots, $21$ granules apart). Scratch takes $2.631$\,GiB/GPU for target dual-slot buffers and $1.316$\,GiB/GPU for the draft single-slot buffer ($3.947$\,GiB/GPU scratch subtotal; $4.782$\,GiB/GPU total with send buffers). That leaves $11.965$\,GB/GPU ($11.143$\,GiB/GPU: $10.983$\,GiB target $+ 0.160$\,GiB MTP; $95.719$\,GB across 8 GPUs) to instantiate $\mathbf{1{,}748{,}992}$ persistent logical slots across CP8 ($3{,}416$ pages $= 218{,}624$ physical slots/rank, $1.67\times$ a single $2^{20}$ context). Continuous Equation~\eqref{eq:coupled_clamped_sol} predicts $1{,}751{,}753$ tokens and $3.929$\,GiB scratch at $M_{\mathrm{budget}} = 15.090$\,GiB ($k_{\mathrm{buf}}{=}3$), agreeing within $0.16\%$ in logical capacity and $0.018$\,GiB in scratch. Lazy materialization allocates only $75.17$\,MiB/GPU across the three scratch slots at startup (${\sim}2.38$\,GiB/GPU projected 3-slot scratch peak for a single near-1M prefix); worst-case reservation and startup allocation measure different quantities and should not be divided as a savings ratio.
  \item \textbf{Scope of This Diagnostic:} Both P and D nodes passed startup health checks and short-context 8K cold/warm verification probes under this 1M+MTP+staging configuration. This study validates prefill-side 1M pool initialization and memory budgeting only (zero end-to-end 1M requests were executed; \S\ref{sec:limitations}).
\end{itemize}

\subsubsection{Multi-Writer Staged \texorpdfstring{P$\to$D}{P-to-D} Transfer Case Study (Cluster~B)}

\begin{figure}[t]
\centering
\includegraphics[width=\textwidth]{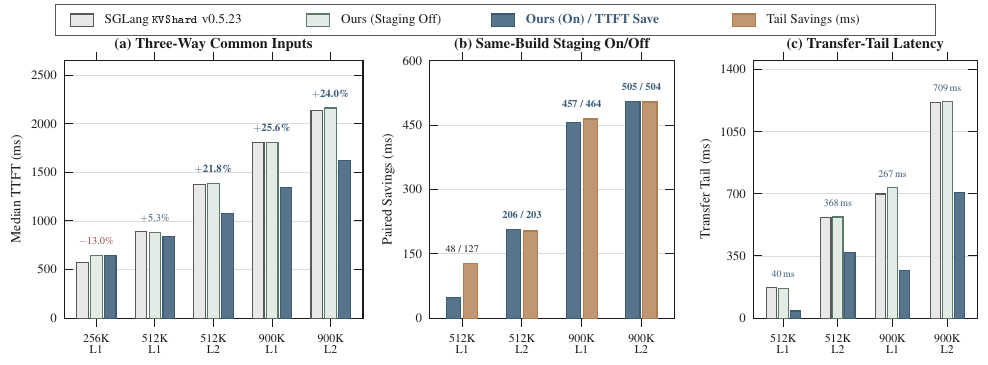}
\caption{\textbf{Cluster~B Three-Way Comparison and Same-Build Staging Toggle Ablation (GLM-5.3 FP4, 4P+4D, Single Concurrency, \texttt{ms}).} \textbf{(a)} Three-way common-input median TTFT (labels show TTFT reduction of Staging On vs.\ v0.5.23, matching Table~\ref{tab:clusterb_threeway}; positive is faster, negative is slower): at 512K--900K, unmodified SGLang \texttt{KVShard} v0.5.23 and our build with Staging Off match within ${\sim}1\%$, whereas enabling Staging cuts median TTFT by $21.8\%$ (512K L2), $25.6\%$ (900K L1), and $24.0\%$ (900K L2); at 256K L1, the $-13.0\%$ gap vs.\ v0.5.23 already appears with Staging Off (cross-version baseline difference). \textbf{(b)} Same-build strictly paired TTFT savings vs.\ P$\to$D transfer-tail savings align nearly 1:1 on 512K L2 ($205.8$ vs.\ $203.0$\,ms), 900K L1 ($456.7$ vs.\ $464.0$\,ms), and 900K L2 ($504.7$ vs.\ $503.7$\,ms). \textbf{(c)} Three-way common-sample transfer-tail medians show the same reduction. Panels~(b)--(c) focus on 512K--900K because 256K L1/L2 had smaller sample sizes ($n{=}3$--$9$) and lacked complete three-way tail counters; same-build 256K L1 is $+0.17\%$ median / $-27.1$\,ms paired TTFT savings (Table~\ref{tab:clusterb_ablation}).}
\label{fig:kvshard_staging}
\end{figure}

To compare sharded P$\to$D transfer strategies on a platform natively supported by both implementations, we evaluated unmodified SGLang v0.5.23 (commit \texttt{297e54f}) alongside our implementation (with segmented multi-writer P$\to$D staging toggled \emph{Off} and \emph{On}) on a single-node 8-GPU Cluster~B 1P1D deployment.
The cluster runs 4 Prefill GPUs (TP4/CP4) and 4 Decode GPUs (TP4/Attention-DP4, prefix reuse disabled), each configured with a fixed static memory fraction. Both sides serve FP4-quantized GLM-5.3 with dual TRTLLM backends, FP8 KV, $1\text{M}$ context, $32\text{K}$ chunk, $P{=}64$, Host HiCache, and EAGLE MTP ($3/1/4$) at concurrency $1$.
All three configurations used Mooncake with matched Prefill and Decode CLI arguments, matched visible-device assignments, matched 32-thread transfer worker pools, and the generic SGLang staging buffer disabled as required by \texttt{KVShard} validation in v0.5.23 (\S\ref{sec:write_pd}).
As noted in \S\ref{sec:write_pd}, upstream v0.5.23 already sends owner-local pages concurrently from all CP prefill ranks, merges intervals contiguous on both endpoints, and enables early transfer of eligible GPU-resident prefixes by default.
We measure end-to-end TTFT (HTTP dispatch to first non-empty text, in \texttt{ms}) and the shared P$\to$D KV-transfer tail stage metric (from final segment submission through transfer confirmation, cache release, and sender cleanup).
To separate staging from cross-version differences, we run two evaluations plotted in Figure~\ref{fig:kvshard_staging}. First, \textbf{three-way common-input comparisons} use unmodified v0.5.23 as a cross-version reference under the tested configuration alongside our build with Staging Off and On (Table~\ref{tab:clusterb_threeway}; 900K v0.5.23 numbers come from the multi-length run and remain marked cross-batch). Second, \textbf{same-build paired Staging On/Off ablations} match requests by input, round, and Decode rank (Table~\ref{tab:clusterb_ablation}), isolating segmented packing, dedicated send/ring buffers, per-writer scheduling, and decode-side scatter.

\begin{table}[t]
\centering
\caption{Cluster~B three-way common-input median TTFT and transfer-tail latencies (\texttt{ms}) comparing unmodified SGLang \texttt{KVShard} v0.5.23 against our build with segmented P$\to$D staging Off and On (512K/256K same-batch: 13/3 common inputs; 900K cross-batch: 5 common inputs; positive reduction \texttt{Red.} indicates faster than v0.5.23, negative indicates slower). Transfer-tail medians cover common requests with valid stage counters on all three builds.}
\label{tab:clusterb_threeway}
\scriptsize
\setlength{\tabcolsep}{3.8pt}
\renewcommand{\arraystretch}{1.12}
\resizebox{\textwidth}{!}{%
\begin{tabular}{@{}lrccccccc@{}}
\toprule
\textbf{Workload} & \textbf{Req/Grp} & \textbf{v0.5.23} & \textbf{Ours Off} & \textbf{Ours On} & \textbf{Off vs.\ v0.5.23} & \textbf{On vs.\ v0.5.23} & \multicolumn{2}{c}{\textbf{Transfer Tail (v0.5.23 / Off / On)}} \\
 & & \textbf{(ms)} & \textbf{(ms)} & \textbf{(ms)} & \textbf{(Red.\ \%)} & \textbf{(Red.\ \%)} & \textbf{Valid $n$} & \textbf{(ms)} \\
\midrule
256K L1 & 9 & $568.1$ & $643.3$ & $642.2$ & $-13.23\%$ & $-13.04\%$ & --- & --- \\
256K L2 & 3 & $873.1$ & $897.2$ & $845.3$ & $-2.76\%$ & $+3.19\%$ & --- & --- \\
512K L1 & 52 & $890.3$ & $879.9$ & $\mathbf{843.0}$ & $+1.16\%$ & $+5.31\%$ & 51 & $170.9$ / $167.3$ / $\mathbf{39.8}$ \\
512K L2 & 39 & $1{,}374.7$ & $1{,}388.6$ & $\mathbf{1{,}075.6}$ & $-1.01\%$ & $\mathbf{+21.76\%}$ & 37 & $565.9$ / $569.2$ / $\mathbf{367.8}$ \\
900K L1 & 25 & $1{,}809.0$ & $1{,}806.9$ & $\mathbf{1{,}345.2}$ & $+0.11\%$ & $\mathbf{+25.64\%}$ & 22 & $698.7$ / $733.9$ / $\mathbf{267.0}$ \\
900K L2 & 20 & $2{,}140.6$ & $2{,}163.4$ & $\mathbf{1{,}626.3}$ & $-1.07\%$ & $\mathbf{+24.03\%}$ & 18 & $1{,}214.0$ / $1{,}218.7$ / $\mathbf{709.0}$ \\
\bottomrule
\end{tabular}%
}
\end{table}

\begin{table}[t]
\centering
\caption{Cluster~B same-build strictly paired Staging On/Off ablation matched by input, round, and Decode rank (\texttt{ms}; 256K: 3 inputs, On$\to$Off; 512K: 13 inputs, Off$\to$On; 900K: 8 inputs, Off$\to$On). Paired savings report $\mathrm{median}(\mathrm{Off} - \mathrm{On})$; positive values favor Staging On. Separate group medians and paired medians are not directly additive.}
\label{tab:clusterb_ablation}
\scriptsize
\setlength{\tabcolsep}{3.8pt}
\renewcommand{\arraystretch}{1.12}
\resizebox{\textwidth}{!}{%
\begin{tabular}{@{}lrrrrrrrr@{}}
\toprule
\textbf{Workload} & \textbf{Off Med.} & \textbf{On Med.} & \textbf{Med.\ Red.} & \textbf{Paired TTFT} & \textbf{TTFT} & \textbf{Paired Tail} & \textbf{Tail Win /} & \textbf{Paired P-Fwd} \\
 & \textbf{(ms)} & \textbf{(ms)} & \textbf{(\%)} & \textbf{Save (ms)} & \textbf{Wins} & \textbf{Save (ms)} & \textbf{Valid Pairs} & \textbf{Save (ms)} \\
\midrule
256K L1 & $643.3$ & $642.2$ & $+0.17\%$ & $-27.1$ & $4/9$ & $15.1$ & $9/9$ & $-45.4$ \\
256K L2 & $897.2$ & $845.3$ & $+5.79\%$ & $51.9$ & $3/3$ & $82.1$ & $3/3$ & $-5.2$ \\
512K L1 & $879.9$ & $843.0$ & $+4.19\%$ & $48.4$ & $45/52$ & $127.4$ & $51/52$ & $-71.0$ \\
\textbf{512K L2} & $1{,}388.6$ & $\mathbf{1{,}075.6}$ & $\mathbf{+22.54\%}$ & $\mathbf{205.8}$ & $\mathbf{38/39}$ & $\mathbf{203.0}$ & $\mathbf{38/38}$ & $-6.5$ \\
\textbf{900K L1} & $1{,}816.0$ & $\mathbf{1{,}334.8}$ & $\mathbf{+26.50\%}$ & $\mathbf{456.7}$ & $\mathbf{39/40}$ & $\mathbf{464.0}$ & $\mathbf{37/38}$ & $+12.7$ \\
\textbf{900K L2} & $2{,}136.7$ & $\mathbf{1{,}636.7}$ & $\mathbf{+23.40\%}$ & $\mathbf{504.7}$ & $\mathbf{32/32}$ & $\mathbf{503.7}$ & $\mathbf{31/31}$ & $-6.7$ \\
900K Cold & $45{,}238.8$ & $44{,}896.8$ & $+0.76\%$ & $238.1$ & $8/8$ & $119.4$ & $8/8$ & $+144.9$ \\
\bottomrule
\end{tabular}%
}
\end{table}

Four observations follow from Tables~\ref{tab:clusterb_threeway}--\ref{tab:clusterb_ablation} and Appendix~\ref{app:kvshard_details}:
\begin{enumerate}[leftmargin=1.6em,itemsep=2pt,topsep=2pt]
  \item \textbf{Baseline Alignment and Isolated Staging Effects Across 256K--900K:} On the 512K and 900K common inputs in Table~\ref{tab:clusterb_threeway}, median TTFT with Staging Off differs from unmodified v0.5.23 by at most $1.2\%$. Transfer-tail medians differ by up to $5.1\%$ ($-2.11\%$ at 512K L1; $+5.04\%$ at 900K L1; Appendix Table~\ref{tab:clusterb_900k_dist} reports a separate strictly matched 900K subset). In the same-build toggle study (Table~\ref{tab:clusterb_ablation}), Staging On lowers median TTFT by $\mathbf{22.54\%}$ on 512K L2 ($205.8$\,ms paired savings, $38/39$ wins), $\mathbf{26.50\%}$ on 900K L1 ($456.7$\,ms, $39/40$ wins; P90 $2{,}298.5 \to 1{,}394.1$\,ms), and $\mathbf{23.40\%}$ on 900K L2 ($504.7$\,ms, $32/32$ wins; P90 $2{,}578.5 \to 1{,}873.7$\,ms). Smaller reductions appear at 512K L1 ($4.19\%$, $45/52$ wins) and 256K L1 ($0.17\%$, $4/9$ wins; $-13.04\%$ vs.\ v0.5.23 in Table~\ref{tab:clusterb_threeway}). Cold 900K prefill shows no regression ($+0.76\%$ reduction, $8/8$ wins). In a separate 300-request multi-length run against unmodified v0.5.23 (5 inputs/length; Appendix Table~\ref{tab:clusterb_multilen}), Staging On lowers 256K, 512K, and 900K L2 median TTFT by $16.3\%$ ($19/20$), $16.8\%$ ($20/20$), and $21.8\%$ ($20/20$), with $57/57$ valid L2 transfer-tail wins.
  \item \textbf{Paired TTFT and Transfer-Tail Savings:} Across 512K L2, 900K L1, and 900K L2 in the same-build toggle study, paired TTFT savings ($205.8$, $456.7$, $504.7$\,ms across $39$, $40$, and $32$ pairs) closely track paired P$\to$D transfer-tail savings ($203.0$, $464.0$, $503.7$\,ms across $38$, $38$, and $31$ valid pairs). Paired prefill-forward deltas stay small (${\le}12.7$\,ms), and 512K L2 GPU-timeline host-reload medians are nearly identical ($150.1$\,ms v0.5.23 vs.\ $150.4$\,ms Staging On).
  \item \textbf{Clear L1 Overlap Boundary at Shorter Contexts:} All runs retained SGLang's default early-transfer configuration for eligible GPU-resident (L1) prefix pages (without overriding or tracing per-request overlap timestamps). Under this mechanism, L1-resident pages can start transmitting before prefill finishes, which matches the observed length trend. At 256K L1, same-build Staging Off vs.\ On stays nearly flat ($+0.17\%$ median, $4/9$ wins) because $15.1$\,ms of tail savings are offset by a $45.4$\,ms longer prefill forward pass, consistent with concurrent pack-stream contention. The $-13.04\%$ delta vs.\ v0.5.23 already appears with Staging Off ($-13.23\%$) as a non-staging cross-version baseline difference. At 512K L1, Staging trims TTFT modestly ($4.19\%$, $45/52$ wins): its $127.4$\,ms tail savings are partly offset by a $71.0$\,ms longer prefill forward pass, again pointing to pack-stream contention during prefill. At 900K L1 ($29$ segments per request across $4$ writers), an unhidden transfer tail remains after prefill forward ($713.8 \to 255.6$\,ms). That tail reduction dominates over packing overhead and accounts for the $26.50\%$ reduction across the full segmented staging pipeline.
  \item \textbf{Memory Overhead and Scope Boundaries:} Segmented staging allocates $1.48$\,GiB/GPU of Prefill send buffers and $4$\,GiB/GPU of Decode ring buffers. These single-node, single-concurrency measurements (with one independent server launch per batch at 900K; Appendix Table~\ref{tab:clusterb_900k_dist}) isolate transfer-path behavior rather than multi-concurrency throughput or general system ranking.
\end{enumerate}

\section{Related Work}
\label{sec:related}

We group prior work along three axes: serving engines and sparse MLA architectures, sequence/context-parallel KV sharding, and disaggregated hierarchical KV caching.

\paragraph{LLM Serving Engines, Sparse MLA, and Speculative Decoding.}
Continuous iteration-level batching~\citep{yu2022orca} and chunked prefill~\citep{agrawal2024sarathi} improved GPU utilization in modern LLM serving.
To eliminate KV memory fragmentation and reuse shared prefixes across multi-turn sessions, vLLM introduced PagedAttention~\citep{kwon2023vllm} and SGLang introduced RadixAttention~\citep{zheng2024sglang}.
At the model and kernel levels, FlashAttention-2~\citep{dao2024flashattention2}, Multi-Head Latent Attention (MLA)~\citep{deepseekai2024deepseekv2,deepseekai2024deepseekv3}, Native Sparse Attention~\citep{yuan2025nsa}, and DeepSeek/Dynamic Sparse Attention (DSA)~\citep{deepseekai2025deepseekv32,glm5team2026glm5} compress per-token KV footprints and reduce long-context attention FLOPs. Speculative decoding~\citep{leviathan2023speculative}, EAGLE~\citep{li2024eagle}, and Multi-Token Prediction (MTP)~\citep{deepseekai2024deepseekv3} accelerate autoregressive generation.
\sys{} operates beneath radix/paged KV managers on MoE+MLA+DSA+MTP models to eliminate the orthogonal multi-GPU KV duplication introduced by prefill-tier Context Parallelism.

\paragraph{Sequence/Context Parallelism and KV Sharding.}
Tensor Parallelism~\citep{narayanan2021megatron} and Pipeline Parallelism~\citep{huang2019gpipe} shard model weights across GPUs, while Ring Attention~\citep{liu2023ringattention} introduced blockwise KV ring communication overlapped with training attention.
For inference serving, LoongServe~\citep{wu2024loongserve} introduced elastic sequence parallelism to adjust parallel degrees across requests, and Star Attention~\citep{acharya2024starattention} reduced long-context prefill cost via approximate block-sparse anchor attention. By contrast, \sys{} preserves exact attention semantics and targets persistent prefix-cache storage inside a fixed CP group.
On sequence-dimension sharding, related work focuses on decode-oriented architectures. Helix Parallelism~\citep{bhatia2025helix} shards KV across GPUs during multi-million-token decoding via query gathering and log-sum-exp (LSE) reduction, and vLLM's Prefill/Decode Context Parallelism (PCP/DCP) uses block/token-interleaved KV partitioning~\citep{vllm_cp_interleave}, whose modulo striping rule resembles Equation~\eqref{eq:ownership}.
However, these decode-focused and general sequence-parallel schemes target autoregressive LSE reduction or standard dense/MLA execution rather than global-view DSA Indexer prefill, where every rank needs full historical $K_{\mathrm{idx}}$ and MLA latent views.
On the SGLang prefill tier, official \layersplit{}~\citep{sglang_pr29421} partitions KV along transformer layers, which recovers HBM capacity but incurs $O(C_{\mathrm{L1}})$ full-pool per-layer broadcasts and layer-index coupling with PP and simultaneous HiCache+MTP.
\sys{} differs from \layersplit{} by unifying MLA latent KV, DSA $K_{\mathrm{idx}}$, and MTP draft states under one page-orthogonal bijection paired with rank-regularized zero-permute dynamic scratch and dual-stream layer-ahead \texttt{AllGather} prefetching.

\paragraph{SGLang \textnormal{\texttt{KVShard}} and Public Community Development.}
Concurrently with our independent production development, the SGLang community built \texttt{KVShard}, a page-level sequence-dimension KV sharding architecture that evolved publicly across several stages.
Early exploration opened on May 20, 2026 (PR~\#25846~\citep{sglang_kvshard_25846}, closed unmerged on August 7, 2026).
A redesigned monolithic prototype opened on July 8, 2026 (PR~\#30501~\citep{sglang_kvshard_30501}) with logical-page sharding, owner-local writes, side-stream layer-ahead \texttt{AllGather} into scratch buffers, and ownership-filtered P$\to$D transfer. By July 20, it added rotated owner-classed allocation and batch size $>1$ prefill.
This prototype was later decomposed into staged upstream merges between September 11 and October 20, 2026 (PRs~\#38356, \#37615, \#38468, \#39964, \#40102, and \#38473).
Follow-on pull requests added DSA indexer sharding (PR~\#40925, included in SGLang v0.5.22), MTP sharding (PR~\#40929), DSA attention sharding (PR~\#44280), and Zero-SM \texttt{AllGather} (PR~\#44029, merged October 24). End-to-end GLM DSA/MTP integration with PD and CPU HiCache landed in PR~\#42973 (merged October 27~\citep{sglang_kvshard_42973}) and shipped in the November 2, 2026 SGLang v0.5.23 release alongside the LMSYS technical blog~\citep{lmsys_hicache_2026}.
That blog reports production FP4-quantized GLM-5.2 results on high-memory next-generation enterprise GPUs ($+40.48$\,pp GPU hit rate, $-81.2\%$ host reload tokens, $-56.2\%$ average prefill queue time, and $-31.3\%$ average prefill forward time). Those GLM-5.2 metrics are not directly comparable to our GLM-5.3 benchmarks.
After v0.5.23, upstream \texttt{main} added gated \texttt{AllGather} (PR~\#45947, merged November 12) and broader model/backend support (PRs~\#44447, \#53553, \#52858), and closed PR~\#30501 on November 18.
In separate December 2026 source inspections of upstream SGLang \texttt{main} (commits \texttt{ce02f5d} and \texttt{05be8e4}), the standard CUDA DSA KV-sharding path still required TRTLLM for both prefill and decode, and the scratch prefix multiplier remained fixed at eight regardless of the request limit. Generic disaggregated GPU staging was also still rejected under KV sharding, while NIXL KV/CP packing paths excluded MLA or draft KV. We did not benchmark those \texttt{main} commits.

Both efforts share the high-level goal of eliminating CP KV replication via page-level arithmetic sharding, owner-local writes, owner-grouped zero-permute page-table remapping, side-stream layer-ahead gathering, and unified DSA/MTP/CPU HiCache integration. We do not claim exclusive originality or priority over these shared mechanisms.
At the systems level, the two implementations make distinct engineering trade-offs.
Upstream v0.5.23 pairs rotated owner-classed allocation, static 8-context scratch budgeting (suited to batching multiple long prefixes with small incremental extensions on high-memory accelerators), Zero-SM \texttt{AllGather}, and multi-rank owner-filtered direct P$\to$D transfer with contiguous-interval merging and default early transmission of GPU-resident prefixes.
\sys{} emphasizes configurable dynamic scratch buffering for tight-HBM 1M deployments, dedicated CP-sharded multi-writer P$\to$D staging, and native PP composability.
We compare capacity and NIAH latency against Native and \layersplit{} (\S\ref{sec:eval_cap}--\S\ref{sec:eval_niah}) and multi-turn serving against Native with all-CP P$\to$D transfer, HiCache, and MTP (\S\ref{sec:eval_prod}). Section~\ref{sec:eval_kvshard} reports separate SGLang \texttt{KVShard} (v0.5.23) case studies.

\paragraph{Disaggregated Serving and Hierarchical/Remote KV Caching.}
DistServe~\citep{zhong2024distserve} and Splitwise~\citep{patel2024splitwise} showed that disaggregating Prefill and Decode eliminates phase interference under TTFT/TPOT SLAs, while HexGen-2~\citep{jiang2025hexgen2} and HexGen-3~\citep{jiang2025hexgen3} added analytical cost modeling and heterogeneous autoscaling.
To scale prefix capacity beyond GPU HBM, Mooncake~\citep{qin2024mooncake}, Strata~\citep{xie2025strata}, and LMCache~\citep{liu2025lmcache} manage multi-tier CPU DRAM, SSD, and RDMA KV pools across serving instances.
For context-parallel remote tiers, recent work by Ibrahim~\citep{ibrahim2026remotekv} analyzes remote LMCache fetch-vs.-recompute trade-offs on GLM-5.3 MLA under PCP8 and introduces rank-sharded remote KV storage with asynchronous loading to avoid lockstep remote stalls.
Our work is complementary: whereas~\citep{ibrahim2026remotekv} models and shards external remote KV storage tiers, \sys{} eliminates $N_{\mathrm{cp}}\times$ duplication \emph{inside} the serving engine across L1 GPU HBM, L2 Host HiCache, and staged P$\to$D transfers. It also unifies DSA $K_{\mathrm{idx}}$ and MTP states and characterizes the intra-CP $O(S_{\mathrm{hit}})$ vs.\ $O(C_{\mathrm{L1}})$ communication law against \layersplit{}.

\section{Limitations, Conclusion, and Future Work}
\label{sec:conclusion}

\subsection{Limitations and Scope}
\label{sec:limitations}

While \sys{} breaks the Prefill-side KV capacity wall in context-parallel MoE+DSA deployments, five practical boundaries remain:
\begin{enumerate}[leftmargin=1.6em,itemsep=2pt,topsep=2pt]
  \item \textbf{Decode-Tier Capacity Bottleneck for End-to-End 1M Context:} Expanding Prefill's logical KV pool to $2.26$M tokens enables 1M-token prefill, but end-to-end 1M serving also requires the disaggregated Decode tier to hold the transferred KV cache. On Cluster~A (FP8 testbed), Decode's independent $563{,}904$-token pool caps single-request evaluation at 512K. Reaching end-to-end 1M requests requires pairing Prefill \sys{} with higher-capacity Decode nodes (e.g., FP4 weights, higher TP, or Decode-side KV sharding).
  \item \textbf{Overlap Boundary Beyond 128K, Lighter Models, or Inter-Node CP:} Dual-stream layer-ahead prefetch hides \texttt{AllGather} latency when per-layer compute exceeds intra-CP collective time ($t_{\mathrm{comp}} > t_{\mathrm{comm}}$). Our paired \texttt{Null-AllGather} ablation corroborates this overlap up to 128K on GLM-5.3 over the intra-node interconnect, where per-layer gather takes ${\sim}10\%$--$18\%$ of layer compute. At 256K--512K (where linear gather volume grows toward ${\sim}60\%$--$70\%$ of per-layer compute), on compute-light dense GQA models with higher KV-to-FLOP ratios, or under cross-node RDMA CP ($N_{\mathrm{cp}} > 8$), gather latency can move onto the critical path. Extending \texttt{Null-AG} and \texttt{Sync-AllGather} controls to 256K--512K remains future work.
  \item \textbf{Dynamic Scratch Peak and Fragmentation Skew Under Concurrent Batches:} Our on-demand scratch scales with the active batch's deduplicated resident prefix pages. Paged batch admission checks per-request padded gather spans $\sum_i G\lceil S_{\mathrm{hit},i}/G \rceil$, and under heavily fragmented multi-turn radix trees per-rank padding scales with $N_{\mathrm{cp}} n_{\mathrm{pad}}$. While small for single long-context chunks (${\approx}0.19$--$0.21$\,GB at 128K), admitting many simultaneous long-prefix requests in one prefill batch requires scheduler admission budgeting to bound peak temporary scratch HBM.
  \item \textbf{Empirical Evaluation Scope (PP Latency, Staging Isolation, Trial Variance \& Patched \layersplit{}):} Our PP capacity analysis in \S\ref{sec:bg_modeling} is parametric, and we empirically verify PP HBM expansion ($3.30\times$, $543.6\text{K} \to 1.79\text{M}$ tokens) on TP4$\times$PP2+CP4 (\S\ref{sec:eval_cap}). End-to-end PP latency and micro-batch overlap profiling remain future work. On Cluster~A, we evaluated the combined implementation at 256K--512K without toggling P$\to$D staging independently; staging is isolated at 128K on Cluster~A (\S\ref{sec:eval_ablation}) and under Cluster~B's single-concurrency configuration (\S\ref{sec:eval_kvshard}). Cluster~A L2/cold NIAH runs and Cluster~B concurrency points also report single-run ($n{=}1$) measurements without multi-trial variance bars. Because upstream \layersplit{} hits the HiCache+MTP host-layer index bug (\S\ref{sec:bg_designspace}), our Cluster~B production multi-turn benchmark compares against \texttt{Native (all-CP)}+HiCache+MTP; evaluating a patched \layersplit{} in that high-concurrency regime remains an open engineering benchmark.
  \item \textbf{Scope of SGLang \texttt{KVShard} Case Studies:} Our primary capacity, NIAH, and multi-turn benchmarks (\S\ref{sec:eval_cap}--\S\ref{sec:eval_ablation}) evaluate \texttt{Native} and \layersplit{} baselines, whereas \S\ref{sec:eval_kvshard} isolates two specific design trade-offs with SGLang \texttt{KVShard} (v0.5.23). On Cluster~A, the 1M+MTP sizing study covers prefill pool initialization only. Its FlashMLA diagnostic copy uses a two-line backend-guard relaxation (unmodified v0.5.23 rejects FlashMLA), and zero end-to-end 1M requests were executed. On Cluster~B, the three-way and same-build staging toggle measurements cover single-node, single-concurrency workloads (with one independent launch per batch at 900K). They do not imply multi-concurrency throughput parity or a general end-to-end performance ranking between the two codebases. Broad head-to-head benchmarking across aligned revisions, shared backends, multi-request concurrency, and matched scratch/staging memory budgets remains future work.
\end{enumerate}

\subsection{Conclusion and Future Work}

Context Parallelism provides $7$--$9\times$ Indexer and sparse MLA speedups on MoE+DSA long-context prefill, yet native CP replication creates a cascading KV capacity wall across GPU HBM, Host HiCache, and P$\to$D transfer.
We presented \sys{}, a page-orthogonal persistent KV sharding architecture that unifies MLA latent KV, DSA $K_{\mathrm{idx}}$, and MTP states under consensus-free contiguous page and block striping across all three serving tiers.
It pairs rank-regularized zero-permute scratch assembly, dual-stream layer-ahead prefetching, and dynamic on-demand scratch allocation with $1/N_{\mathrm{cp}}$ Host HiCache folding and staged P$\to$D transfers.
This expands HBM nearly linearly under both TP+CP ($6.68\times$) and TP$\times$PP+CP ($3.30\times$, capacity-verified). Compared with \layersplit{}, combining prefix-proportional read assembly with contiguous P$\to$D staging cuts long-context L1 TTFT by up to $2.43\times$ and L2 TTFT by up to $42.3\%$. On production enterprise GPU clusters, it raises tested SLA-compliant multi-turn session concurrency by $3.5\times$ ($2.14\times$ peak SLA-compliant output throughput) over an all-CP P$\to$D Native+HiCache baseline.
Controlled architectural case studies with upstream SGLang \texttt{KVShard} (v0.5.23) evaluate two further design trade-offs.
On Cluster~A, configurable dynamic scratch buffering with single-slot draft specialization initializes a 1M+MTP+staging prefill pool ($1{,}748{,}992$ logical prefill slots, $95.72$\,GB aggregate KV) under tight net budgets. Under the same budgets, a guard-relaxed fixed 8-context reserve overflows even if trimmed from $24.72$ to $18.54$\,GiB/GPU via a single draft slot.
On Cluster~B, same-build toggles at concurrency one show that segmented multi-writer P$\to$D staging shrinks the P$\to$D transfer tail and cuts median TTFT by $22.5\%$--$26.5\%$ on 512K L2 and 900K L1/L2 hits, by $4.2\%$ on 512K L1 hits, and by $0.8\%$ on 900K cold requests, subject to the documented L1-overlap and staging-memory trade-offs.

\paragraph{Practical Deployment Guidelines.}
Our modeling and production benchmarks point to four guidelines for deploying context-parallel long-context LLM serving.
(1)~\emph{Prefer TP+CP with page-orthogonal KV sharding for agentic and long-context traffic.} CP cuts sparse-arrival TTFT by $3.87$--$6.74\times$ relative to DP attention, while page-level sharding recovers $N_{\mathrm{cp}}\times$ HBM/L2 capacity and composes with PP and HiCache+MTP.
(2)~\emph{Ensure contiguous multi-token ownership granularity.} Physical paging ($P{=}64$ tokens/page in production paged deployments) naturally coalesces GPU, PCIe, and RDMA bursts; when operating under single-token logical paging ($P{=}1$), grouping slots into $B{=}16$ stripes provides coalesced transfers with 128-token load balance across CP ranks.
(3)~\emph{Verify the intra-node interconnect overlap budget ($t_{\mathrm{comp}} > t_{\mathrm{comm}}$).} Dual-stream layer-ahead prefetch hides gather latency on intra-node MoE+DSA deployments up to 128K (gather ${\sim}10\%$--$18\%$ of layer compute); ultra-long $\ge 512\text{K}$ prefixes, lighter dense GQA models, or inter-node RDMA CP require monitoring exposed gather time.
(4)~\emph{Co-size Prefill L1+L2 and Decode KV pools against $N_{\mathrm{sess}} \cdot S_{\max}$.} Expanding Prefill pools by $4$--$7\times$ shifts the capacity limit to Decode and Host L2, so high SLA goodput requires balanced Decode and L2 budgets (e.g., an $8.5\text{M}$-token Decode pool paired with a ${\sim}20\text{M}$-token nominal folded Prefill L1+L2 pool in 4P+4D).

\paragraph{Future Work.}
Our kernel and trace attributions point to three follow-on directions:
(1)~\emph{eliminating short-context Indexer idle gaps} by fusing or overlapping the two serial post-MQA synchronization barriers and reducing host dispatch overhead in upstream CP execution;
(2)~\emph{accelerating PD boundary completion} via asynchronous transfer handoff and completion pipelines to recover the remaining $2.38\times$ endpoint-overhead gap at 64K; and
(3)~\emph{extending consensus-free block sharding to distributed L3 storage} (NVMe / RDMA shared KV pools) so multi-node Prefill clusters can share sharded multi-million-token prefix caches across instances.

\setlength{\bibsep}{2.5pt plus 1pt}
\bibliographystyle{plainnat}
\bibliography{refs}

\clearpage
\appendix
\section{Appendix: Complete Experimental Data and Workload Specification}
\label{sec:appendix}

\subsection{Complete Cluster~A Normalized NIAH Latency Matrix (8K--512K)}
\label{app:niah_table}

Table~\ref{tab:niah_matrix} archives the complete normalized single-request TTFT matrix plotted in Figure~\ref{fig:niah_latency} across L1 HBM hits, L2 Host HiCache hits, and cold misses on Cluster~A (8P+8D, TP8+CP8, GLM-5.3 FP8). All values are normalized to \sys{} 128K L1 Hit $= 1.00\times$.

\begin{table}[ht]
\centering
\caption{End-to-end single-request NIAH TTFT normalized to \sys{} 128K L1 Hit ($1.00\times$) on Cluster~A (8P+8D, TP8+CP8, GLM-5.3 FP8, concurrency $1$, output $=24$; Native HBM pool $338.7$K vs.\ \sys{} $2.26$M vs.\ \layersplit{} $2.32$M; L1: median of 3 runs; L2/Miss: single run after eviction/flush). Speedups and percentage deltas in the main text and Fig.~\ref{fig:niah_heatmap} are computed from unrounded ratios prior to two-decimal rounding here. Dashes (\texttt{--}) at 512K indicate Native baselines exceed HBM capacity ($338.7$K) and cannot hold the prefix. Best sharded result in \textbf{bold}.}
\label{tab:niah_matrix}
\small
\begin{tabular}{@{}llcccccc@{}}
\toprule
\textbf{Tier} & \textbf{System} & \textbf{8K} & \textbf{16K} & \textbf{64K} & \textbf{128K} & \textbf{256K} & \textbf{512K} \\
\midrule
\multirow{4}{*}{\textbf{L1 Hit}}
  & Native (default, rank-0 P$\to$D) & 0.61 & 0.63 & 1.49 & 2.92 & 5.86 & -- \\
  & Native (all-CP P$\to$D) & 0.69 & 0.66 & 0.75 & 1.43 & 2.74 & -- \\
  & \layersplit{} & 0.80 & \textbf{0.69} & \textbf{0.74} & 1.20 & 3.07 & 5.15 \\
  & \textbf{\sys{} (Ours)} & \textbf{0.74} & 0.75 & 0.92 & \textbf{1.00} & \textbf{1.27} & \textbf{2.26} \\
\midrule
\multirow{4}{*}{\textbf{L2 Hit}}
  & Native (default, rank-0 P$\to$D) & 0.92 & 1.15 & 2.31 & 3.97 & 7.72 & -- \\
  & Native (all-CP P$\to$D) & 0.80 & 0.89 & 1.54 & 2.37 & 3.81 & -- \\
  & \layersplit{} & \textbf{0.74} & 0.87 & 1.25 & 1.87 & 3.10 & 5.58 \\
  & \textbf{\sys{} (Ours)} & 0.78 & \textbf{0.81} & \textbf{0.99} & \textbf{1.33} & \textbf{1.94} & \textbf{3.22} \\
\midrule
\multirow{4}{*}{\textbf{Cold Miss}}
  & Native (default, rank-0 P$\to$D) & 0.92 & 1.73 & 6.00 & 11.56 & 24.26 & -- \\
  & Native (all-CP P$\to$D) & 0.92 & 1.47 & 5.51 & 11.15 & 24.21 & -- \\
  & \layersplit{} & 1.09 & 1.82 & 6.25 & 12.83 & 26.74 & 62.00 \\
  & \textbf{\sys{} (Ours)} & \textbf{0.90} & \textbf{1.42} & \textbf{5.53} & \textbf{11.27} & \textbf{24.48} & \textbf{56.84} \\
\bottomrule
\end{tabular}
\end{table}

\subsection{Complete 11-Point Multi-Turn Session Metrics on Cluster~B}
\label{app:full_table}

Table~\ref{tab:appendix_full} archives the complete normalized steady-state metrics plotted in Figures~\ref{fig:production_session} and~\ref{fig:pareto_tail} across all 11 concurrency operating points.
Output throughput, per-GPU total throughput, RPS, Mean End-to-End Latency (E2EL), and per-user decoding interactivity (Inter., proportional to $1/\text{TPOT}$) are normalized to Native's SLA peak at $N_{\mathrm{sess}}{=}24 \equiv 1.00\times$.
TTFT and TPOT quantiles (Mean / P50 / P90 / P99) are normalized to the production SLA thresholds ($10.0$\,s and $20$\,ms), alongside cache hit rates and full-run request completion counts.
All runs use Cluster~B (4P+4D, CP4, FP4-quantized GLM-5.3, FP8 KV, folded Host HiCache L2 with ${\sim}5\text{M} \to {\sim}20\text{M}$ nominal combined L1+L2 pool, $8.5\text{M}$-token Decode KV pool, and MTP/EAGLE speculative decoding with 4 draft tokens).

\begin{table}[ht]
\centering
\caption{Complete 11-point normalized evaluation on Cluster~B (4P+4D, CP4; 128K initial context + 20 turns with $+2\text{K}$ net growth/turn; ${\sim}5\text{M} \to {\sim}20\text{M}$ nominal Prefill L1+L2 pool, $8.5\text{M}$ Decode KV pool, 4 draft tokens; Native baseline runs with all-CP P$\to$D transfer enabled; SLA: P90 TTFT $\le 10.0$\,s and P90 TPOT $\le 20$\,ms; reference warm-turn KV hit rate estimate $= 98.69\%$). Output throughput (\textbf{Out}), total throughput/GPU (\textbf{Tot/GPU}), \textbf{RPS}, \textbf{E2EL}, and \textbf{Inter.} are normalized to Native's SLA peak ($N_{\mathrm{sess}}{=}24 \equiv 1.00\times$); \textbf{TTFT} and \textbf{TPOT} are normalized to their respective SLA limits ($1.00\times \equiv 10.0$\,s TTFT or $20$\,ms TPOT). Metrics are computed over requests active in $[T_0, T_1]$; \textbf{Hit (\%)} measures warm follow-up reuse (Turn~$\ge 2$) in steady state; \textbf{Done} reports full-run completions across $N_{\mathrm{sess}} \times 20$ turns. Bold rows mark peak SLA-compliant throughput (\textbf{$N_{\mathrm{sess}}$=24} Native, \textbf{$N_{\mathrm{sess}}$=80} Ours) and max SLA-compliant concurrency (\textbf{$N_{\mathrm{sess}}$=84} Ours).}
\label{tab:appendix_full}
\scriptsize
\setlength{\tabcolsep}{3.0pt}
\renewcommand{\arraystretch}{1.12}
\resizebox{\textwidth}{!}{%
\begin{tabular}{@{}lcrrrccrcccc@{}}
\toprule
\textbf{System} & \textbf{$N_{\mathrm{sess}}$} & \textbf{Out} & \textbf{Tot/GPU} & \textbf{RPS} & \textbf{TTFT ($\times$ 10\,s SLA)} & \textbf{TPOT ($\times$ 20\,ms SLA)} & \textbf{E2EL} & \textbf{Inter. ($\times$ Peak)} & \textbf{Hit} & \textbf{Done} & \textbf{SLA} \\
 & & \textbf{($\times$ Peak)} & \textbf{($\times$ Peak)} & \textbf{($\times$ Peak)} & \textbf{M / P50 / P90 / P99} & \textbf{M / P50 / P90 / P99} & \textbf{Mean} & \textbf{P50 / P90} & \textbf{(\%)} & & \\
\midrule
Native & 16 & 0.83 & 0.84 & 0.82 & 0.19 / 0.12 / 0.21 / 1.77 & 0.35 / 0.34 / 0.39 / 0.47 & 0.76 & 1.07 / 1.06 & 98.66 & 320/320 & $\checkmark$ \\
\textbf{Native} & \textbf{24} & \textbf{1.00} & \textbf{1.00} & \textbf{1.00} & \textbf{0.43 / 0.31 / 0.56 / 2.56} & \textbf{0.37 / 0.36 / 0.41 / 0.48} & \textbf{1.00} & \textbf{1.00 / 1.00} & \textbf{98.66} & \textbf{480/480} & \textbf{$\checkmark$} \\
Native & 28 & 0.65 & 0.65 & 0.65 & 1.65 / 1.62 / 3.08 / 4.00 & 0.35 / 0.36 / 0.41 / 0.49 & 1.99 & 1.02 / 1.00 & 84.91 & 560/560 & $\times$ \\
Native & 32 & 0.46 & 0.46 & 0.46 & 3.46 / 3.42 / 4.95 / 6.23 & 0.34 / 0.35 / 0.40 / 0.50 & 3.50 & 1.04 / 1.01 & 73.29 & 640/640 & $\times$ \\
\midrule
Ours & 32 & 1.31 & 1.31 & 1.30 & 0.27 / 0.13 / 0.21 / 3.92 & 0.42 / 0.41 / 0.46 / 0.57 & 0.95 & 0.89 / 0.89 & 98.66 & 640/640 & $\checkmark$ \\
Ours & 64 & 1.99 & 2.00 & 1.99 & 0.41 / 0.24 / 0.39 / 6.07 & 0.49 / 0.48 / 0.57 / 0.68 & 1.19 & 0.75 / 0.73 & 98.66 & 1280/1280 & $\checkmark$ \\
\textbf{Ours} & \textbf{80} & \textbf{2.14} & \textbf{2.15} & \textbf{2.14} & \textbf{0.66 / 0.50 / 0.76 / 6.44} & \textbf{0.51 / 0.51 / 0.59 / 0.68} & \textbf{1.43} & \textbf{0.72 / 0.69} & \textbf{98.66} & \textbf{1600/1600} & \textbf{$\checkmark$} \\
\textbf{Ours} & \textbf{84} & \textbf{2.13} & \textbf{2.14} & \textbf{2.13} & \textbf{0.77 / 0.61 / 0.93 / 6.92} & \textbf{0.51 / 0.50 / 0.59 / 0.70} & \textbf{1.51} & \textbf{0.73 / 0.69} & \textbf{98.66} & \textbf{1680/1680} & \textbf{$\checkmark$} \\
Ours & 88 & 2.18 & 2.19 & 2.18 & 0.86 / 0.73 / 1.04 / 6.35 & 0.51 / 0.51 / 0.58 / 0.70 & 1.59 & 0.72 / 0.70 & 98.66 & 1760/1760 & $\times$ \\
Ours & 96 & 2.34 & 2.36 & 2.34 & 1.13 / 0.95 / 1.31 / 4.99 & 0.49 / 0.49 / 0.58 / 0.68 & 1.80 & 0.74 / 0.71 & 96.60 & 1920/1920 & $\times$ \\
Ours & 128 & 0.37 & 0.38 & 0.37 & 22.45 / 21.77 / 33.47 / 37.08 & 0.34 / 0.33 / 0.46 / 0.55 & 19.44 & 1.11 / 0.89 & 53.57 & 2558/2560$^\dagger$ & $\times$ \\
\bottomrule
\end{tabular}%
}
\vspace{2pt}
\par\noindent\scriptsize $^\dagger$At $N_{\mathrm{sess}}{=}128$ (eviction collapse), 2,558 of 2,560 scheduled requests completed (1 failed, 1 missing). Relative to Native $N_{\mathrm{sess}}{=}24$ P90 E2EL ($1.00\times$), baseline P90 E2EL was $0.75\times / 1.00\times / 2.72\times / 4.04\times$ for $N_{\mathrm{sess}}{=}16/24/28/32$.
\end{table}

\subsection{Closed-Loop Multi-Turn Workload and Steady-State Window Definition}
\label{app:workload}

To prevent warm-up bias (Turn~1 cold prefill bursts) and cool-down drain distortion (tail sessions finishing after peers exit), all Cluster~B multi-turn experiments employ a deterministic steady-state measurement protocol:
\begin{enumerate}[leftmargin=1.6em,itemsep=2pt,topsep=2pt]
  \item \textbf{Session Trajectory:} Each of the $N_{\mathrm{sess}}$ independent sessions starts from a unique 128K-token ($131{,}072$) document context (preventing artificial cross-session prefix sharing) and executes 20 sequential turns. Each turn adds ${\approx}2{,}000$ tokens of net growth (${\approx}1\text{K}$ new user prompt tokens plus the prior turn's $1{,}024$-token model output carried into the dialogue history). By Turn~20, input length reaches $169{,}072$ tokens ($171{,}072$ cumulative history tokens after Turn~20).
  \item \textbf{Staggered Arrival and Think Time:} Session $i \in \{0, \dots, N_{\mathrm{sess}}-1\}$ launches at offset $t_{\mathrm{start}}(i) = 60\text{\,s} \cdot i / N_{\mathrm{sess}}$. After receiving the final output token of turn $t$, a session sleeps for think time $\Delta t_{\mathrm{think}}$ drawn from the mixture:
  \[
    \Delta t_{\mathrm{think}} \sim
    \begin{cases}
      \mathrm{Uniform}(0, 2\text{\,s}) & \text{w.p. } 0.50, \\
      \mathrm{Uniform}(3, 7\text{\,s}) & \text{w.p. } 0.30, \\
      \mathrm{TruncLogNormal}\text{ clamped to }[7, 10]\text{\,s} & \text{w.p. } 0.20,
    \end{cases}
    \qquad \mathbb{E}[\Delta t_{\mathrm{think}}] \approx 3.7\text{\,s}.
  \]
  \item \textbf{Steady-State Window $[T_0, T_1]$:} Let $T_0$ be the earliest timestamp when any session begins Turn~3, and let $T_1$ be the Turn~20 completion timestamp of the earliest-started session, stopping measurement before tail sessions drain. Aggregate output throughput, total throughput per GPU, RPS, and latency percentiles cover requests active within $[T_0, T_1]$. Reported KV cache hit rate measures steady-state warm follow-up reuse (Turn~$\ge 2$) against the $98.69\%$ reference warm-turn zero-eviction estimate (computed over Turns~3--20 as $\sum_{t=3}^{20} S_{\mathrm{hit}}(t) / \sum_{t=3}^{20} S_{\mathrm{in}}(t) = 98.69\%$ with ${\approx}2\text{K}$ uncached tokens per turn: ${\approx}1\text{K}$ new user prompt plus $1{,}024$ prior Decode output tokens). \textbf{Done} in Table~\ref{tab:appendix_full} reports full-run completions across all $N_{\mathrm{sess}}\times 20$ turns. Sessions arrive staggered across a $60$\,s ramp-in, whereas the earliest session reaches Turn~3 sooner ($T_0 < 60$\,s). Later-starting sessions therefore still execute their Turn-1 cold prefill inside $[T_0, T_1]$, which explains the elevated P99 TTFT tail even when steady-state warm-turn hit rates remain at $98.66\%$.
\end{enumerate}

\section{Supplementary Details for SGLang KVShard Case Studies}
\label{app:kvshard_details}

\subsection{Upstream Fixed Scratch Sensitivity Across Chunk Sizes and Row Widths}

Table~\ref{tab:chunk_sensitivity} details the sensitivity of upstream SGLang v0.5.23's fixed 8-context scratch formula (Equation~\eqref{eq:static_m_scratch} with $m{=}8$) at $S_{\max} = 2^{20}$, $N_{\mathrm{cp}} = 8$, $P = 64$, with four double-buffered slots (target + EAGLE MTP).
Because the source-level prefix multiplier ($8$) is independent of request concurrency and accounts for $99.6\%$ of the reservation, reducing chunked-prefill size from $32\text{K}$ to $8\text{K}$ trims the budget by $<0.08$\,GiB/GPU.
Even under a narrower analytical TRTLLM row width ($d = 708$\,B/row vs.\ FlashMLA $d = 788$\,B/row), the 4-slot fixed $8{\times}1\text{M}$ budget still totals $22.212$\,GiB/GPU. Specializing the 1-layer MTP draft pool from two slots to one ($k_{\mathrm{buf}}{=}3$) cuts the fixed $8{\times}1\text{M}$ reserve by $25\%$ to $18.541$\,GiB/GPU ($16.659$\,GiB/GPU at $708$\,B), which still exceeds Cluster~A's ${\approx}15.39$--$15.93$\,GiB/GPU net envelope (analytical calculations, not Cluster~A TRTLLM runtime measurements).

\begin{table}[ht]
\centering
\caption{Analytical sensitivity of fixed 8-context scratch reservation ($k_{\mathrm{buf}} \times \mathrm{rows}_{\mathrm{slot}} \times d$, binary GiB/GPU) at $S_{\max} = 2^{20}$, $N_{\mathrm{cp}} = 8$, $P = 64$ with target + EAGLE MTP across verbatim v0.5.23 ($k_{\mathrm{buf}}{=}4$) and analytical 1-slot draft reduction ($k_{\mathrm{buf}}{=}3$).}
\label{tab:chunk_sensitivity}
\footnotesize
\setlength{\tabcolsep}{4.5pt}
\begin{tabular}{@{}lrrr@{}}
\toprule
\textbf{Chunk Size ($C$)} & \textbf{FlashMLA 4-Slot ($788$\,B)} & \textbf{FlashMLA 3-Slot ($788$\,B)} & \textbf{Analytical TRTLLM 4 / 3-Slot ($708$\,B)} \\
\midrule
$32{,}768$ tokens (32K) & $24.721$\,GiB & $18.541$\,GiB & $22.212$ / $16.659$\,GiB \\
$16{,}384$ tokens (16K) & $24.67$\,GiB & $18.50$\,GiB & $22.17$ / $16.63$\,GiB \\
$8{,}192$ tokens (8K) & $24.65$\,GiB & $18.49$\,GiB & $22.15$ / $16.61$\,GiB \\
Prefix term only ($C{=}0, P{=}0$) & $24.625$\,GiB & $18.469$\,GiB & $22.125$ / $16.594$\,GiB \\
\bottomrule
\end{tabular}
\end{table}

\subsection{Cluster~B Multi-Length Pairwise Study Against Unmodified v0.5.23 (300 Requests)}

Table~\ref{tab:clusterb_multilen} complements the three-way and same-build ablations in Tables~\ref{tab:clusterb_threeway}--\ref{tab:clusterb_ablation} with a dedicated 300-request multi-length comparison on the same Cluster~B 4P+4D FP4-quantized GLM-5.3 configuration.
Each build executes $150$ formal requests ($5$ unique inputs per length $\times$ [$1$ cold, $5$ L1 hits, $4$ L2 hits] across $4$ Decode ranks). The study compares unmodified SGLang v0.5.23 against our build with segmented multi-writer P$\to$D staging enabled.
The $15$ cold requests per build populate the cache tiers. Of the $60$ L2 pairs across 256K--900K, $57$ pairs recorded valid increment-by-1 stage counters on both builds (the remaining $3$ pairs enter end-to-end TTFT only).
As noted in \S\ref{sec:eval_kvshard}, group TTFT medians and paired transfer-tail medians use distinct estimators and sample subsets, so they are not additive.

\begin{table}[ht]
\centering
\caption{Cluster~B 300-request multi-length comparison (unmodified SGLang v0.5.23 vs.\ our build with segmented staging On; 5 unique inputs/length, single concurrency, \texttt{ms}). Negative reduction indicates slower than v0.5.23.}
\label{tab:clusterb_multilen}
\scriptsize
\setlength{\tabcolsep}{4.0pt}
\resizebox{\textwidth}{!}{%
\begin{tabular}{@{}lrrrrrrr@{}}
\toprule
\textbf{Workload} & \textbf{v0.5.23 TTFT} & \textbf{Ours On TTFT} & \textbf{Med.\ Red.} & \textbf{TTFT} & \textbf{Paired Tail} & \textbf{Tail Win /} & \textbf{Paired P-Fwd} \\
 & \textbf{(ms)} & \textbf{(ms)} & \textbf{(\%)} & \textbf{Wins} & \textbf{Save (ms)} & \textbf{Valid Pairs} & \textbf{Save (ms)} \\
\midrule
256K L1 & $584.4$ & $632.6$ & $-8.2\%$ & $5/25$ & $13.6$ & $24/25$ & $-55.6$ \\
256K L2 & $902.4$ & $755.5$ & $+16.3\%$ & $19/20$ & $102.3$ & $20/20$ & $-5.5$ \\
512K L1 & $888.2$ & $842.4$ & $+5.2\%$ & $21/25$ & $127.0$ & $24/24$ & $-67.2$ \\
512K L2 & $1{,}292.7$ & $1{,}075.1$ & $+16.8\%$ & $20/20$ & $202.7$ & $19/19$ & $+4.4$ \\
900K L1 & $1{,}809.0$ & $1{,}353.2$ & $+25.2\%$ & $25/25$ & $422.5$ & $23/23$ & $+8.1$ \\
900K L2 & $2{,}140.6$ & $1{,}673.9$ & $+21.8\%$ & $20/20$ & $504.9$ & $18/18$ & $-1.9$ \\
\bottomrule
\end{tabular}%
}
\end{table}

\subsection{900K Same-Build Distribution and Strictly Matched Cross-Batch Subset}

Table~\ref{tab:clusterb_900k_dist} reports per-round paired savings, P90 TTFT, and stage medians for the 8-input 900K same-build Staging On/Off ablation ($921{,}536$ hit tokens per request; $29$ segments $\times$ $4$ writers). Post-cold replays denote the four warm rounds following the initial post-cold round across all 8 inputs ($8{\times}4 = 32$ pairs). The table also includes the strictly matched same-round/same-rank three-way 900K subset ($15$ L1 / $10$ L2 requests per build).

\begin{table}[ht]
\centering
\caption{900K Cluster~B detailed distribution (same-build 8-input toggle ablation) and strictly matched three-way cross-batch subset (\texttt{ms}).}
\label{tab:clusterb_900k_dist}
\footnotesize
\setlength{\tabcolsep}{4.5pt}
\renewcommand{\arraystretch}{1.12}
\resizebox{\textwidth}{!}{%
\begin{tabular}{@{}lcc@{}}
\toprule
\textbf{900K Distribution Metric} & \textbf{L1 Hit} & \textbf{L2 Hit} \\
\midrule
Same-Build Off / On P90 TTFT (ms) & $2{,}298.5$ / $1{,}394.1$ & $2{,}578.5$ / $1{,}873.7$ \\
Same-Build Off / On Transfer-Tail Median (ms, valid pairs) & $713.8$ / $255.6$ & $1{,}216.1$ / $709.5$ \\
Same-Build Off / On Prefill-Forward Median (ms, valid pairs) & $515.9$ / $508.8$ & $299.5$ / $309.5$ \\
Per-Round Paired TTFT Savings Medians (ms) & $438.7, 521.4, 527.3, 435.0, 640.2$ & $486.7, 514.8, 486.9, 531.8$ \\
Per-Round Paired Tail Savings Medians (ms) & $471.4, 469.4, 429.6, 506.5, 650.8$ & $499.6, 501.2, 502.6, 528.5$ \\
Wins on First 5 Inputs / Added 3 Inputs / Post-Cold Replays & $24/25$ / $15/15$ / $32/32$ & $20/20$ / $12/12$ / $32/32$ \\
Strictly Matched 3-Way Subset (v0.5.23 / Off / On, ms) & $1{,}831.3$ / $1{,}806.9$ / $1{,}332.5$ ($n{=}15$) & $2{,}126.1$ / $2{,}141.4$ / $1{,}612.9$ ($n{=}10$) \\
\bottomrule
\end{tabular}%
}
\end{table}

\end{document}